\documentclass[10pt,twocolumn,letterpaper]{article}

\usepackage[pagenumbers]{cvpr}   

\usepackage{cuted} 

\usepackage{currfile} 

\usepackage{caption} 

\newcommand{\todo}[1]{{\color{red}#1}}
\newcommand{\TODO}[1]{\textbf{\color{red}[TODO: #1]}}
\renewcommand{\TODO}[1]{}

\usepackage{xcolor}
\usepackage{colortbl}
\usepackage{amsmath,amssymb}
\usepackage[ruled,linesnumbered,longend,noline]{algorithm2e}
\usepackage[normalem]{ulem}

\providecommand{\todo}[1]{}
\renewcommand{\todo}[1]{{\color{red}[\textbf{\textsc{TODO}}: \textit{#1}]}}

\newcommand{\jj}[1]{%
    {\color[RGB]{153,76,255}[\textbf{Junjie:} {\itshape #1}]}%
}

\newcommand{\anka}[1]{%
    \textcolor{blue}{[\textbf{\textsc{Anka}}: \textit{#1}]}%
}
\newcommand{\jy}[1]{%
    \textcolor[RGB]{61,204,122}{[\textbf{jingyu:} \textit{#1}]}%
}
\newcommand{\cy}[1]{%
    \textcolor{orange}{[\textbf{\textsc{Zcy}}: \textit{#1}]}%
}

\newif\ifhidenotes
\hidenotestrue
\makeatletter
\ifhidenotes
    \renewcommand{\todo}[1]{\@bsphack\@esphack}
    \renewcommand{\anka}[1]{\@bsphack\@esphack}
    \renewcommand{\jj}[1]{\@bsphack\@esphack}
    \renewcommand{\jy}[1]{\@bsphack\@esphack}
    \renewcommand{\cy}[1]{\@bsphack\@esphack}
\fi
\makeatother

\definecolor{LeCOCommentGreen}{RGB}{0,115,20}

\usepackage{xspace}
\newcommand{\method}{NeDO\xspace}

\SetCommentSty{LeCOComment}
\SetAlgorithmName{ALGORITHM}{Algorithm}{List of Algorithms}
\SetKwInput{KwIn}{Input}
\SetKwInput{KwOut}{Output}
\SetKwFor{For}{for}{do}{end}
\SetKwIF{If}{ElseIf}{Else}{if}{then}{else if}{else}{end}

\DontPrintSemicolon
\SetAlgoNoLine
\SetAlgoNlRelativeSize{-1}
\SetInd{0.6em}{1.2em}
\SetAlCapNameFnt{\normalfont}
\SetAlCapFnt{\bfseries}

\definecolor{linkblue}{rgb}{0.21,0.49,0.74}
\usepackage[pagebackref,breaklinks,colorlinks,allcolors=linkblue]{hyperref}

\usepackage{tikz}
\usetikzlibrary{decorations.pathreplacing}
\usetikzlibrary{arrows.meta}
\usetikzlibrary{calc}

\title{Neural Deformable Optimizer}

\author{Jingyu Zhou$^{*}$\\
Dalian University of Technology\\
{\tt\small zhoujingyu04@mail.dlut.edu.cn}
\and
Chenyang Zhou$^{*}$\\
Dalian University of Technology\\
{\tt\small cyzhou@mail.dlut.edu.cn}
\and
Junjie Cao$^{\dagger}$\\
Dalian University of Technology\\
{\tt\small jjcao@dlut.edu.cn}
\and
Miles Macklin\\
NVIDIA\\
{\tt\small mmacklin@nvidia.com}
\and
Anka He Chen$^{\dagger}$\\
NVIDIA\\
{\tt\small ankachan92@gmail.com} \\
{\tt\small ankac@nvidia.com}
}

\begin{document}
\maketitle
{\let\thefootnote\relax\footnotetext{$^{*}$Equal contribution. \quad $^{\dagger}$Corresponding author.}}
\begin{strip}
    \centering
    \begin{tikzpicture}
        \node[anchor=south west, inner sep=0] (img) at (0,0) {
            \includegraphics[width=\linewidth,trim=0 0 0 0,clip]{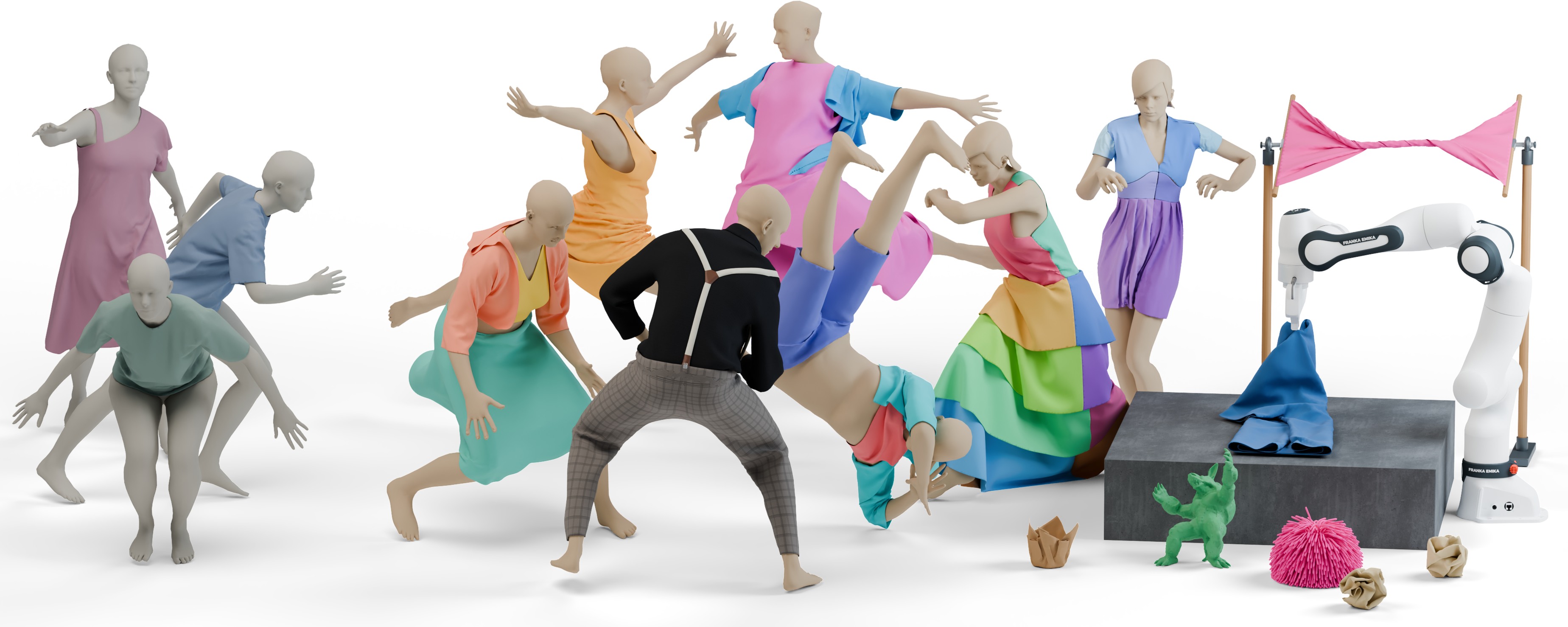}
        };

        \draw[
            decorate,
            decoration={brace, mirror, amplitude=5pt},
            thick
        ]
        ([xshift=0.01\linewidth, yshift=0.035\linewidth]img.south west)
        --
        ([xshift=0.20\linewidth, yshift=0.035\linewidth]img.south west);

        \node[anchor=base west, xshift=0.05\linewidth, yshift=0.007\linewidth]
            at (img.south west) {Training Set};

        \node[anchor=base west, xshift=0.55\linewidth, yshift=0.007\linewidth]
            at (img.south west) {Generalization};
    \end{tikzpicture}

    \captionsetup{hypcap=false}
    \captionof{figure}{Our method learns single-layer garment dynamics driven by human motion without supervision (left) and generalizes to diverse unseen scenes (right) while guaranteeing efficient, robust, and penetration-free simulation.
    }
    \captionsetup{hypcap=true}
    \label{fig:teaser}
\end{strip}

\begin{abstract}
We introduce Neural Deformable Optimizer (NeDO), a learned iterative solver for deformables simulation.
It is capable of iteratively minimizing the incremental potential of implicit Euler, so numerical techniques such as penetration truncation can be interleaved with the learned iterations to achieve robust and penetration-free simulation.
NeDO is built on a graph neural network that takes the simplest information, the current gradient of the potential and a short history of previous gradients and updates, and outputs the vertex position update of one optimization step.

NeDO is trained fully unsupervised, without a teacher solver or simulation data: the incremental potential itself is the training loss.
Compared with traditional numerical solvers, NeDO reaches a residual two orders of magnitude lower than VBD and four orders lower than Newton in the same wall-clock time, and runs faster than real-time on a two-layer outfit with 45K triangles on a single commodity GPU.
In our tests, NeDO is also far less sensitive than traditional solvers to high mesh resolution, stiffness ratio, and mass ratio, and is stable under extreme deformation.
Unlike learned one-shot simulators, which cannot be iterated to convergence and accumulate hundreds to thousands of intersections per frame, NeDO completes the same sequences with zero intersections.
Since every iterate is an ordinary optimization state, more iterations buy more accuracy: a small budget runs fast, and a sufficient budget reaches numerical convergence.

With only around 110K parameters, NeDO is trained only on a small amount of single-layer garment data, and takes less than 2 hours on a single commodity GPU to converge. NeDO generalizes to multi-layer garments and diverse unseen scenarios, including new energy formulations, volumetric objects and robotic manipulation tasks, while remaining penetration-free.
\end{abstract}
    
\section{Introduction}
\label{sec:intro}



\begin{figure}
    \centering
    \includegraphics[width=\linewidth]{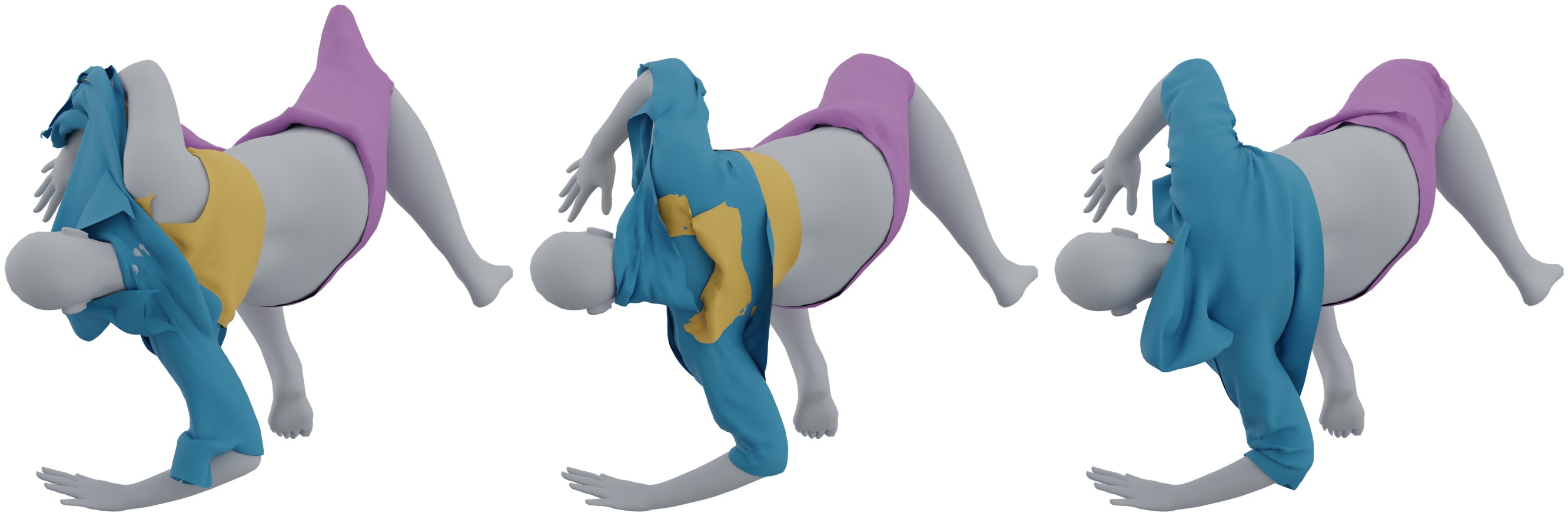}
    \vspace{-9pt}
    \makebox[\linewidth][c]{%
        \makebox[0.333\linewidth][c]{ContourCraft}%
        \makebox[0.333\linewidth][c]{SENC}%
        \makebox[0.333\linewidth][c]{\method (ours)}%
    }
    \setlength{\abovecaptionskip}{4pt}
    \caption{Comparison of ContourCraft~\cite{grigorev2024contourcraft}, SENC~\cite{liao2024senc}, and \method under violent motion. ContourCraft and SENC, both learning-based cloth simulators, exhibit noticeable interpenetration artifacts, whereas \method effectively avoids such artifacts.}
    \label{fig:ccraft-senc-neco}
\end{figure}

Learned cloth simulators have been a popular topic in physical AI, with applications in virtual try-on~\cite{santesteban2019virtualtryon, santesteban2021garmentcollisions}, 
body-driven garment animation~\cite{santesteban2022snug, grigorev2023hood, grigorev2024contourcraft, liao2024senc}, and robotic cloth manipulation~\cite{lin2021learning, zhang2024adaptigraph, chen2025learning, zhang2026clothtransformer}.
Despite these successes, they still have shortcomings: they are neither accurate nor robust in contact.
Trained networks predict the next frame directly~\cite{pfaff2021learning, grigorev2023hood, liao2024senc, grigorev2024contourcraft}, and the result drifts from the physical solution, penetrates the body and itself, and breaks down on long or violent motion, as shown in \cref{fig:ccraft-senc-neco}.

The cause is the one-shot formulation.
It has no way to spend more compute for more accuracy.
Numerical safeguards that keep classical solvers stable, which usually interleave with solver iterations, have nowhere to attach.
In those methods, penetration-prevention is either handled by intersection loss~\cite{liao2024senc, grigorev2024contourcraft} without a penetration-free guarantee, or bolted on afterwards, as a post-process of continuous collision detection (CCD) based collision filtering~\cite{zhang2026clothtransformer}, and in our tests all those methods still leak intersections or fail outright on challenging scenes (\cref{tab:comparison300}, \cref{fig:comparison300}).

We make the learned solver an iterative optimizer instead.
Neural Deformable Optimizer (\method) is a graph neural network that, given gradients of the incremental potential of implicit Euler and the previous update, predicts one update of the vertex positions; the update is applied and the network is called again on the updated state.
With enough iterations, the residual keeps decreasing and the solver converges (\cref{fig:residual}).
Because every iterate is an ordinary optimization state, the truncation of Divide and Truncate (DAT)~\cite{anka2026dat} can be applied after every step, keeping the cloth penetration-free without locking it (\cref{fig:cc-vbd-leco-w-ccd-dat}).
The iteration budget is set at run time, and the network is trained without a teacher solver or simulation data: the incremental potential is the loss.

The only physical properties \method reads from the scene are gradients of the incremental potential of the current and previous iterations. No other physical properties such as mass, material, positions, deformation or Hessians are passed to the neural network. This not only greatly reduces the complexity of the network (with only 113,574 learnable parameters) but also gives us a unique advantage: the energy and force formulations that are not visible in the network can be directly supported without changing or retraining it. Nor is the network tied to the size or type of the discretization: gradients live on vertices, so the same network runs on any mesh, of triangles or tetrahedra. The right of \cref{fig:teaser} shows our network can extend to fundamentally new energy formulas (such as stitching, plasticity, even volumetric elastic bodies) and new assets and scenes it was never trained on.

\method behaves like a real iterative solver rather than a surrogate.
It minimizes the same objective as traditional primal solvers for implicit Euler, such as Newton's method or VBD~\cite{anka2024vbd}, so the usual notions of residual and convergence apply to it unchanged.
In the same wall-clock time it reaches a residual two orders of magnitude lower than VBD\jy{w/o DAT: 64.6x lower; w/ DAT: 85.8x lower.} and four orders lower than Newton-CG (\cref{fig:residual})\jy{For Newton, w/o DAT: 19600x lower, w/ DAT: 17500x lower; For L-BFGS, w/o DAT: 1250x lower, w/ DAT: 472 lower.}; at the same time step it runs several times faster than VBD and two orders of magnitude faster than GIPC (\cref{tab:comparison300}).
Traditional solvers each have a characteristic weakness: local solvers converge slowly at high mesh resolution due to slow information propagation, global solvers are expensive per iteration and prone to numerical instability under extreme deformation, primal solvers struggle with high stiffness ratios, and dual solvers with high mass ratios.
In our tests, \method is far less sensitive to these factors (\cref{subsec:robustness}), and it recovers from extreme deformation such as a fully flattened mesh (\cref{fig:teapot}).
\method is, to our knowledge, the first learned optimizer that remains penetration-free under body and self contact: prior learned optimizers~\cite{w2024metamizer,chen2026fnopt} target smooth energies on regular grids, where contact is at most a soft repulsion term, whereas cloth contact brings a non-smooth energy, an active set that changes every iteration, and a hard penetration-free requirement.

Our contributions are:
\begin{itemize}
    \item a learned iterative solver for cloth that converges to the implicit Euler solution, matching Newton's method at a fraction of the cost;
    \item penetration-free simulation by interleaving DAT truncation with the learned iterations;
    \item a network that reads only gradients and the previous update, so new forces such as stitching, plasticity and volumetric elasticity energies enter through the gradient without changing the architecture or retraining;
    \item generalization from single-layer training garments to multi-layer garments, unseen materials, cloth--object interaction, robotic manipulation, and volumetric elastic bodies;
    \item robustness, in our tests, to the characteristic weaknesses of traditional solvers: high mesh resolution, stiffness ratio, mass ratio, and extreme deformation.
\end{itemize}

\section{Related Work}
\label{sec:related}

\noindent\textbf{Solvers for implicit Euler.}
Implicit Euler steps cloth by minimizing an incremental potential~\cite{baraff1998large,bouaziz2014pd,liu2017quasinewton}.
Solvers are primal (updating positions) or dual (constraint forces), and global (a system over the whole mesh) or local (one vertex or constraint at a time).
Global primal solvers include Newton's method, IPC~\cite{li2020ipc,li2021cipc,huang2025stiffgipc}, projective dynamics~\cite{bouaziz2014pd} and L-BFGS~\cite{liu2017quasinewton}; local primal solvers include Jacobi and Chebyshev-accelerated gradient descent~\cite{wang2015chebyshev,wang2016descent} and block coordinate descent~\cite{anka2024vbd,lan2025jgs2}.
Global dual solvers are common in rigid-body dynamics~\cite{baraff1996linear,goldenthal2007inextensible,tournier2015stable,macklin2019nonsmooth}; local dual solvers include position-based dynamics~\cite{muller2007pbd,macklin2016xpbd}.
Primal/dual descent~\cite{macklin2020primaldual} and AVBD~\cite{giles2025avbd} mix primal and dual updates.

\noindent\textbf{Surrogate models.}
A first family of learned simulators amortizes the solution for one object.
Pose-conditioned garment models learn the deformation of a specific garment~\cite{patel2020tailornet,bertiche2021pbns,santesteban2022snug,bertiche2022ncs}, neural fields are fitted to a single scene or instance~\cite{kairanda2024neuralclothsim,zhao2026unic}, and neural subspace methods learn the reduced dynamics of a given asset~\cite{holden2019subspace,fulton2019latent}.
Their inputs and outputs are tied to the dimensionality of the training asset, so a new garment or mesh requires retraining.

\noindent\textbf{Mesh-based one-shot simulators.}
Graph networks and transformers that operate on the mesh itself are not tied to a single garment, trained either on simulated trajectories~\cite{pfaff2021learning,li2024manifold,zhang2026clothtransformer} or with physics-based self-supervision~\cite{grigorev2023hood,grigorev2024contourcraft,liao2024senc}.
They still predict the frame in one pass.
Once trained, their accuracy cannot be improved at inference: there is no residual to monitor, and more compute does not buy a better solution.

\noindent\textbf{Learned optimizers.}
A network can instead keep the solver loop and learn only its update rule~\cite{andrychowicz2016l2o}.
For PDEs, learned components have been inserted into classical solvers~\cite{hsieh2019neuralpde,greenfeld2019multigrid,kaneda2023dcdm} or trained to drive physics-informed optimization~\cite{leboudec2025neuralsolver}.
Metamizer~\cite{w2024metamizer} predicts updates from the gradient history for several physical systems, including cloth on a regular grid, and FNOPT~\cite{chen2026fnopt} iterates on cloth accelerations with a Fourier neural operator on rectangular grids.
All of them optimize smooth energies without contact or a penetration-free guarantee.
\method operates on irregular meshes with inter-object and self contact, and stays penetration-free.

\begin{figure}[t]
    \centering

    \begin{tikzpicture}[
        inner sep=0pt,
        outer sep=0pt,
        font=\small
    ]
        \node[anchor=north west] (ccd) at (0,0) {
            \includegraphics[width=0.85\linewidth]{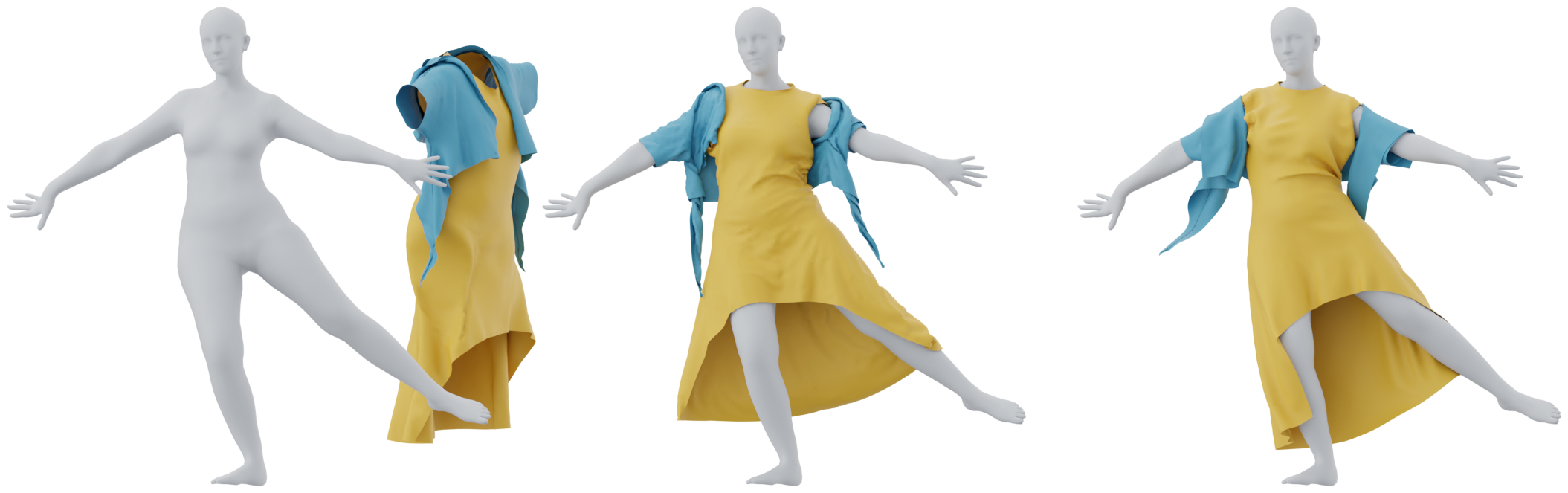}
        };

        \node[anchor=north west] (dat)
            at ($(ccd.south west)+(0,-0.5em)$) {
            \includegraphics[width=0.85\linewidth]{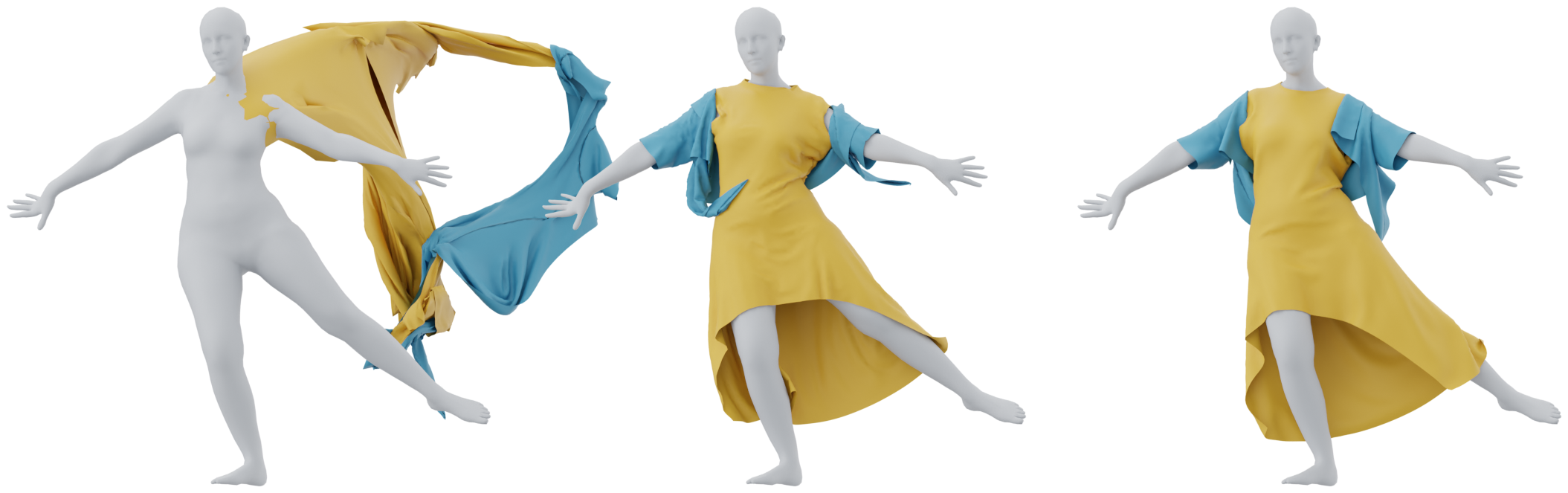}
        };

        \node[anchor=east] at
            ($(ccd.west)+(-0.5em,0)$) {w/ CCD};

        \node[anchor=east] at
            ($(dat.west)+(-0.5em,0)$) {w/ DAT};

        \foreach \x/\name in {
            1/ContourCraft~\cite{grigorev2024contourcraft},
            3/VBD~\cite{anka2024vbd},
            5/NeDO (ours)
        } {
            \node[anchor=north] at
                ($(dat.south west)!\x/6!(dat.south east)+(0,-0.4em)$)
                {\name};
        }
    \end{tikzpicture}
    \caption{Comparison of ContourCraft~\cite{grigorev2024contourcraft}, VBD~\cite{anka2024vbd}, and \method{} integrated with CCD and DAT~\cite{anka2026dat}. ContourCraft is a mesh-based one-shot simulator and VBD is a traditional primal solver.}
    \label{fig:cc-vbd-leco-w-ccd-dat}
\end{figure}

\noindent\textbf{Penetration-free contact.}
Traditional methods stay penetration-free by filtering every solver iteration, with CCD and impact zones~\cite{bridson2002robust}, barrier potentials~\cite{li2020ipc,li2021cipc}, conservative displacement bounds~\cite{wu2020saferepulsion,chen2025ogc,kikuchi2026ccfr,lan2022pdipc,wang2023twoway}, or DAT truncation~\cite{anka2026dat}, so the solver continues from the filtered state.
One-shot simulators cannot do this: there is no solver iteration to filter.
They treat collision as a training loss~\cite{bertiche2021pbns,santesteban2022snug,grigorev2023hood,grigorev2024contourcraft,liao2024senc} or correct the prediction afterwards~\cite{tan2022refu,zhao2026unic,zhang2026clothtransformer}, which reduces intersections but does not eliminate them (\cref{tab:comparison300}).
A geometric filter can also be applied once to a one-shot prediction, but the displacement it removes is never recovered: the cloth locks where the filter stopped it (\cref{fig:cc-vbd-leco-w-ccd-dat}).


    


\method truncates after every iteration and the next iteration starts from the truncated state, so the cloth keeps moving toward the solution without locking.


\begin{figure*}
    \centering
    \resizebox{\linewidth}{!}{
\definecolor{mLoc}{RGB}{52,101,164}
\definecolor{mGlo}{RGB}{200,110,20}
\definecolor{mSol}{RGB}{90,90,90}
\begin{tikzpicture}[
    x=1cm, y=1cm,
    flow/.style={-{Triangle[length=5pt,width=4.5pt]}, line width=0.8pt, color=black!80},
    ttl/.style={font=\sffamily\bfseries\small, inner sep=0pt},
    eqn/.style={font=\small, inner sep=0pt},
    sub/.style={font=\sffamily\scriptsize, inner sep=0pt, text=black!65},
    blk/.style={draw=#1!85!black, fill=#1!9, rounded corners=2pt, line width=1pt, line join=round},
    grp/.style={decorate, decoration={brace, amplitude=3pt}, line width=0.5pt, draw=mLoc!85!black},
]
    \fill[mLoc!6, rounded corners=3pt] (3.25,-2.05) rectangle (7.75,2.45);
    \fill[mLoc!6, rounded corners=3pt] (7.6,0.35) rectangle (18.65,2.45);
    \fill[mGlo!9, rounded corners=3pt] (8.05,-2.05) rectangle (18.65,0.05);

    \draw[blk=mSol] (0,0.5) rectangle (3.0,2.3);
    \node[ttl] at (1.5,1.8) {Gradient};
    \node[eqn] at (1.5,1.1) {$\mathbf{g}^{(k)}=\nabla_{\mathbf{X}}G\big(\mathbf{X}^{(k)}\big)$};

    \draw[blk=mLoc] (0.95,-0.75) rectangle (1.25,-0.45);
    \node[anchor=west, font=\sffamily\small, inner sep=0pt] at (1.4,-0.6) {node-wise};
    \draw[blk=mGlo] (0.95,-1.3) rectangle (1.25,-1.0);
    \node[anchor=west, font=\sffamily\small, inner sep=0pt] at (1.4,-1.15) {global};

    \draw[blk=mLoc] (3.4,-1.9) rectangle (7.6,2.3);
    \node[ttl, text=mLoc!85!black] at (5.5,2.0) {Node features};
    \node[eqn] at (5.0,1.5)   {$\mathbf{g}_i^{(k)}\,/\,\mathrm{RMS}\big(\mathbf{g}^{(k)}\big)$};
    \node[eqn] at (5.0,0.95)  {$\mathbf{g}_i^{(k-1)}\,/\,\mathrm{RMS}\big(\mathbf{g}^{(k)}\big)$};
    \node[eqn] at (5.0,0.5)   {$\vdots$};
    \node[eqn] at (5.0,-0.05) {$\mathbf{g}_i^{(k-k_{\mathrm{his}})}\,/\,\mathrm{RMS}\big(\mathbf{g}^{(k)}\big)$};
    \node[eqn] at (5.0,-0.6)  {$\Delta\mathbf{x}_i^{(k-1)}\,/\,s^{(k-1)}$};
    \node[eqn] at (5.0,-1.05) {$\vdots$};
    \node[eqn] at (5.0,-1.6)  {$\Delta\mathbf{x}_i^{(k-k_{\mathrm{his}})}\,/\,s^{(k-1)}$};
    \draw[grp] (6.72,1.2) -- (6.72,-0.3);
    \node[eqn, anchor=west] at (6.86,0.45) {$k_{\mathrm{his}}$};
    \draw[grp] (6.72,-0.4) -- (6.72,-1.8);
    \node[eqn, anchor=west] at (6.86,-1.1) {$k_{\mathrm{his}}$};
    \draw[flow] (3.0,1.4) -- (3.4,1.4);

    \draw[blk=mLoc] (7.95,0.9) rectangle (8.55,1.9);
    \node[ttl, rotate=90, text=mLoc!85!black] at (8.25,1.4) {MLP};
    \draw[flow, color=mLoc!85!black] (7.6,1.4) -- (7.95,1.4);

    \draw[blk=mLoc] (8.9,0.5) rectangle (11.6,2.3);
    \node[ttl, font=\sffamily\bfseries\footnotesize, text=mLoc!85!black] at (10.25,1.98) {$\mathcal{N}(i)$ Aggregation};
    \begin{scope}[shift={(9.9,1.15)}]
        \foreach \a in {0,60,...,300} {
            \draw[mLoc!55, line width=0.4pt] (\a:0.5) -- (\a+60:0.5);
            \draw[mLoc!85!black, line width=0.6pt, -{Triangle[length=3pt,width=2.6pt]}] (\a:0.5) -- (\a:0.13);
        }
        \foreach \a in {0,60,...,300} \fill[mLoc!45] (\a:0.5) circle (1.5pt);
        \fill[mLoc!85!black] (0,0) circle (2.3pt);
    \end{scope}
    \node[eqn] at (11.1,0.85) {$v_i^{(k)}$};
    \draw[flow, color=mLoc!85!black] (8.55,1.4) -- (8.9,1.4);

    \draw[blk=mLoc] (11.95,0.5) rectangle (15.05,2.3);
    \node[ttl, text=mLoc!85!black] at (13.5,1.8) {Direction Head};
    \node[eqn] at (13.5,1.1) {$\mathbf{d}_i^{(k)}=\mathrm{MLP}\big(v_i^{(k)}\big)$};
    \draw[flow, color=mLoc!85!black] (11.6,1.4) -- (11.95,1.4);

    \draw[blk=mLoc] (15.4,0.5) rectangle (18.5,2.3);
    \node[ttl, text=mLoc!85!black] at (16.95,1.8) {Proposal};
    \node[eqn] at (16.95,1.1) {$\Delta\mathbf{x}_i^{(k)}=s^{(k)}\,\mathbf{d}_i^{(k)}$};
    \draw[flow, color=mLoc!85!black] (15.05,1.4) -- (15.4,1.4);

    \draw[blk=mGlo] (8.2,-1.9) rectangle (11.6,-0.1);
    \node[ttl, text=mGlo!85!black] at (9.9,-0.6) {Global Mean Pooling};
    \node[eqn] at (9.9,-1.3) {$\bar{v}^{(k)}=\frac{1}{|\mathcal{V}|}\sum_i v_i^{(k)}$};
    \draw[flow, color=mLoc!85!black] (10.25,0.5) -- (10.25,-0.1);

    \draw[blk=mGlo] (11.95,-1.9) rectangle (15.05,-0.1);
    \node[ttl, text=mGlo!85!black] at (13.5,-0.6) {Scale Head};
    \node[eqn] at (13.5,-1.3) {$l^{(k)}=\mathrm{MLP}\big(\bar{v}^{(k)}\big)$};
    \draw[flow, color=mGlo!85!black] (11.6,-1.0) -- (11.95,-1.0);

    \draw[blk=mGlo] (15.4,-1.9) rectangle (18.5,-0.1);
    \node[ttl, text=mGlo!85!black] at (16.95,-0.6) {Scale Update};
    \node[eqn] at (16.95,-1.3) {$s^{(k)}=s^{(k-1)}e^{\,l^{(k)}}$};
    \draw[flow, color=mGlo!85!black] (15.05,-1.0) -- (15.4,-1.0);
    \draw[flow, color=mGlo!85!black] (16.95,-0.1) -- (16.95,0.5);

    \draw[blk=mSol] (18.9,0.5) rectangle (23.5,2.3);
    \node[ttl] at (21.2,1.4) {DAT Truncation};
    \draw[flow] (18.5,1.4) -- (18.9,1.4);

    \draw[blk=mSol] (18.9,-1.9) rectangle (23.5,-0.1);
    \node[ttl] at (21.2,-0.6) {Update};
    \node[eqn] at (21.2,-1.3) {$\mathbf{X}^{(k+1)}=\mathbf{X}^{(k)}+\mathrm{T}\big(\Delta\mathbf{X}^{(k)}\big)$};
    \draw[flow] (21.2,0.5) -- (21.2,-0.1);
    \draw[flow] (21.2,-1.9) -- (21.2,-2.4) -- (0.45,-2.4) -- (0.45,0.5);
\end{tikzpicture}}
    \caption{Schematic overview of applying our Neural Deformable Optimizer. Besides the current gradient, the network reads the gradients and the applied updates of the last $k_{\mathrm{his}}$ iterations.}
    \label{fig:method}
\end{figure*}
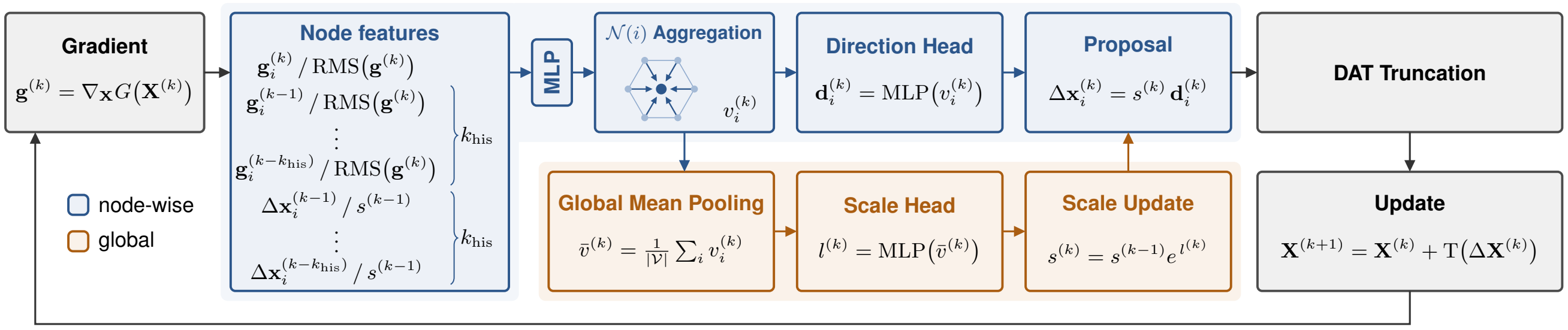

\section{Methodology}
\label{sec:method}

We represent cloth as a triangular mesh \(\mathcal{M}=(\mathcal{V},\mathcal{E},\mathcal{T})\).
At time step $t$, the vertex positions and velocities are denoted by $\mathbf{X}^{t},\mathbf{V}^{t}\in\mathbb{R}^{3\times N}$, respectively, where $N=|\mathcal{V}|$ is the number of vertices.
We formulate cloth dynamics as the minimization of an incremental potential:
\begin{equation}
    \begin{aligned}
        \mathbf{X}^{t+1}
        &= \arg\min_{\mathbf{X}} G(\mathbf{X}) \\
        &= \arg\min_{\mathbf{X}}
        \left[
            \frac{1}{2h^{2}}\|\mathbf{X}-\mathbf{Y}\|_{M}^{2}
            + E(\mathbf{X})
        \right],
    \end{aligned}
    \label{eq:minimization}
\end{equation}
where $h$ is the simulation time step size, $\mathbf{Y}=\mathbf{X}^{t}+h\mathbf{V}^{t}+h^2\mathbf{a}_g$
is the inertial prediction with gravitational acceleration $\mathbf{a}_g$, $\|\cdot\|_{M}$ denotes the mass-weighted norm, and $E(\mathbf{X})$ includes the stable Neo-Hookean energy~\cite{smith2018stable} without the logarithmic term for triangle elasticity, a hinge-angle-based bending energy, and contact and friction terms defined in \cref{subsec:collision}.

\subsection{Neural Deformable Optimizer}
\label{subsec:learned}

We present Neural Deformable Optimizer, hereafter referred to as \method.
It predicts nodal displacements, which are then used to update the cloth iteratively:
\begin{equation}
    \mathbf{X}^{t,(k+1)} = \mathbf{X}^{t,(k)} + \Delta\mathbf{X}^{t,(k)}.
    \label{eq:node_update}
\end{equation}
Each time step starts from $\mathbf{X}^{t,(0)}$ given by the adaptive initialization of VBD~\cite{anka2024vbd}, which scales the gravity term of the inertial prediction per vertex by how much that vertex accelerated along gravity in the previous step.
After $K$ iterations, we set $\mathbf{X}^{t+1} = \mathbf{X}^{t, (K)}$ and advance to the next time step.
See~\cref{fig:method} for an overview.

\subsubsection{Gradients are All You Need}

\method builds on graph neural networks.
Consider the cloth mesh $\mathcal{M}$ as a graph with nodes $\mathcal{V}$ and edges $\mathcal{E}$.
The network reads the current gradient together with a history window of the last $k_{\mathrm{his}}$ iterations. We define node features as
\begin{equation}
    \begin{aligned}
    \mathbf{f}_i^{t,(k)} = \Big(
        &\mathbf{g}_i^{t,(k)},\;
        \underbrace{\mathbf{g}_i^{t,(k-1)},\dots,\mathbf{g}_i^{t,(k-k_{\mathrm{his}})}}_{\text{previous gradients}},\\
        &\underbrace{\Delta\mathbf{x}_i^{t,(k-1)},\dots,\Delta\mathbf{x}_i^{t,(k-k_{\mathrm{his}})}}_{\text{previous updates}}
    \Big),
    \end{aligned}
    \label{eq:node_features}
\end{equation}
where $\mathbf{g}_i^{t,(k)} = \nabla_{\mathbf{x}_i}G(\mathbf{X}^{t,(k)})$ is the gradient of the incremental potential and $\Delta \mathbf{x}_i^{t,(k-j)}$ is the update displacement applied $j$ iterations ago. The gradient is the only physical information we read from the scene.
The history length $k_{\mathrm{his}}$ is a hyperparameter of the network: each additional iteration of history adds six input channels and changes only the first layer. We use $k_{\mathrm{his}}=3$ (\cref{subsec:ablations}).
We normalize all gradients in the window with the same root-mean-square (RMS) value of the current gradient over the entire mesh, preserving the relative magnitudes of current and previous gradients, and divide all previous updates by the previous scale $s^{t,(k-1)}$ defined below.
A shared multilayer perceptron (MLP) maps each node feature vector to a latent representation:
\begin{equation}
    v_i^{t,(k)} = \text{MLP}_{\mathbf{f} \to v} (\mathbf{f}_i^{t,(k)}).
\end{equation}

We update the node representations by aggregating features from neighboring nodes:
\begin{equation}
        v_i^{t,(k)}
        = v_i^{t,(k)} + 
        \text{MLP}_{\mathcal{N} \to v}\left(\frac{1}{|\mathcal{N}(i)|}
        \sum_{j\in\mathcal{N}(i)} v_j^{t,(k)}\right),
    \label{eq:aggregation}
\end{equation}
where $\mathcal{N}(i)$ is the neighborhood of node $i$.

We decompose the displacement in~\cref{eq:node_update} into a scale and a direction:
\begin{equation}
    \Delta\mathbf{x}_i^{t,(k)} = s^{t,(k)} \cdot \mathbf{d}_i^{t,(k)},
    \label{eq:scale-direction}
\end{equation}
and predict them separately.

The direction head predicts an update direction for each node:
\begin{equation}
    \mathbf{d}_i^{t,(k)} =
    \text{MLP}_{v \to \mathbf{d}}(\text{LayerNorm}(v_i^{t,(k)})).
\end{equation}

The scale head uses mean pooling over node features to predict a multiplicative adjustment to the scale from the previous iteration:
\begin{equation}
\begin{aligned}
    l^{t,(k)}
    &= \text{MLP}_{v \to l}\!\left(
        \frac{1}{|\mathcal{V}|}
        \sum_{i \in \mathcal{V}} v_i^{t,(k)}
    \right), \\
    s^{t,(k)}
    &= s^{t,(k-1)}
       \exp\!\left(l^{t,(k)}\right).
\end{aligned}
\end{equation}
At the first time step, $s^{0,(-1)}=10^{-4}$ and all history entries are zero, $\mathbf{g}_i^{0,(-j)}=\Delta\mathbf{x}_i^{0,(-j)}=\mathbf{0}$ for $j=1,\dots,k_{\mathrm{his}}$; later time steps carry these over from the previous one.
The resulting candidate displacement update for nodes is given by
\begin{equation}
    \Delta \mathbf{X}^{t,(k)} =
    s^{t,(k)} \mathbf{d}^{t,(k)}.
\end{equation}

\subsection{Collision Handling}
\label{subsec:collision}

We handle collisions using a cubic contact energy defined over vertex--triangle and edge--edge pairs.
For each contact pair $p$, the energy is given by
\begin{equation}
    E_p = k_c ({\max}(r_c-d_p,0))^3,
    \label{eq:contact_energy}
\end{equation}
where $d_p$ denotes the distance between the two primitives, $r_c$ is the contact activation distance, and $k_c$ is the penalty weight.
For friction, we take the normal load $N_p = \left|\partial E_p/\partial d_p\right|$
and use a smoothed Coulomb potential $E_{f,p}$
with details provided in the appendix.
The total contact and friction energies, $E_c$ and $E_f$, are obtained by summing over all active pairs.

\noindent\textbf{Divide and Truncate.}
Starting from a penetration-free state $\mathbf{X}^{t,(k)}$, we employ the planar truncation from Divide and Truncate (DAT)~\cite{anka2026dat} to make sure the updated state is penetration-free as well:
\begin{equation}
    \mathbf{X}^{t,(k+1)}
    = \mathbf{X}^{t,(k)}
    + \text{T}(\Delta\mathbf{X}^{t,(k)}).
    \label{eq:node_update_dat}
\end{equation}

\noindent\textbf{Animated Body.}
DAT truncation of cloth updates prevents cloth--cloth intersections, but does not prevent an animated body from penetrating the cloth as it moves.
To handle such cases, we optionally model the body as a deformable surface driven toward its prescribed animated target.
The body objective comprises an inertial term, membrane and bending energies defined with respect to the target geometry, and spring energies that attract body vertices toward their target positions.
Contact energies couple the cloth and body through their gradients.
We use the same network to predict updates for both surfaces and apply DAT truncation to the joint update to prevent intersections.

\subsection{Training}
\label{sec:training}

We train \method without ground-truth cloth simulation trajectories: the incremental potential evaluated after each learned update is the loss.
Our training data is composed of 56 human body motion sequences and 15 single-layer garment assets, see \cref{fig:teaser}, more details can be found in the appendix.

At each training step, we sample a batch $\mathcal{B}$ of simulation instances and perform one optimization iteration for each, using the incremental potential at the updated configuration as the training objective:
\begin{equation}
    \mathcal{L}_{\mathrm{train}} = \frac{1}{|\mathcal{B}|}
    \sum_{b\in\mathcal{B}}
    G_b\!\left(\mathbf{X}_b + \Delta\mathbf{X}_b(\theta)\right),
    \label{eq:training_loss}
\end{equation}
where $\theta$ denotes the network parameters and $G_b$ is the incremental potential for instance $b$.

We do not apply DAT truncation during training, since it requires a penetration-free state to start from; training from intersecting states is possible because the cubic contact energy (\cref{eq:contact_energy}) remains finite and differentiable under penetration. It does not, however, produce a correct contact force for cloth--cloth pairs that are already intersecting; such states are simply tolerated during training.
The instance pool, sampling ranges, curricula, and gradient normalization are described in the appendix.

\section{Results}
\label{sec:results}
\textbf{Implementation.} We implement the network in PyTorch~\cite{2024torch} and use NVIDIA Warp~\cite{2022warp} for GPU-accelerated gradient computation, collision detection, and DAT truncation. The network has 113{,}574 learnable parameters. We set the history length to $k_{\mathrm{his}}=3$ (\cref{subsec:ablations}). Unless otherwise specified, the simulation time step is set to $1/300$\,s. We report the effective frame rate at a 60\,FPS target: the number of $1/60$\,s frames simulated per second of wall-clock time. Network hyperparameters, inference acceleration, and per-scene simulation parameters are given in the appendix. 
Training takes \textbf{98 minutes} on a single NVIDIA RTX 4090 GPU, and every experiment in this paper—whatever the simulation scenario—shares this \textbf{single training run, with no retraining or fine-tuning.}

\subsection{Garment Animation Results}
\label{subsubsec:garment_animation}


\begin{figure}[htbp]
    \centering

    \begin{subfigure}{0.9\linewidth}
        \centering
        \phantomsubcaption\label{fig:kun}%
        \begin{tikzpicture}
            \node[anchor=south west, inner sep=0] (img) {\includegraphics[width=\linewidth]{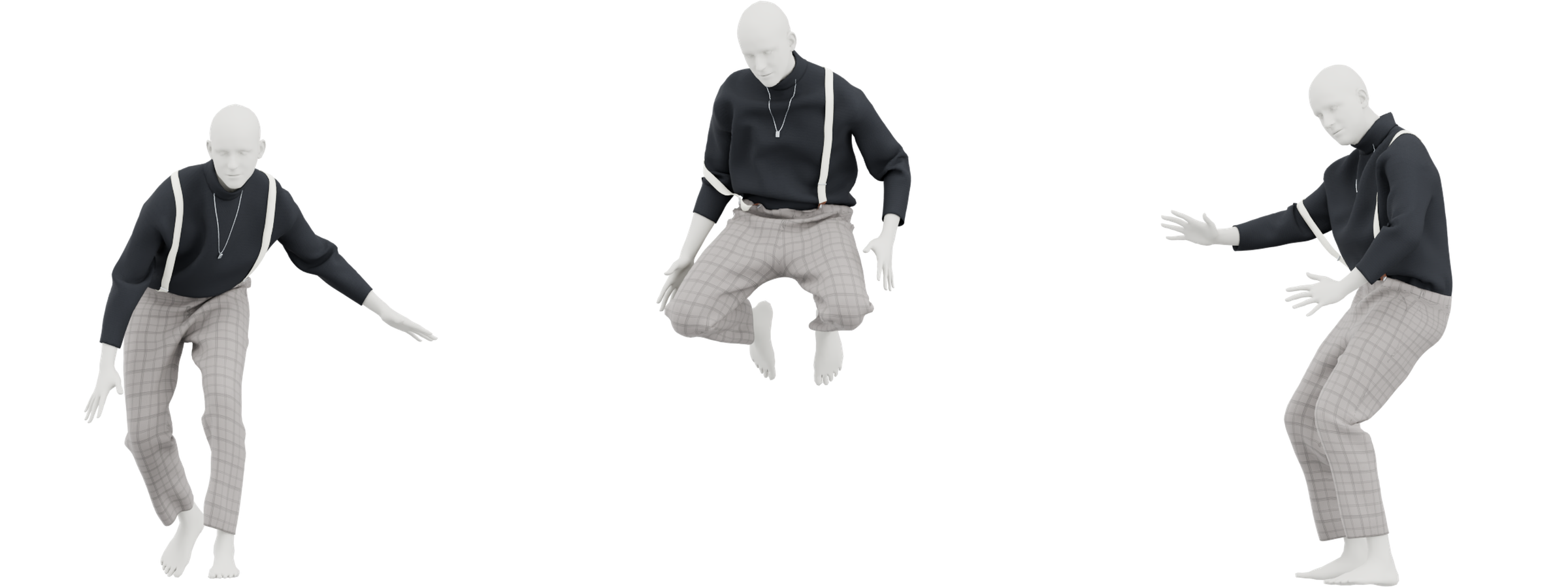}};
            \node[anchor=north west, inner sep=1pt, font=\footnotesize, yshift=-4pt] at (img.north west) {(	hesubfigure) Dance};
        \end{tikzpicture}
    \end{subfigure}

    \begin{subfigure}{0.9\linewidth}
        \centering
        \phantomsubcaption\label{fig:multi}%
        \begin{tikzpicture}
            \node[anchor=south west, inner sep=0] (img) {\includegraphics[width=\linewidth]{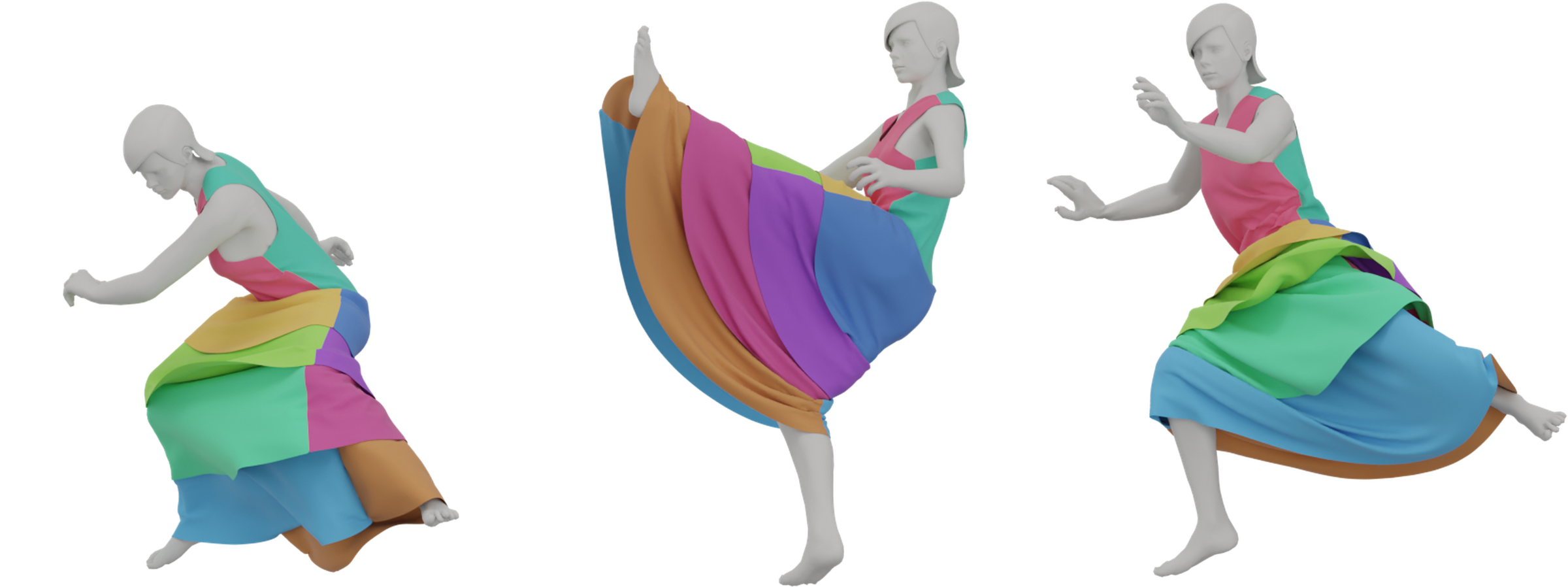}};
            \node[anchor=north west, inner sep=1pt, font=\footnotesize, yshift=-4pt] at (img.north west) {(\thesubfigure) Kick};
        \end{tikzpicture}
    \end{subfigure}
    \caption{Two of the ten garment animation sequences simulated with \method. All remain penetration-free.}
    \label{fig:kun-break-multi}
\end{figure}
We evaluate \method on ten challenging character animation sequences, two of which are highlighted here (\cref{fig:kun,fig:multi}). Some of our multi-layer garment assets are from Layers\-Net~\cite{shao2023layersnet} and C-IPC~\cite{li2021cipc}. The first sequence (\cref{fig:kun}), a dance with a collared sweater tucked into overalls, repeatedly compresses the tightly layered garments at the armpits, elbows and knees, yet \method keeps them penetration-free. 
The second sequence (\cref{fig:multi}), a martial arts kick with a multi-layer skirt, couples the layers through a stitching energy, and \method keeps the whole stack stable and penetration-free. The remaining eight sequences exhibit the same robustness. \Crefrange{fig:supp-basketball}{fig:supp-two-layers} in the appendix show all ten sequences, and \cref{tab:leco_params_performance} gives their simulation parameters.


\subsection{Generalization}
\label{subsubsec:generalization}
Trained only on single-layer garments discretized with triangular meshes and driven by human motion, \method generalizes without retraining to increasingly different settings.

\textbf{Material parameters and garment configurations.} The network produces distinct fold and wrinkle patterns as bending stiffness and membrane parameters vary (\cref{fig:qualitative_moderate_bending}). Of these values, only $k_b=0.001$ and $\mu,\lambda=10$ lie within the training range; $k_b=0.01$, $0.1$ and $\mu,\lambda=100$, $1000$ were never seen in training. Multi-layer, tightly fitted and stitched garments also go beyond the training configurations (\cref{subsubsec:garment_animation}).

\begin{figure}
    \centering
    \includegraphics[width=\linewidth]{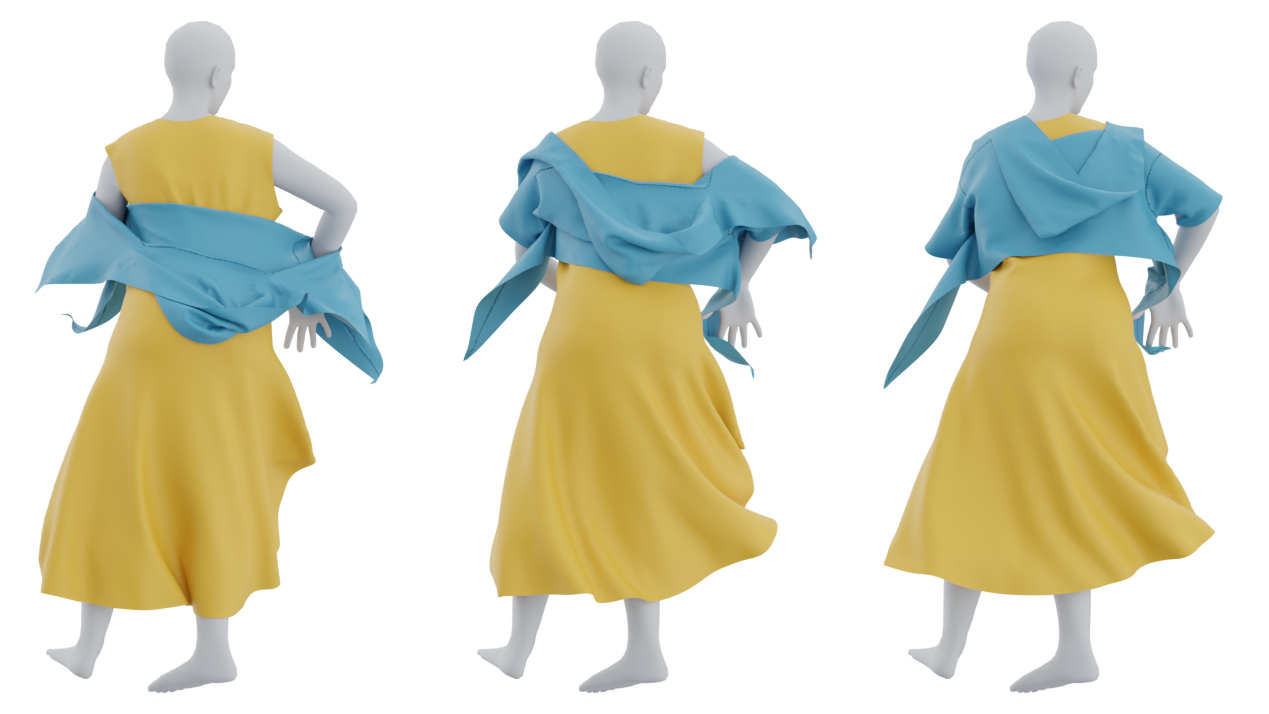}
    \makebox[\linewidth][c]{%
        \makebox[0.333\linewidth][c]{$\mu_f = 0.1$}%
        \makebox[0.333\linewidth][c]{$\mu_f = 0.5$}%
        \makebox[0.333\linewidth][c]{$\mu_f = 1.0$}%
    }
    \caption{Friction sweep on the Ballet sequence (a two-layer shawl-over-dress outfit) with \method. The cloth--cloth and cloth--body friction coefficients $\mu_f$ are set to the same value.}
    \label{fig:friction}
\end{figure}

\textbf{Friction.} \Cref{fig:friction} shows the Ballet sequence (a two-layer outfit consisting of a shawl over a dress) at the same frame with the cloth--cloth and cloth--body friction coefficients $\mu_f$ set to $0.1$, $0.5$, and $1.0$. At $0.1$ the shawl slides down to the waist, at $0.5$ it slips off the shoulders onto the upper arms, and at $1.0$ it stays on the shoulders. The network is the same in all three runs; only the friction term of the incremental potential changes.

\begin{figure}
    \centering
    \includegraphics[width=1\linewidth]{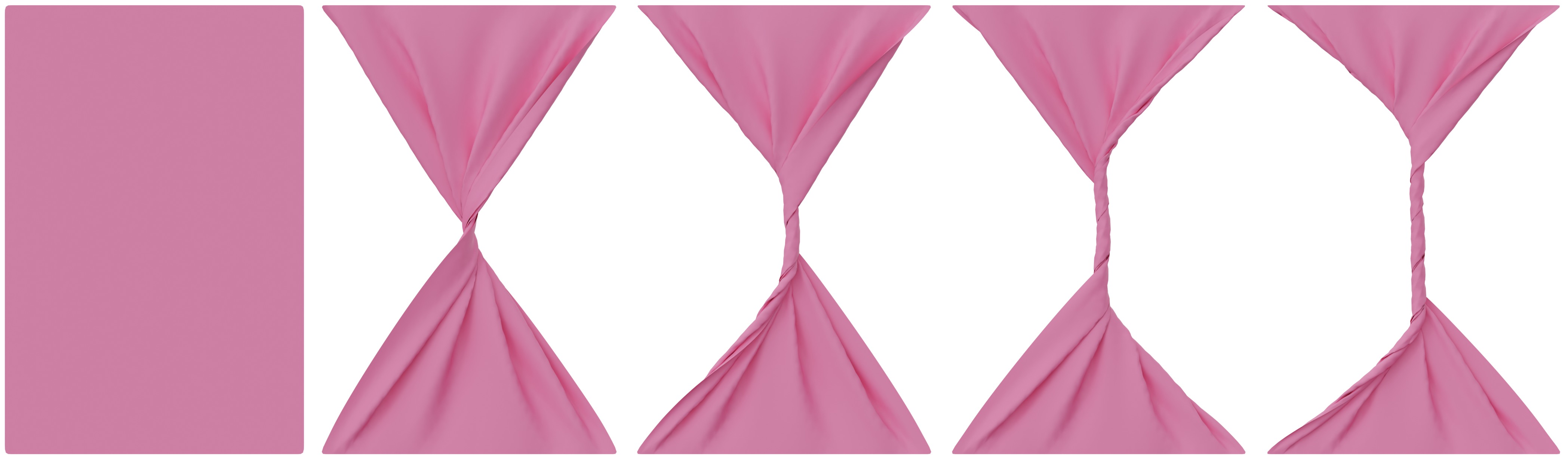}\par
    \caption{Cloth twisting with \method: four configurations under increasing twist.}
    \label{fig:twist}
\end{figure}

\begin{figure}
    \centering
    \includegraphics[width=\linewidth]{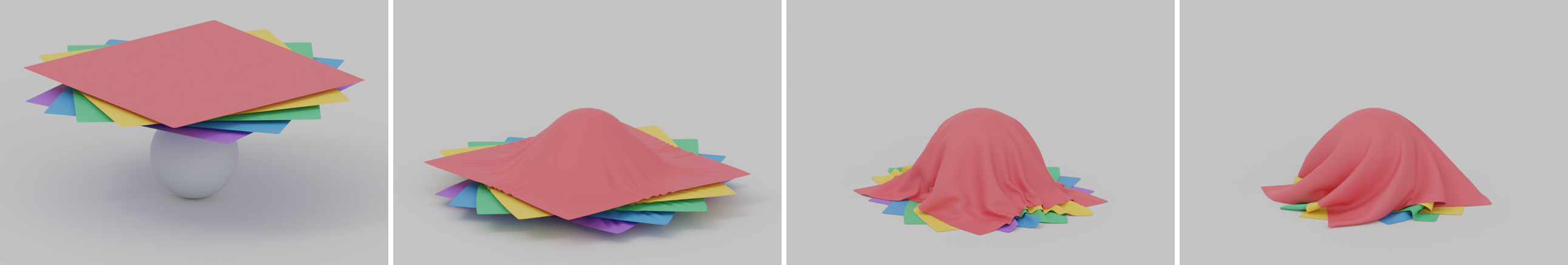}
    \noindent
    \caption{Multi-layer cloth drops onto a sphere, then the sphere spins. The cloth rests in contact with the sphere and then rotates with it, showcasing the fidelity of friction.}
    \label{fig:sphere}
\end{figure}

\begin{figure}
  \centering
  \includegraphics[width=\linewidth, trim=0 0 0 80,clip]{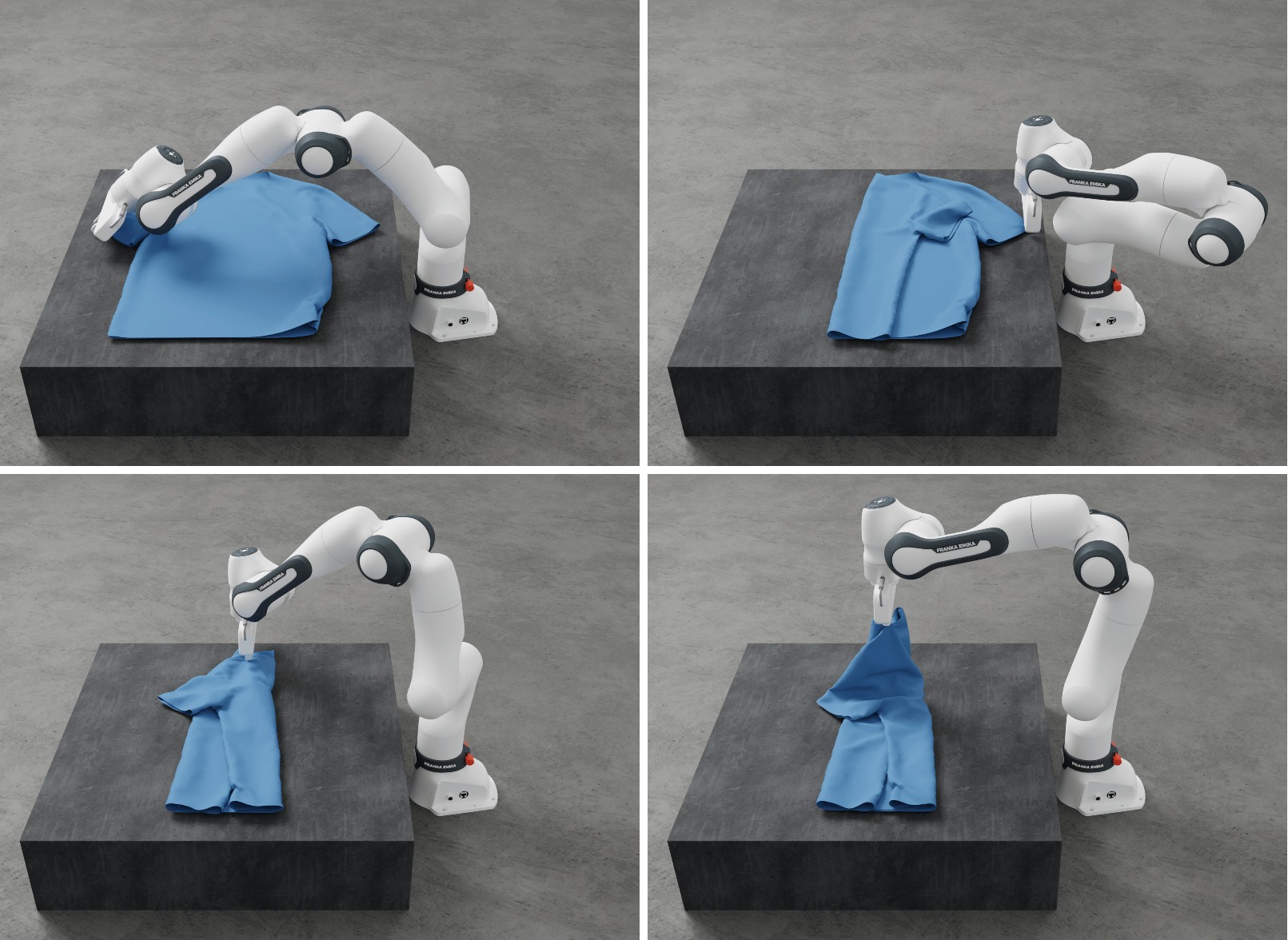}
  \caption{Four stages of robotic garment folding with a Franka arm.}
  \label{fig:qualitative_robot}
\end{figure}

\textbf{Interactions and energy terms.} Although trained only with human-body interactions, the same network handles a twisted sheet without an interaction partner (\cref{fig:twist}), a passive rotating sphere beneath five stacked layers (\cref{fig:sphere}), and an actively manipulating Franka arm (\cref{fig:qualitative_robot}). It also accommodates the unseen stitching energy in \cref{fig:multi} using only its gradient.

\begin{figure}[t]
    \centering
    \includegraphics[width=\linewidth]{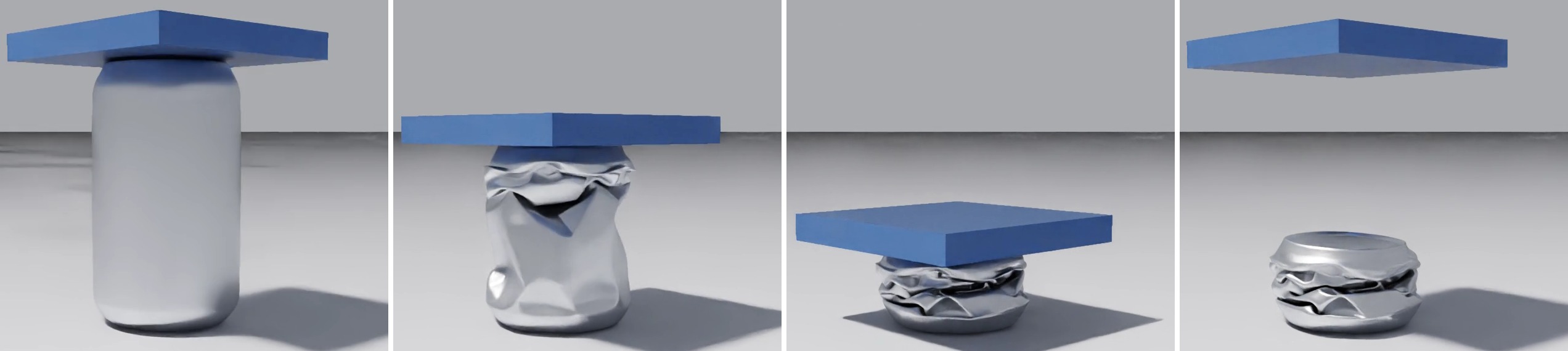}
    \caption{Can crush. A plate crushes a can with $14{,}592$ vertices and $29{,}180$ triangles and is then lifted; the can keeps its crushed shape. \method runs this example at $21.2$\,FPS.}
    \label{fig:can-crush}
\end{figure}

\begin{figure}
    \centering
    \includegraphics[width=1\linewidth, trim=0 0 0 0,clip]{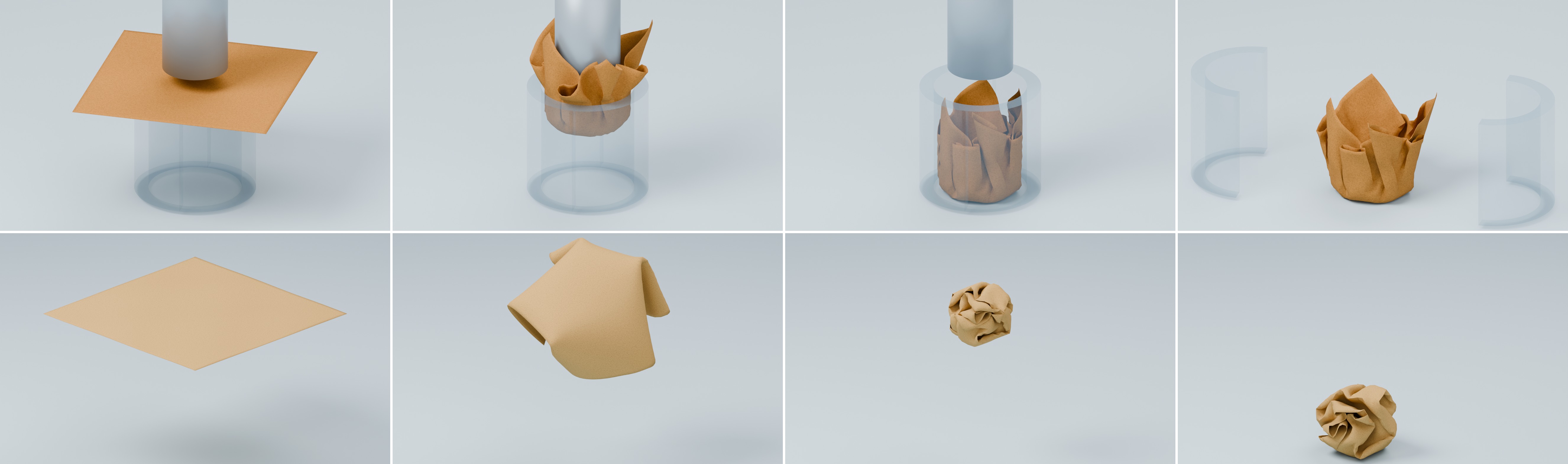}
    \caption{Plastic deformation of sheets. Top: Cup forming. Bottom: Crumpling.}
    \label{fig:plasticity}
\end{figure}

\textbf{Plastic deformation.} Despite the evolving rest shape, \method continues to solve throughout the simulation, allowing a sheet to retain the shape of a cup it is pressed into and the creases of a crumpled ball (\cref{fig:plasticity}).
\Cref{fig:can-crush} shows an additional plastic example: a plate crushes a can, which keeps its crushed shape after the plate is lifted.

\begin{figure}
    \centering
    \includegraphics[width=1\linewidth]{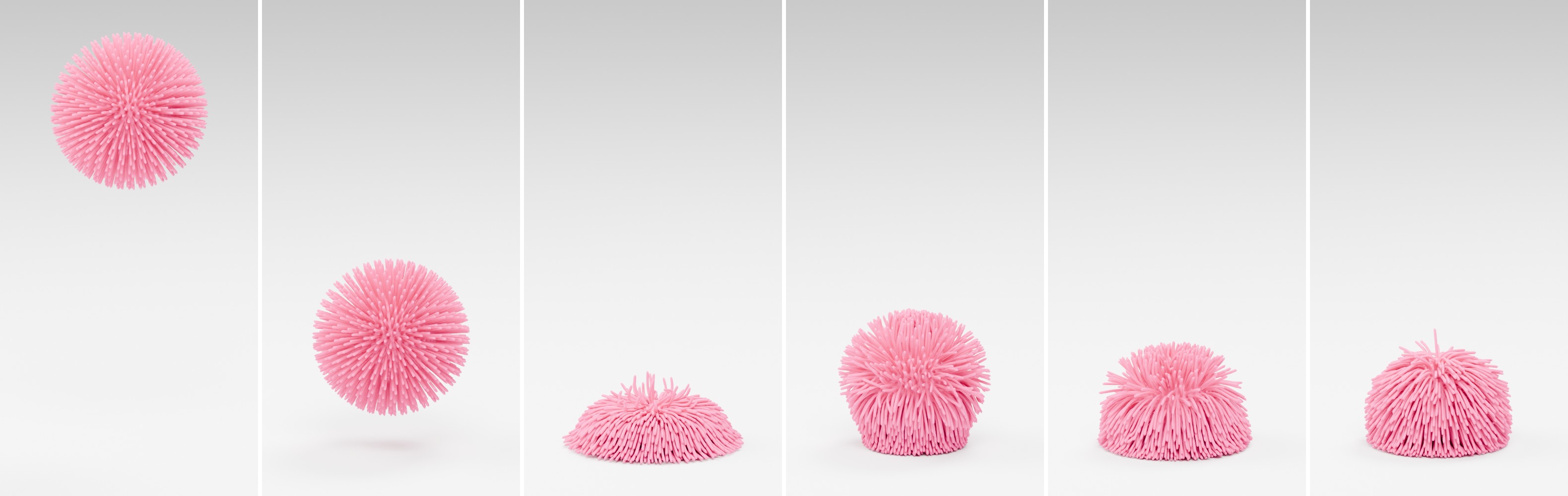}
    \caption{Squishy ball. A volumetric elastic ball (76K vertices, 181K tetrahedra) is dropped and bounces under intense contact and large compression.
    }
    \label{fig:squishy}
\end{figure}

\textbf{Volumetric bodies.} Remarkably, the same network also transfers from triangular surface meshes to tetrahedral meshes with stable Neo-Hookean elasticity, remaining stable under collision-intensive volume deformation at a scale far beyond the training garments (\cref{fig:squishy}).
The tests in \cref{subsec:robustness} also use volumetric meshes.

\begin{figure}
    \centering
    \begin{tikzpicture}
        \node[anchor=south west, inner sep=0] (img) {\includegraphics[width=0.85\linewidth]{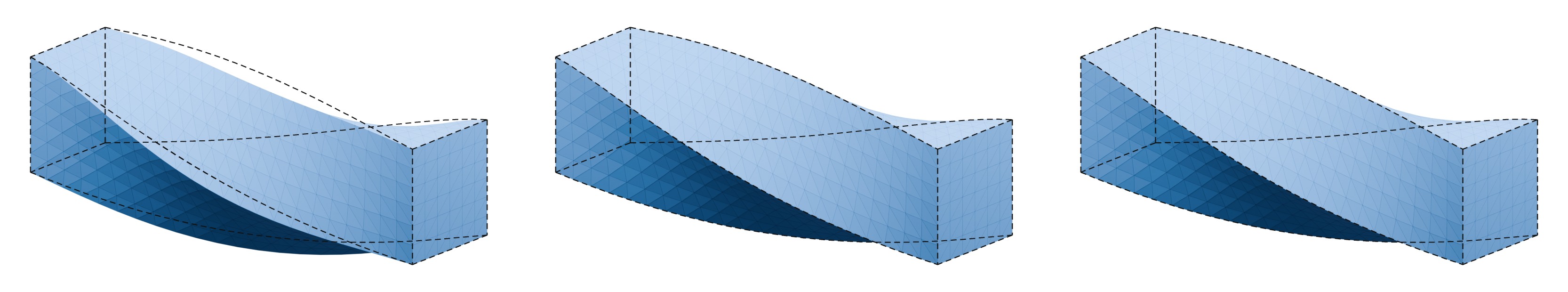}};
        \node[anchor=north east, inner sep=1pt, font=\scriptsize] at ($(img.north west)!0.333!(img.north east)$) {\method 5 iter.};
        \node[anchor=north east, inner sep=1pt, font=\scriptsize] at ($(img.north west)!0.667!(img.north east)$) {\method 10 iter.};
        \node[anchor=north east, inner sep=1pt, font=\scriptsize] at (img.north east) {\method 15 iter.};
    \end{tikzpicture}

    \begin{tikzpicture}
        \node[anchor=south west, inner sep=0] (img) {\includegraphics[width=0.85\linewidth]{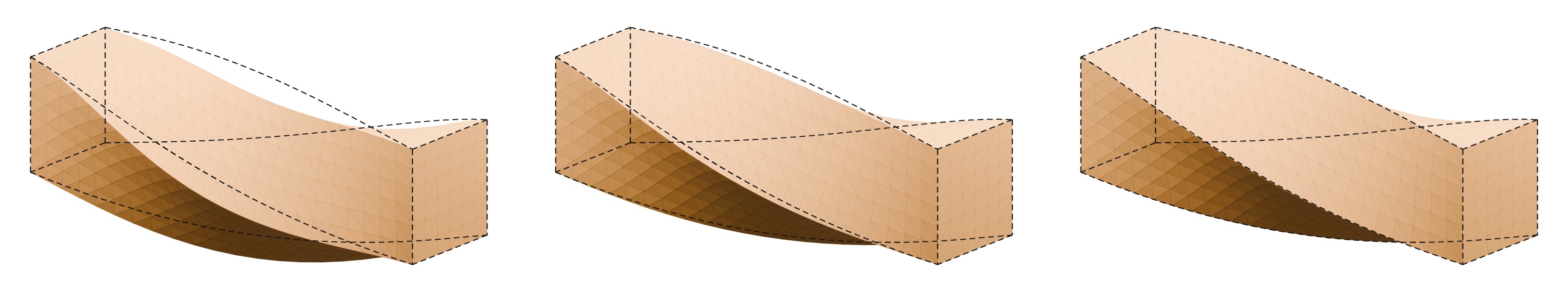}};
        \node[anchor=north east, inner sep=1pt, font=\scriptsize] at ($(img.north west)!0.333!(img.north east)$) {VBD 5 iter.};
        \node[anchor=north east, inner sep=1pt, font=\scriptsize] at ($(img.north west)!0.667!(img.north east)$) {VBD 10 iter.};
        \node[anchor=north east, inner sep=1pt, font=\scriptsize] at (img.north east) {VBD 15 iter.};
    \end{tikzpicture}
    
    \caption{Twisted bar. A volumetric elastic bar, a mesh type never seen in training, is twisted and solved with \method (top) and VBD (bottom) at 5, 10 and 15 iterations per time step. Dashed lines show the converged reference, which \method reaches within 10 iterations.}
    \label{fig:tet}
\end{figure}

\Cref{fig:tet} compares \method and VBD at 5, 10, and 15 iterations against the converged reference (black dashed outline). \method already matches the reference at 10 iterations, whereas VBD still deviates at the same budget and needs 15 iterations---each costing $6.6\times$ as much as a \method iteration (measured on the garments of \cref{fig:residual})---to catch up.

\begin{figure}[t]
    \centering
    \includegraphics[width=\linewidth]{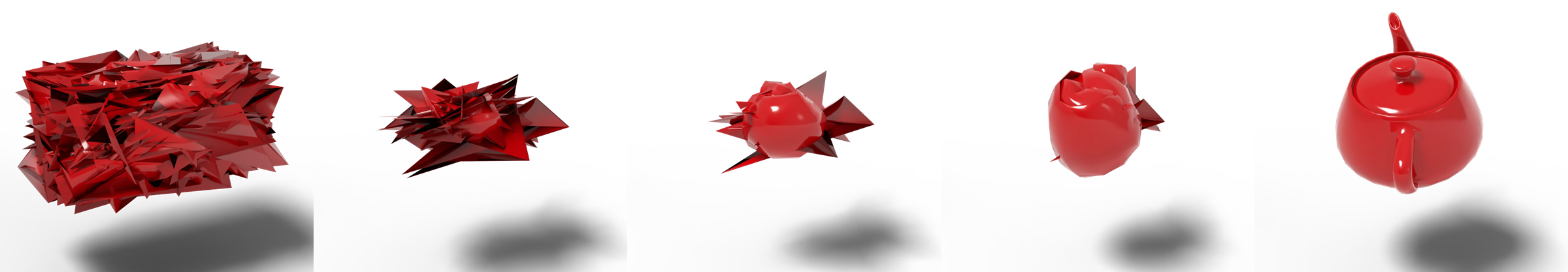}
    \caption{Recovery from random vertex positions. A teapot (100\,kPa) starts with every vertex at a random position; \method with 30 iterations per time step restores its rest shape. Time runs from left to right.}
    \label{fig:teapot-random}
\end{figure}

\begin{figure}[t]
    \centering
    \rotatebox{90}{\makebox[0.3\linewidth][c]{\scriptsize \method}}\hfill
    \includegraphics[width=0.95\linewidth]{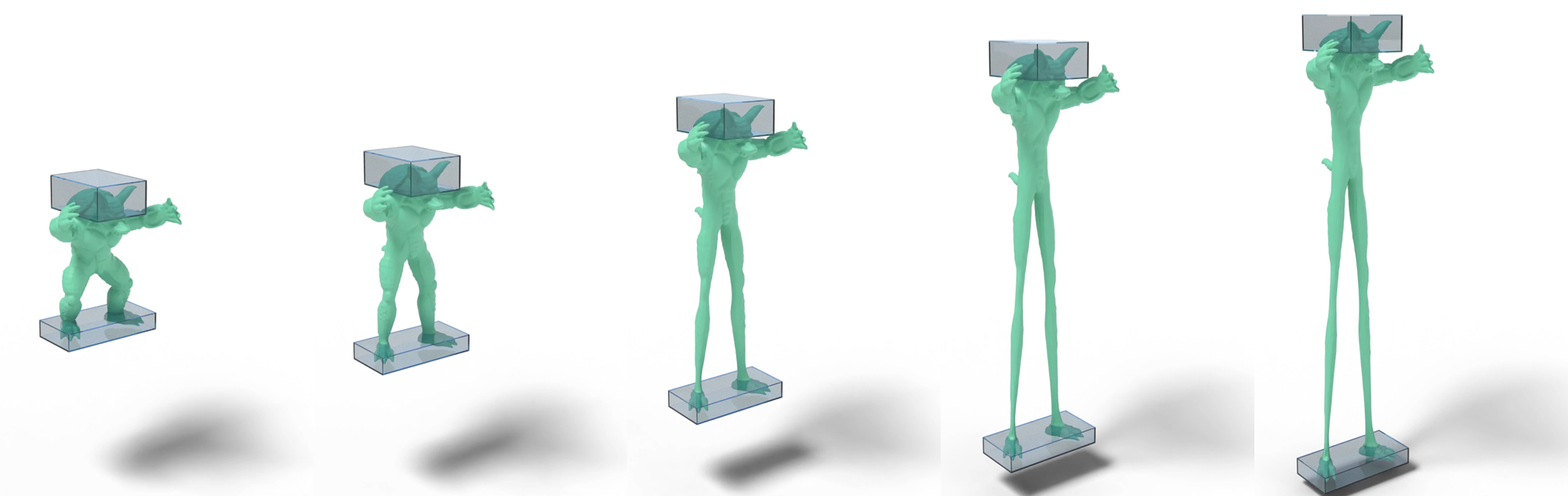}

    \rotatebox{90}{\makebox[0.3\linewidth][c]{\scriptsize Reference}}\hfill
    \includegraphics[width=0.95\linewidth]{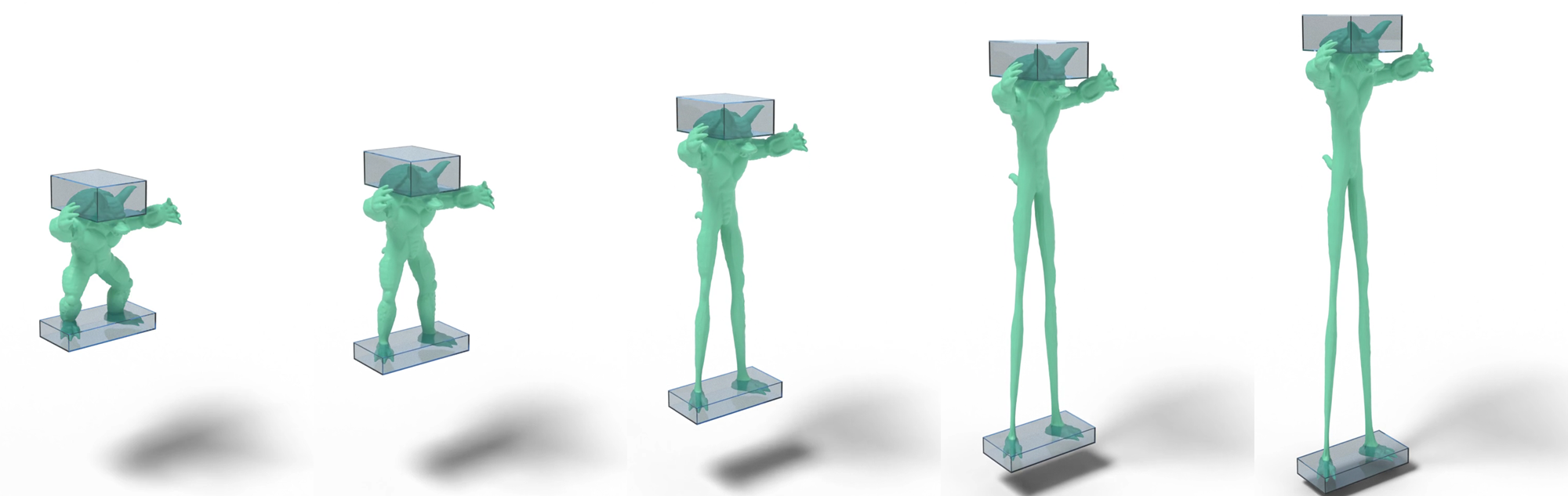}
    \caption{Extreme stretch. An armadillo (10\,kPa), clamped at its head and feet, is pulled to three times its rest height; \method uses 30 iterations per time step. Top: \method. Bottom: converged reference. The root-mean-square distance between the two is 0.6\,mm at 0.87\,s and 2.4\,mm at 4\,s. Time runs from left to right.}
    \label{fig:armadillo-pull}
\end{figure}

In \cref{fig:teapot-random}, every vertex of a teapot starts at a random position, and \method restores the rest shape. In \cref{fig:armadillo-pull}, an armadillo clamped at its head and feet is pulled to three times its rest height and stays close to the converged reference.

\begin{figure}[t]
    \centering
    \includegraphics[width=\linewidth]{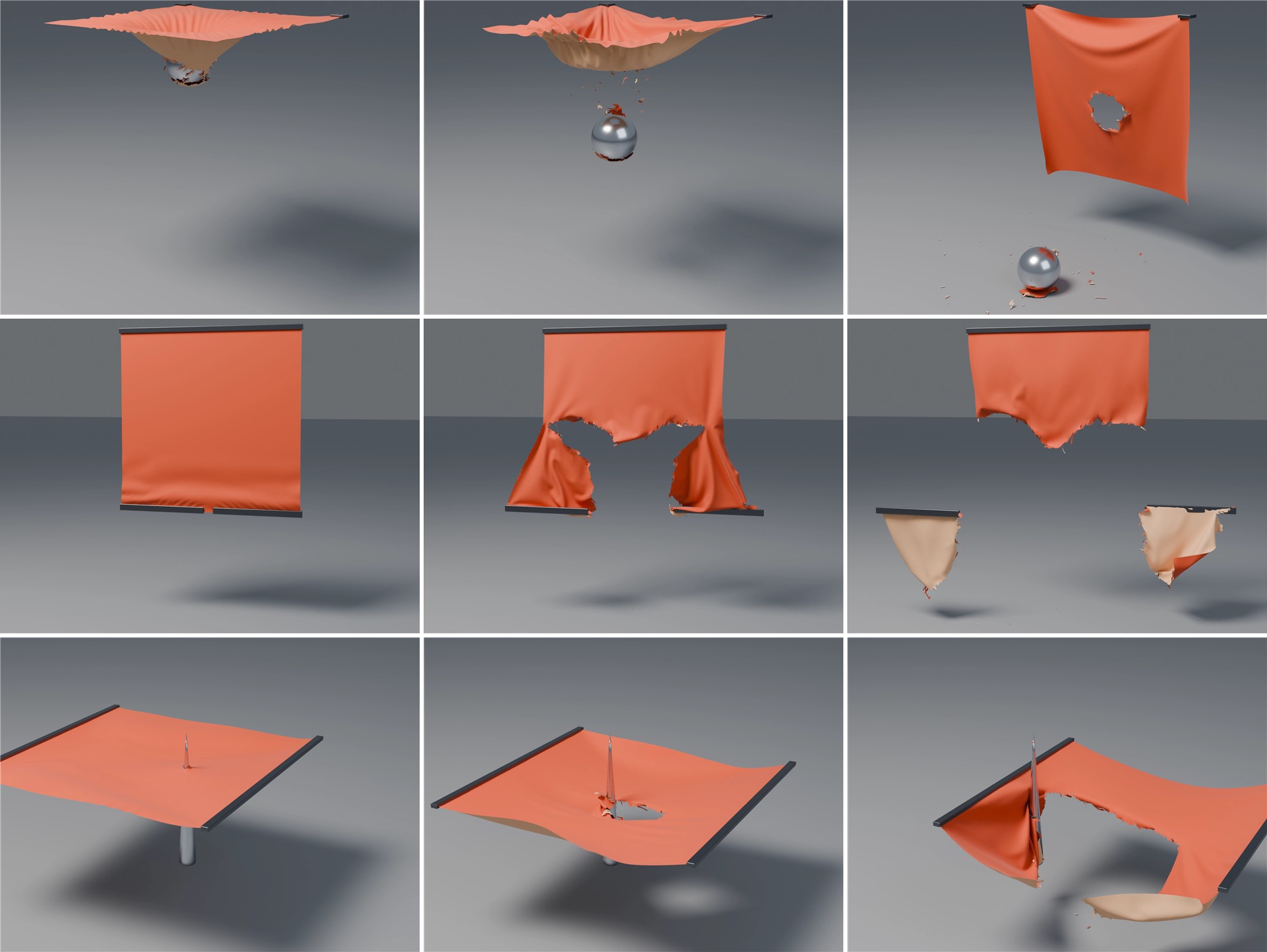}
    \caption{Cloth tearing. Top: a ball goes through the sheet. Middle: two grips pull the bottom edge apart. Bottom: the sheet moves down onto a fixed spike and then sideways. Time runs from left to right.}
    \label{fig:tearing}
\end{figure}

\begin{figure}[t]
    \centering
    \includegraphics[width=\linewidth]{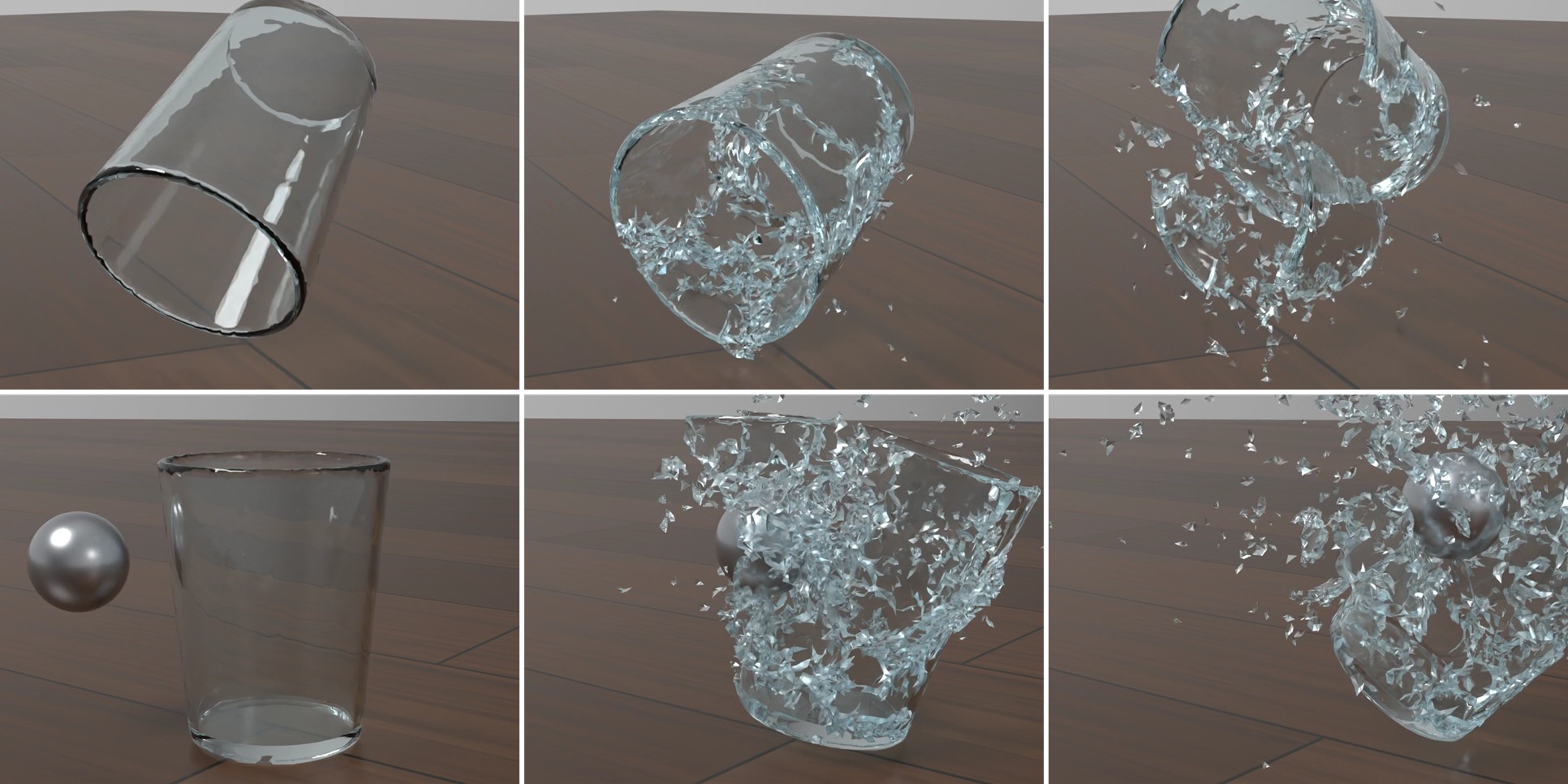}
    \caption{Glass shatter. Top: the cup hits the floor. Bottom: a ball hits the cup. Time runs from left to right.}
    \label{fig:glass}
\end{figure}

\textbf{Fracture.} In a fracture simulation, the mesh topology changes during the run. As a proof of concept, we test \method on two such examples. The network is not trained again, and its training set has no fracture. In \cref{fig:tearing}, a sheet with $23{,}987$ vertices tears along its mesh edges. We cut an edge when the stretch across it is larger than a threshold. In \cref{fig:glass}, a cup with $10{,}109$ vertices and $39{,}070$ tetrahedra breaks along the faces between its tetrahedra. A face breaks when the tensile stress across it is larger than its strength. \method uses 30 iterations for each time step. The glass example uses a Young's modulus of $400$\,MPa and a time step of $25\,\mu$s.

Although trained without DAT, \method continues to reduce the residual after DAT modifies its iterates (\cref{eq:node_update_dat}), showing that it is not tied to the exact update trajectory seen during training (\cref{fig:residual}).

\begin{figure}
    \centering
    \includegraphics[width=\linewidth]{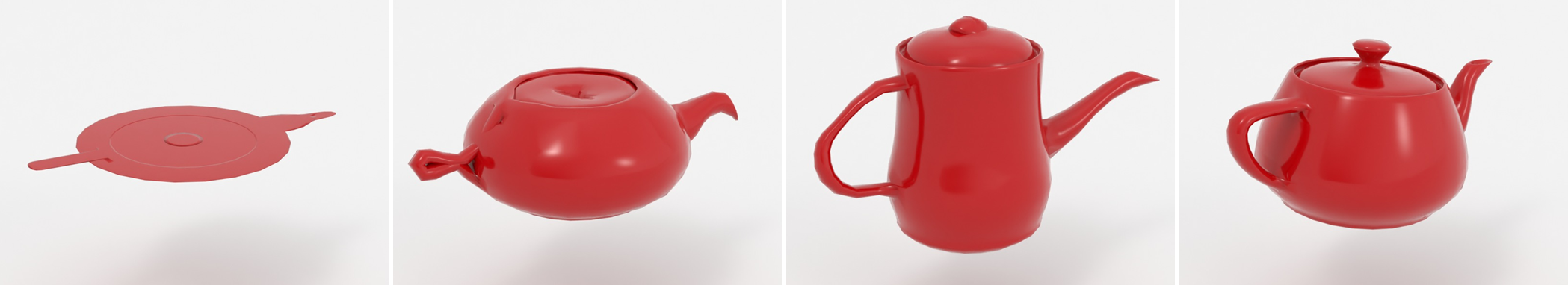}

    \makebox[\linewidth][c]{\scriptsize%
        \makebox[0.25\linewidth][c]{$t=0$\,s}%
        \makebox[0.25\linewidth][c]{$0.01$\,s}%
        \makebox[0.25\linewidth][c]{$0.033$\,s}%
        \makebox[0.25\linewidth][c]{$4$\,s}%
    }
    \caption{Recovery from a flattened state. A teapot (10\,kPa) starts fully flattened, with every tetrahedron degenerate; \method with 30 iterations per time step restores its rest shape.}
    \label{fig:teapot}
\end{figure}

\newsavebox{\materialimg}

\begin{figure}[t]
  \centering
  \sbox{\materialimg}{%
    \includegraphics[
      width=\dimexpr\linewidth-1.2em-2pt\relax
    ]{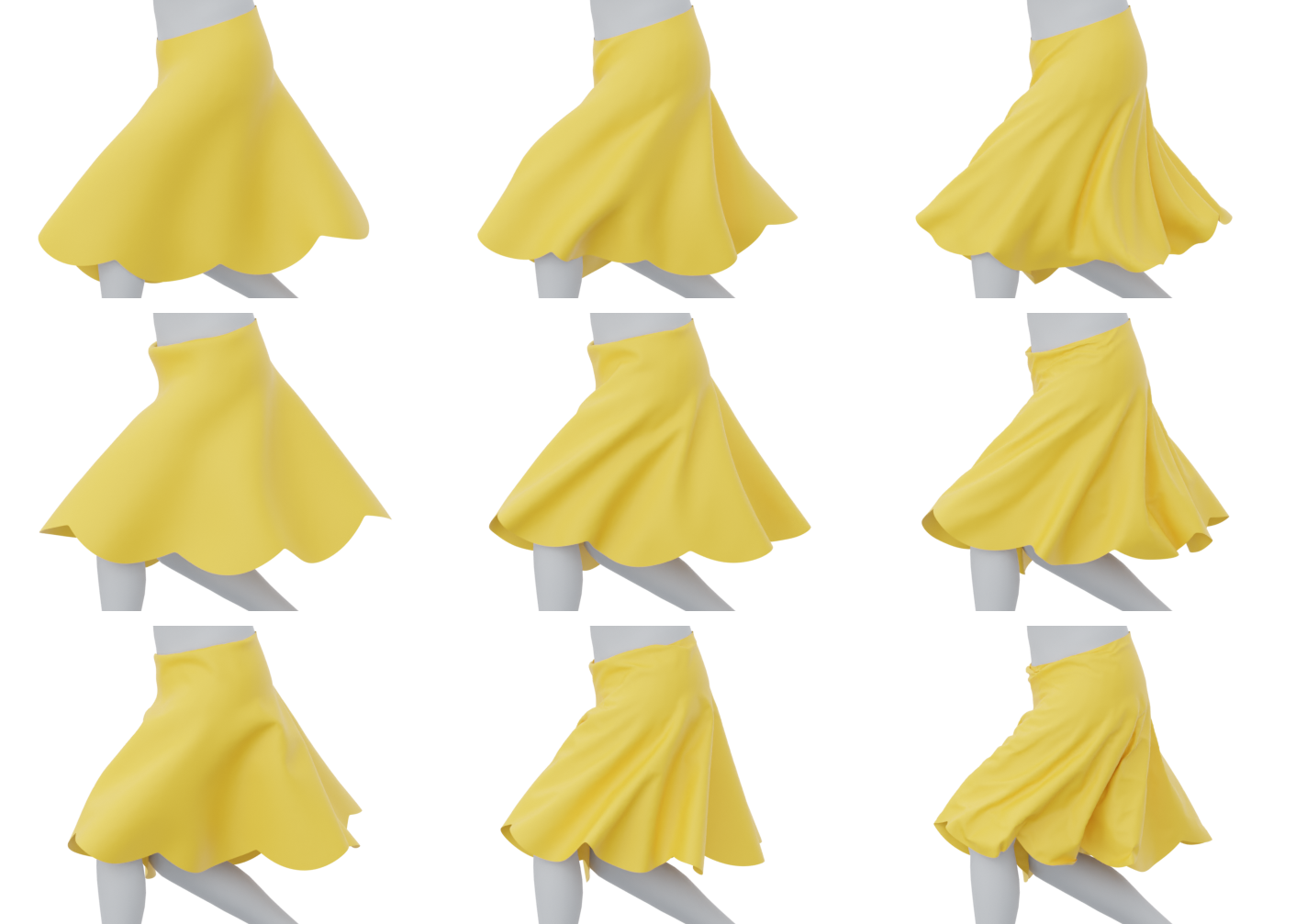}%
  }
  \newcommand{\matrow}[1]{%
    \vbox to \dimexpr\ht\materialimg/3\relax{%
      \vfil
      \hbox to 1.2em{%
        \hfil
        \rotatebox{90}{$\mu,\lambda=#1$}%
        \hfil
      }%
      \vfil
    }%
  }

  \begin{tabular}{@{}c@{\hspace{2pt}}c@{}}
    &
    \makebox[\wd\materialimg]{%
      \makebox[\dimexpr\wd\materialimg/3\relax]{$k_b=0.1$}%
      \makebox[\dimexpr\wd\materialimg/3\relax]{$k_b=0.01$}%
      \makebox[\dimexpr\wd\materialimg/3\relax]{$k_b=0.001$}%
    } \\[2pt]
    \vbox to \ht\materialimg{%
      \matrow{10}%
      \matrow{100}%
      \matrow{1000}%
    }
    &
    \usebox{\materialimg}
  \end{tabular}
  \caption{Generalization to different material parameters.
  The same trained \method network produces distinct folds and
  wrinkle patterns under varying bending stiffness $k_b$
  and membrane parameters $\mu$ and $\lambda$.}
  \label{fig:qualitative_moderate_bending}
\end{figure}

\subsection{Comparison with Existing Methods}
\label{subsubsec:qualitative_comparison}
\begin{figure*}[t]
\centering
\setlength{\tabcolsep}{0.5pt}
\begin{tabular}{@{}c*{10}{c}@{}}
 & \shortstack{{\scriptsize ContourCraft}\\{\scriptsize $1/30$ s}} & \shortstack{{\scriptsize ContourCraft}\\{\scriptsize $1/300$ s}} & \shortstack{{\scriptsize SENC}\\{\scriptsize $1/30$ s}} & \shortstack{{\scriptsize SENC}\\{\scriptsize $1/300$ s}} & \shortstack{{\scriptsize ClothTransformer}\\{\scriptsize $1/60$ s}} & \shortstack{{\scriptsize VBD}\\{\scriptsize $1/300$ s, 5 iter.}} & \shortstack{{\scriptsize VBD}\\{\scriptsize $1/300$ s, 20 iter.}} & \shortstack{{\scriptsize GIPC}\\{\scriptsize $1/300$ s}} & \shortstack{{\scriptsize \method (ours)}\\{\scriptsize $1/300$ s, 5 iter.}} & \shortstack{{\scriptsize \method (ours)}\\{\scriptsize $1/300$ s, 20 iter.}} \\[-2pt]
\raisebox{.06\textwidth}[0pt][0pt]{%
  \rotatebox[origin=c]{90}{%
    \shortstack[c]{%
      \scriptsize Two layers%
    }%
  }%
}
 & \shortstack{\includegraphics[width=.093\textwidth]{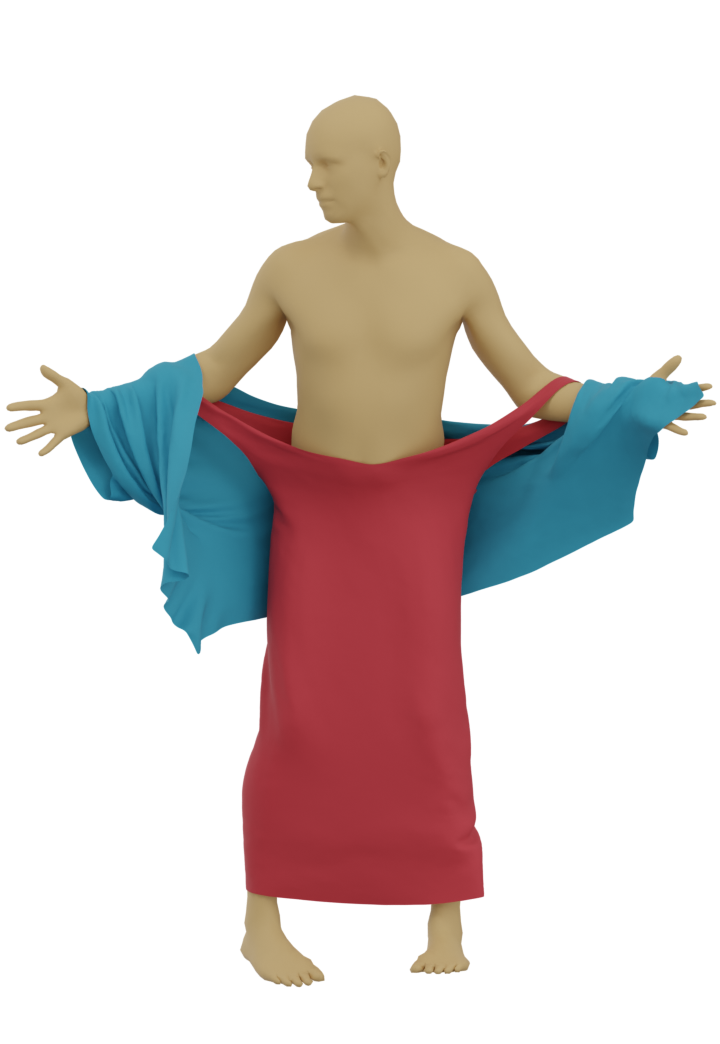}}
 & \shortstack{\includegraphics[width=.073\textwidth]{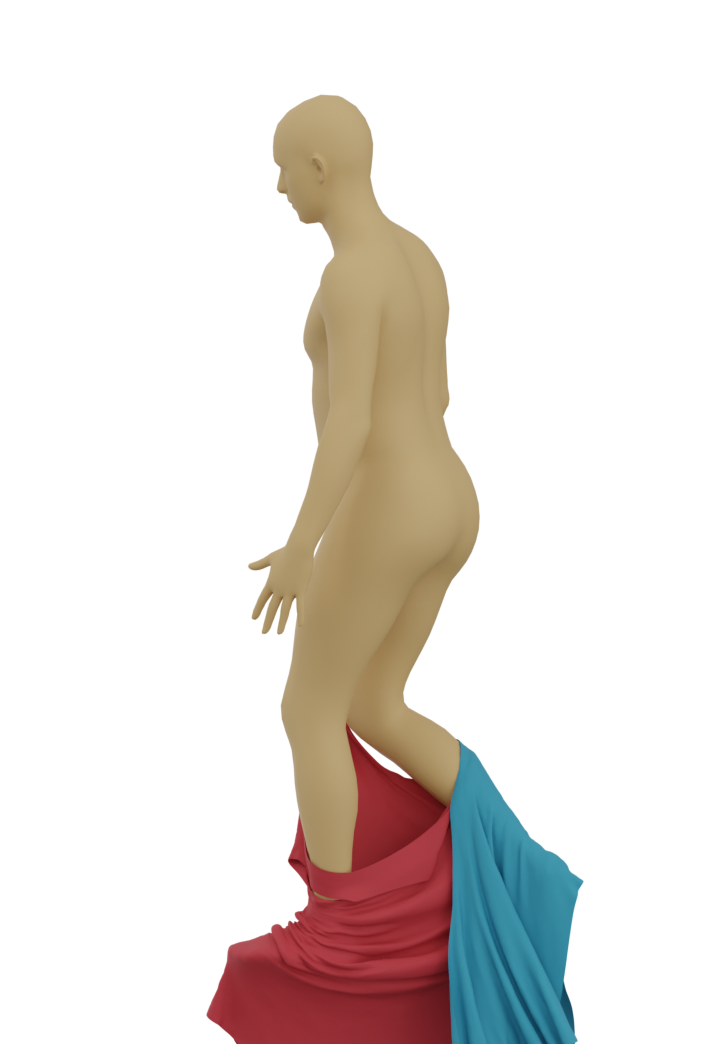}\\{\scriptsize Slides off after}\\{\scriptsize $t=1.13$ s}}
 & \shortstack{\includegraphics[width=.093\textwidth]{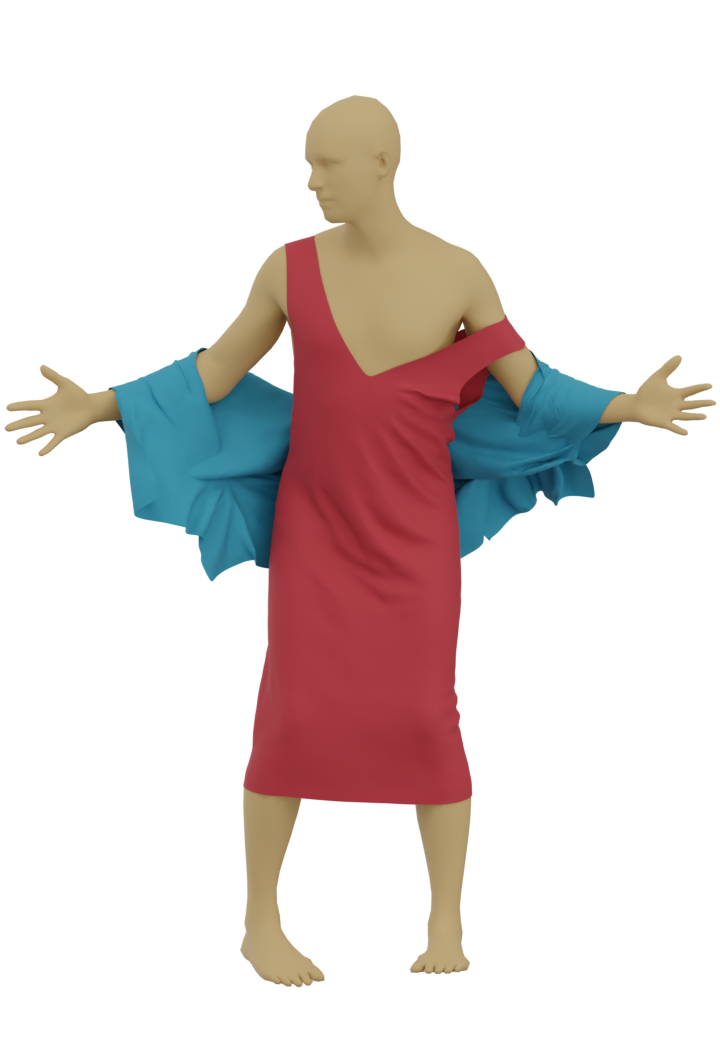}}
 & \shortstack{\includegraphics[width=.073\textwidth]{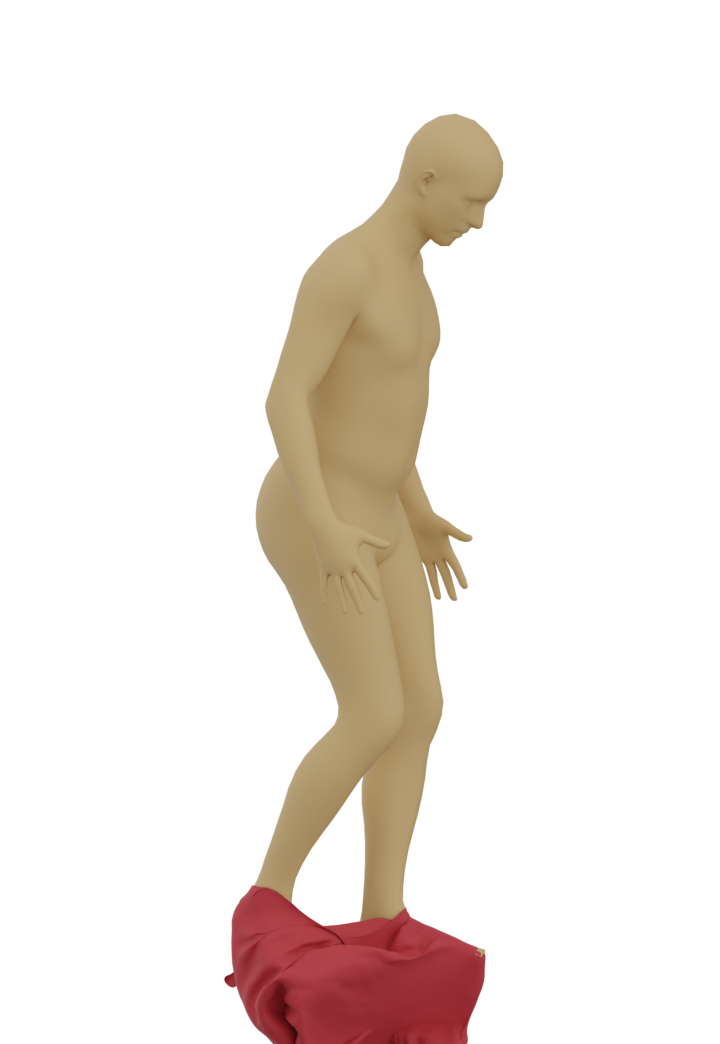}\\{\scriptsize Slides off after}\\{\scriptsize $t=8.90$ s}}
 & \shortstack{\includegraphics[width=.073\textwidth]{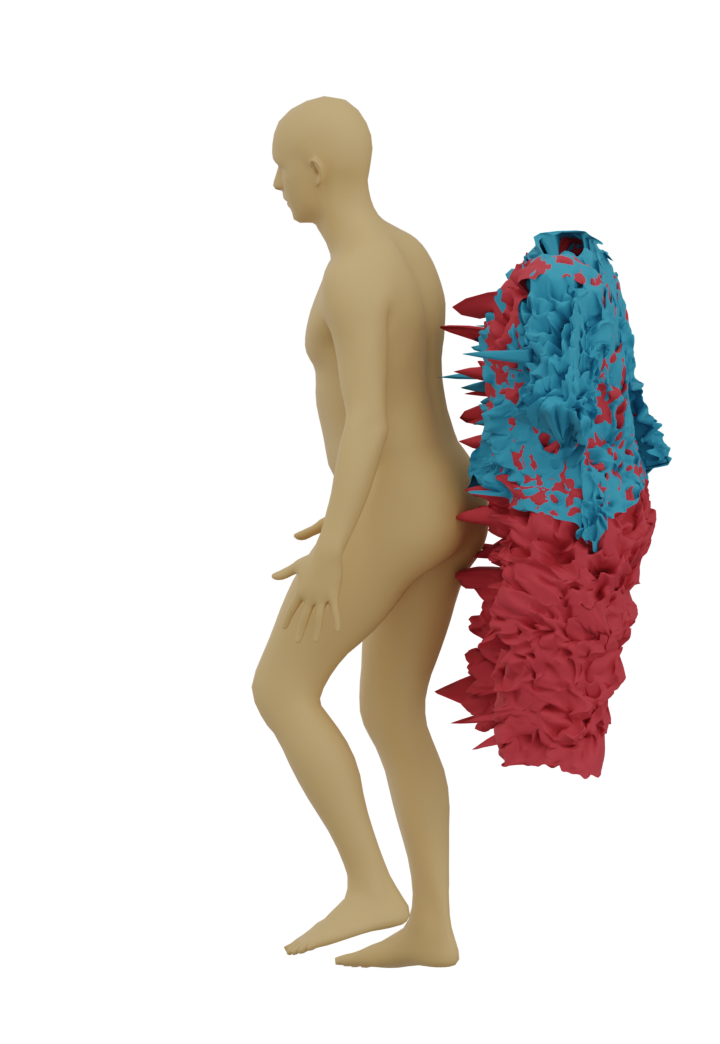}\\{\scriptsize Fails at}\\{\scriptsize $t=0.73$ s}}
 & \shortstack{\includegraphics[width=.073\textwidth]{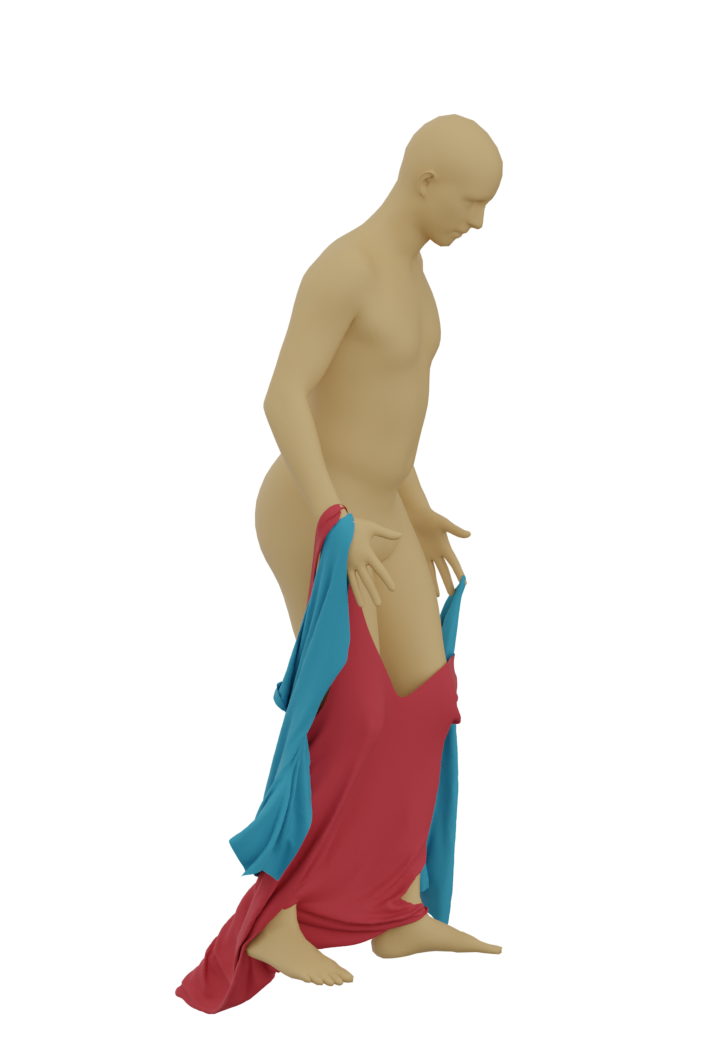}\\{\scriptsize Slides off after}\\{\scriptsize $t=8.83$ s}}
 & \shortstack{\includegraphics[width=.093\textwidth]{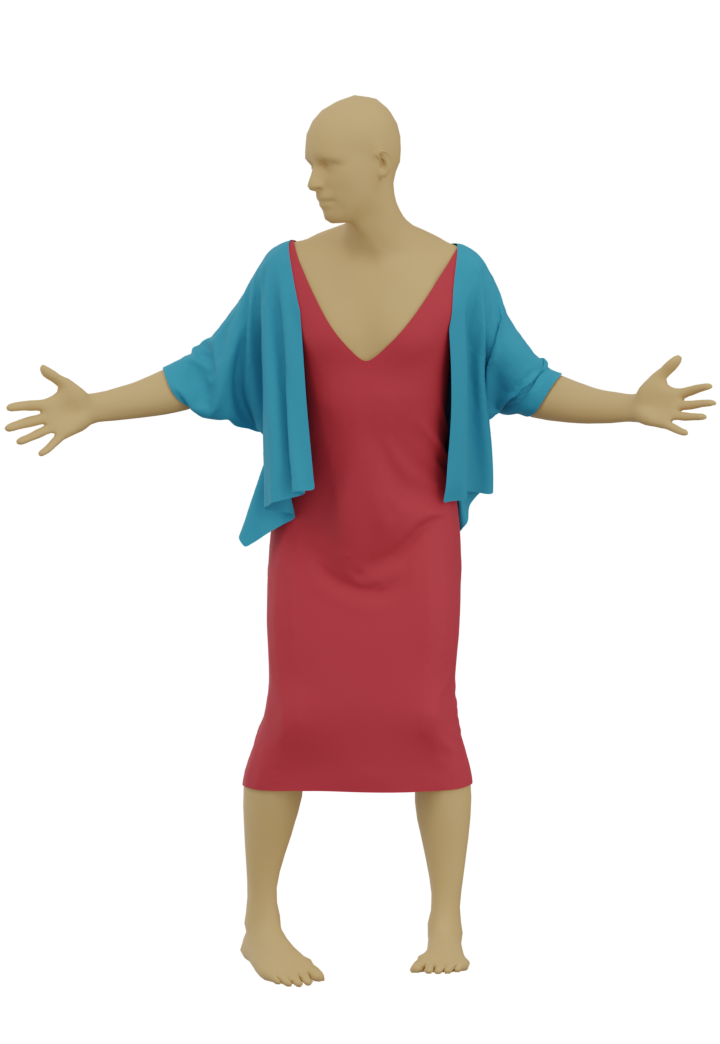}}
 & \shortstack{\includegraphics[width=.093\textwidth]{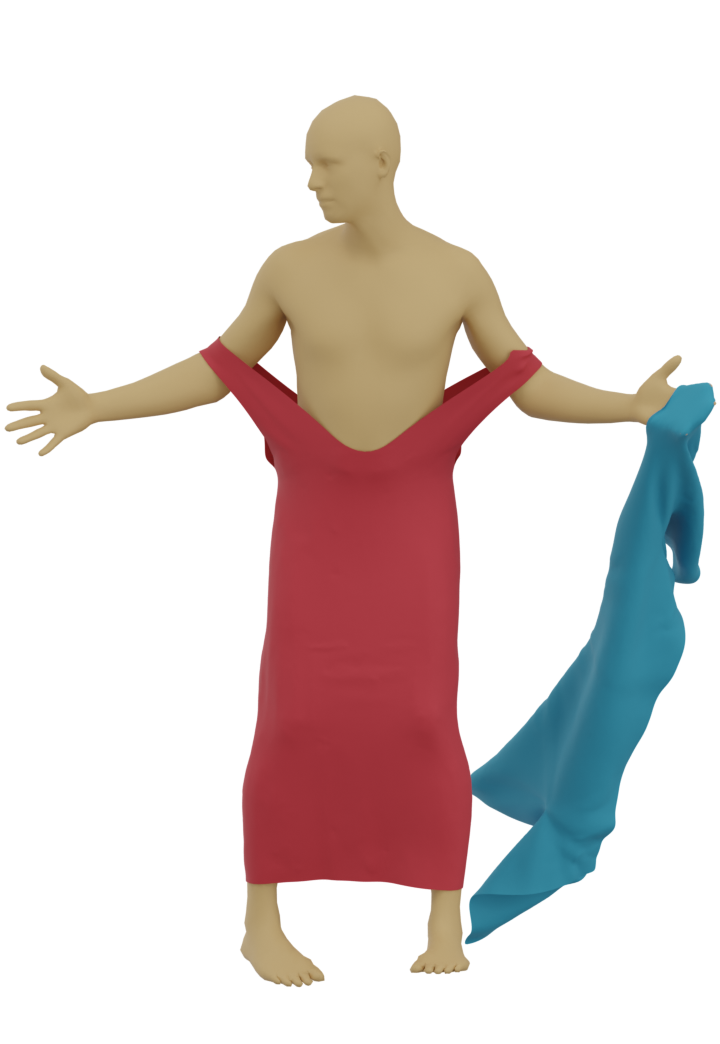}}
 & \shortstack{\includegraphics[width=.093\textwidth]{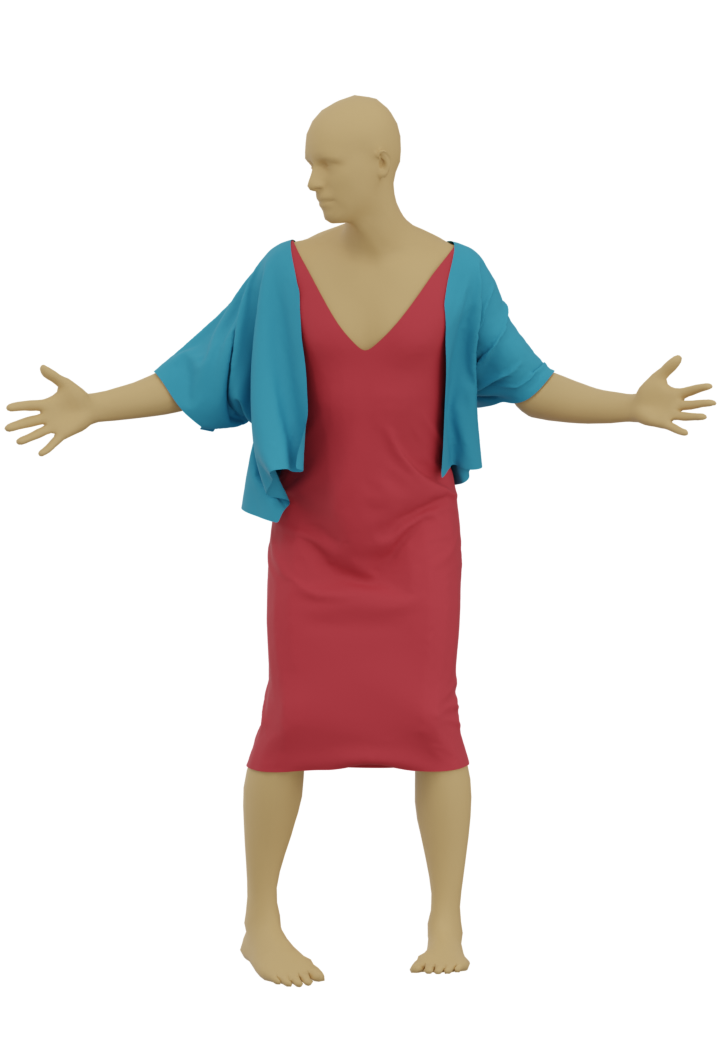}}
 & \shortstack{\includegraphics[width=.093\textwidth]{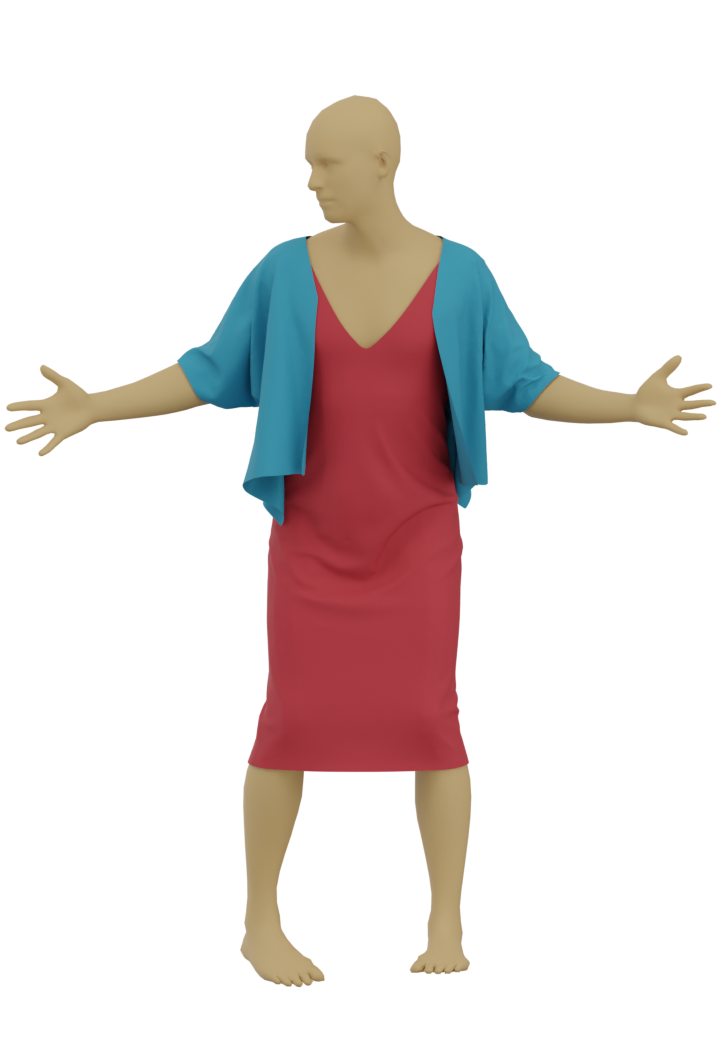}} \\[-2pt]
\raisebox{.06\textwidth}[0pt][0pt]{%
  \rotatebox[origin=c]{90}{%
    \shortstack[c]{%
      \scriptsize Breakdancing\\[-2pt]
      \scriptsize $t=26.33$ s%
    }%
  }%
}
 & \shortstack{\includegraphics[width=.093\textwidth]{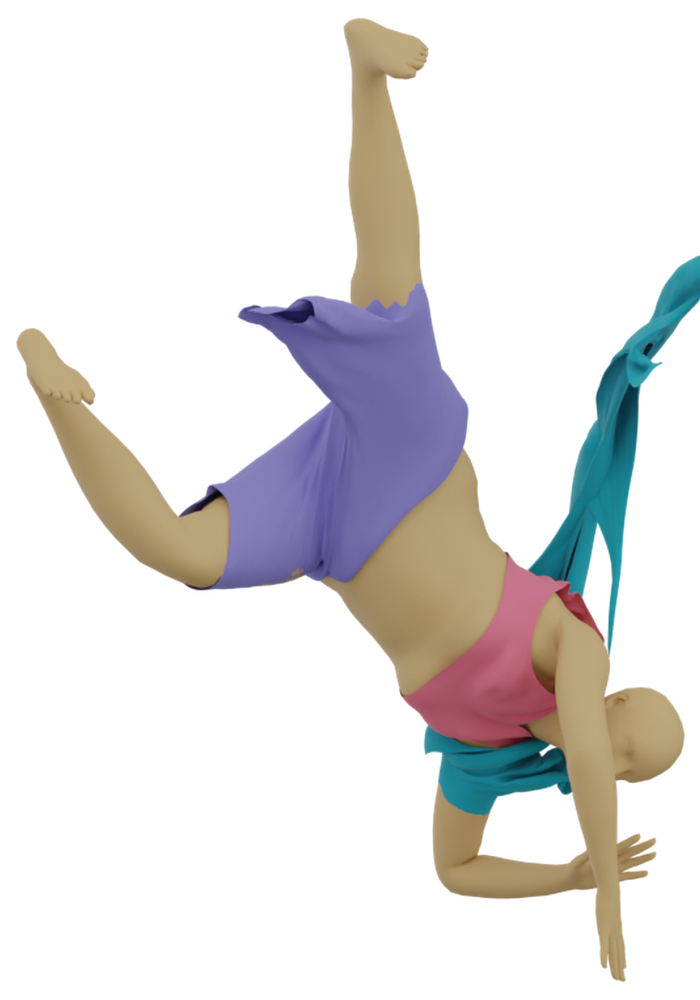}}
 & \shortstack{\includegraphics[width=.093\textwidth]{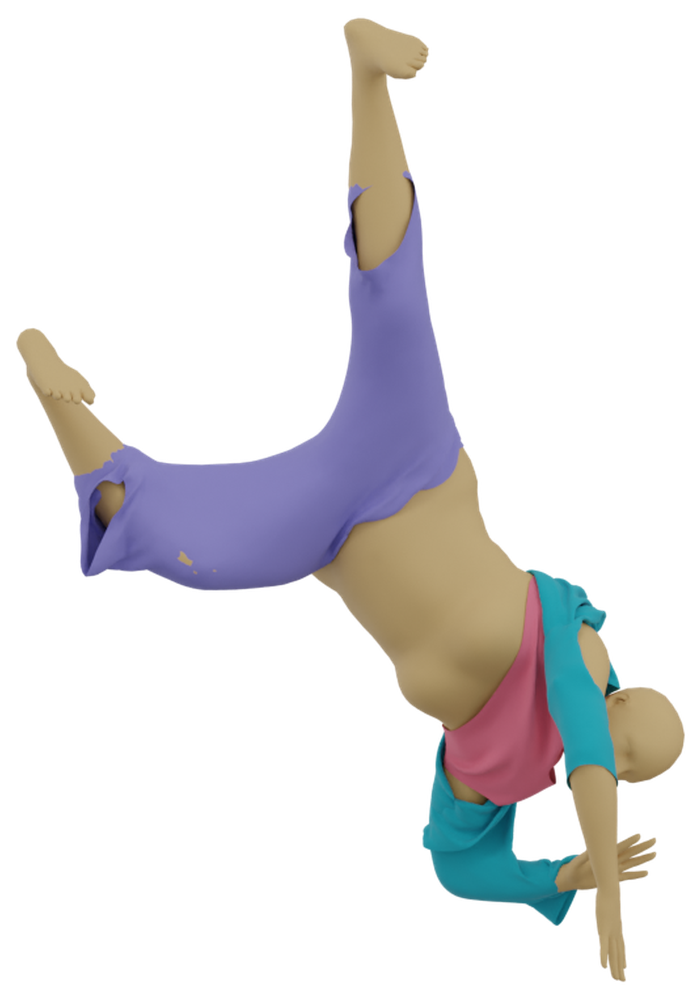}}
 & \shortstack{\includegraphics[width=.093\textwidth]{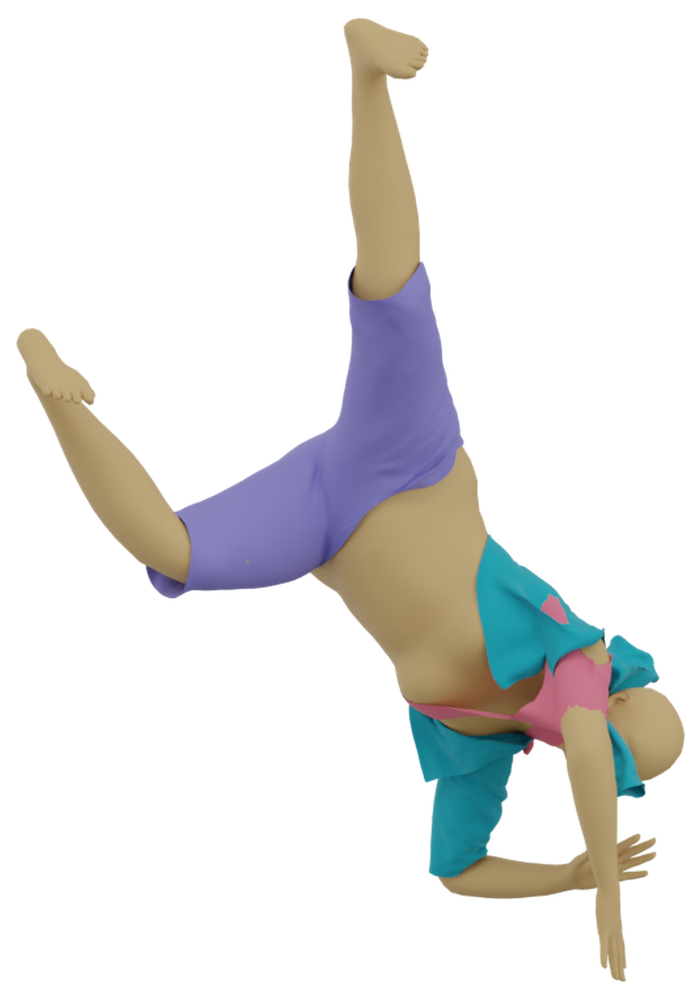}}
 & \shortstack{\includegraphics[width=.093\textwidth]{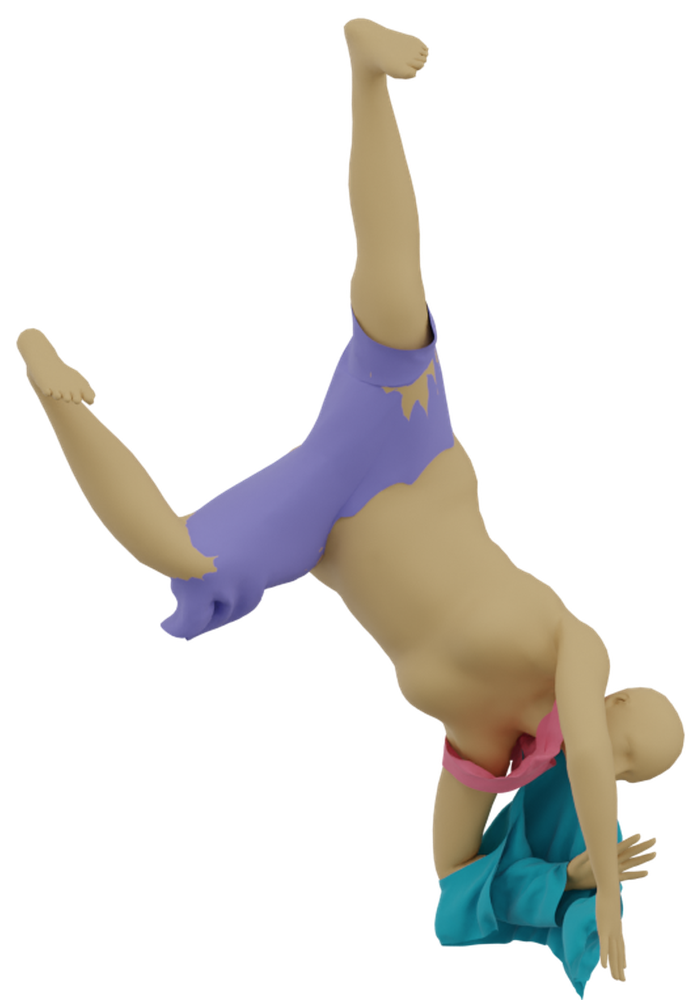}}
 & \shortstack{\includegraphics[width=.073\textwidth]{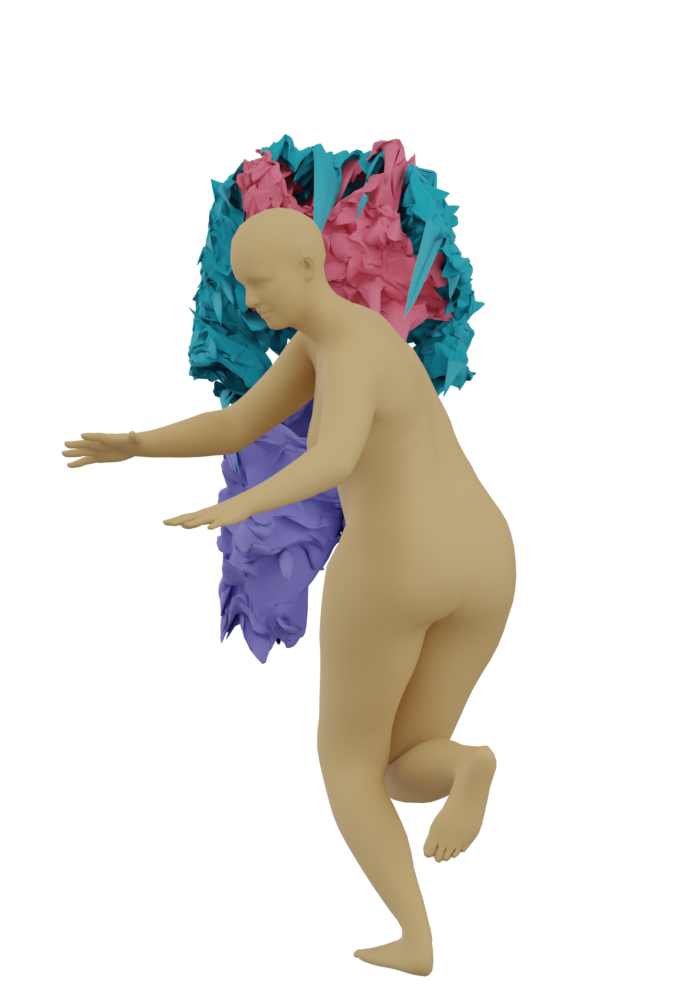}\\{\scriptsize OOM after}\\{\scriptsize $t=13.02$ s}}
 & \shortstack{\includegraphics[width=.073\textwidth]{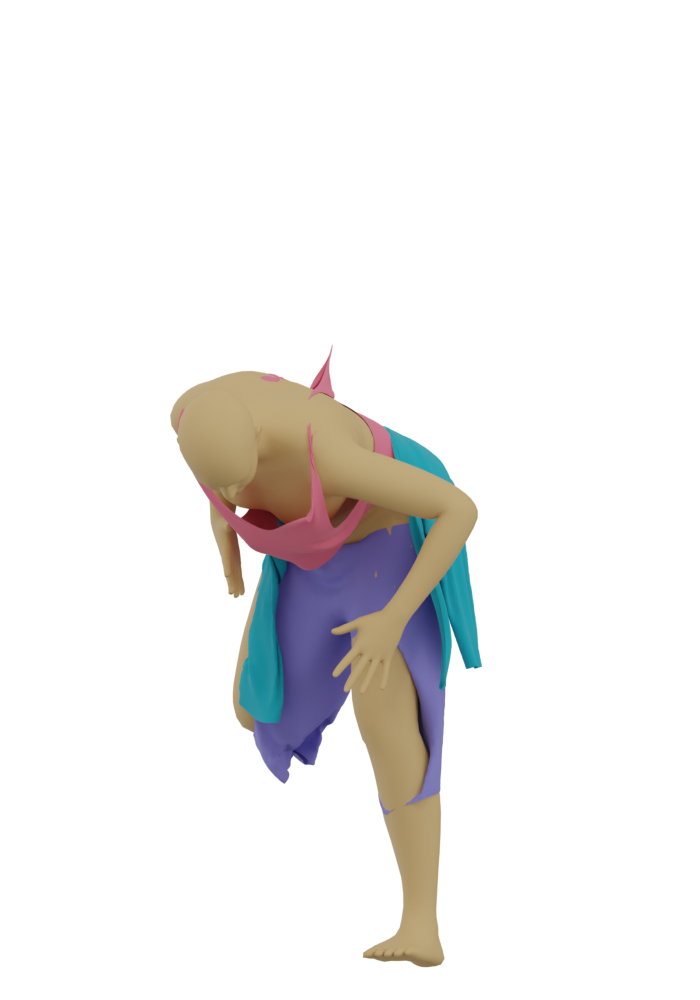}\\{\scriptsize NaN after}\\{\scriptsize $t=7.10$ s}}
 & \shortstack{\includegraphics[width=.073\textwidth]{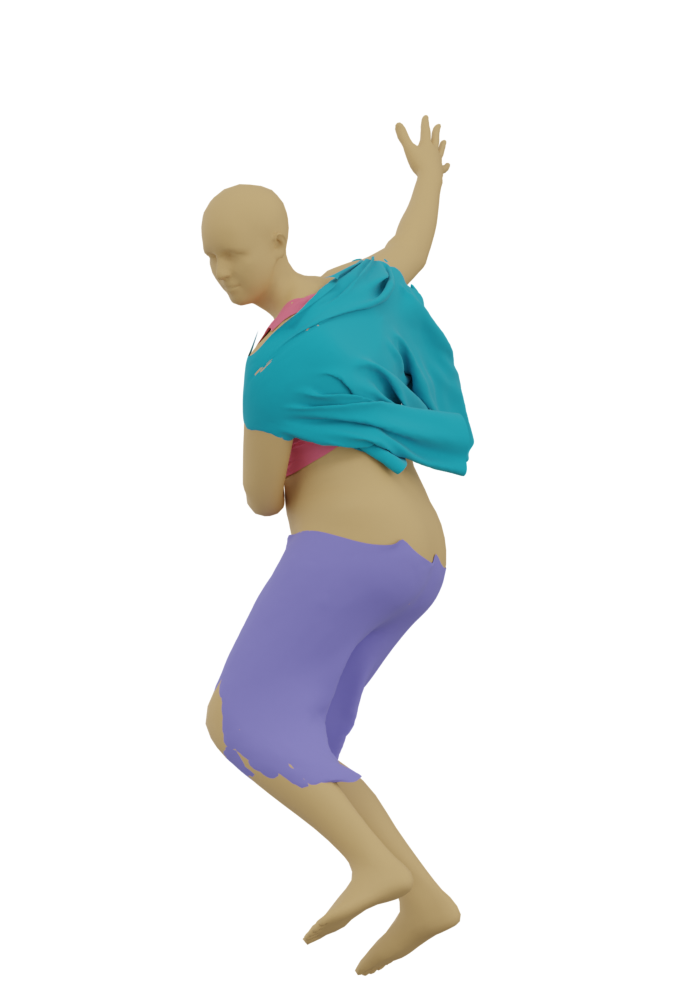}\\{\scriptsize NaN after}\\{\scriptsize $t=11.60$ s}}
 & \shortstack{\includegraphics[width=.093\textwidth]{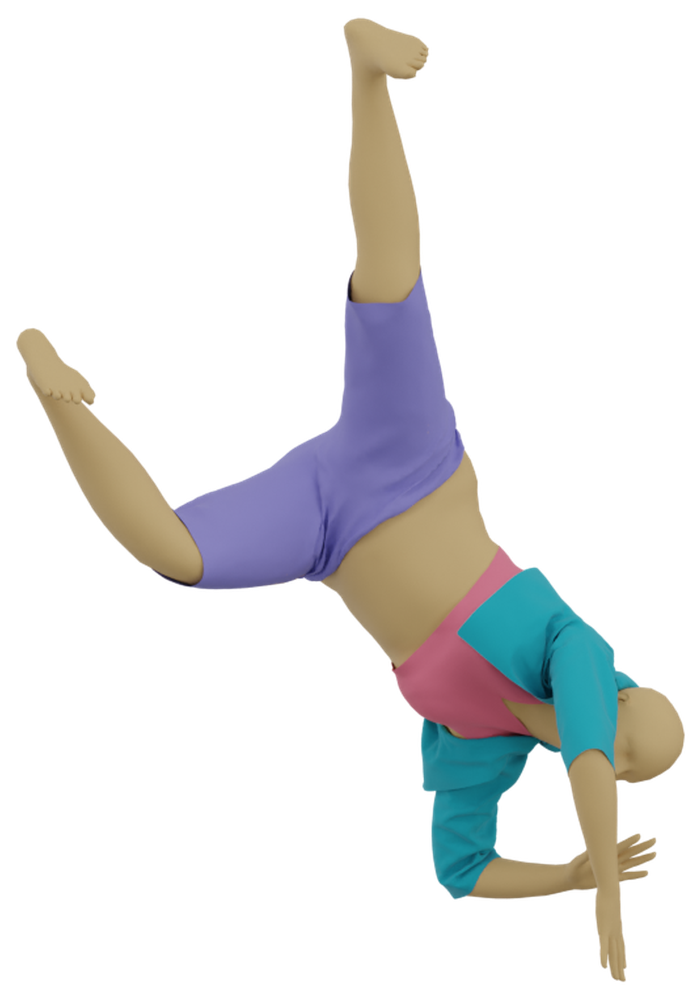}}
 & \shortstack{\includegraphics[width=.073\textwidth]{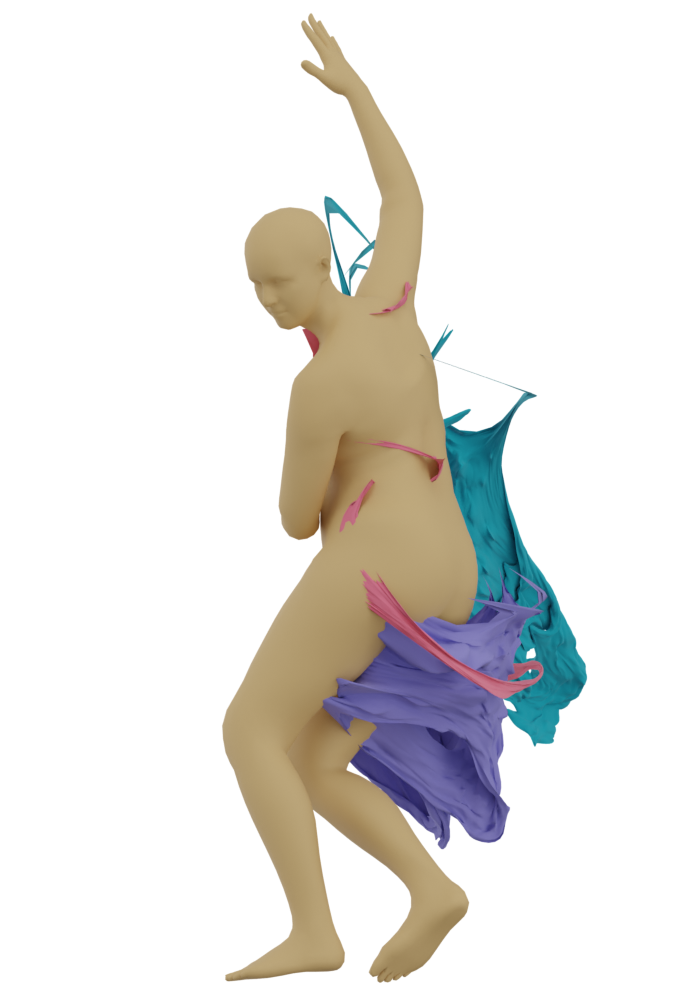}\\{\scriptsize NaN after}\\{\scriptsize $t=11.63$ s}}
 & \shortstack{\includegraphics[width=.093\textwidth]{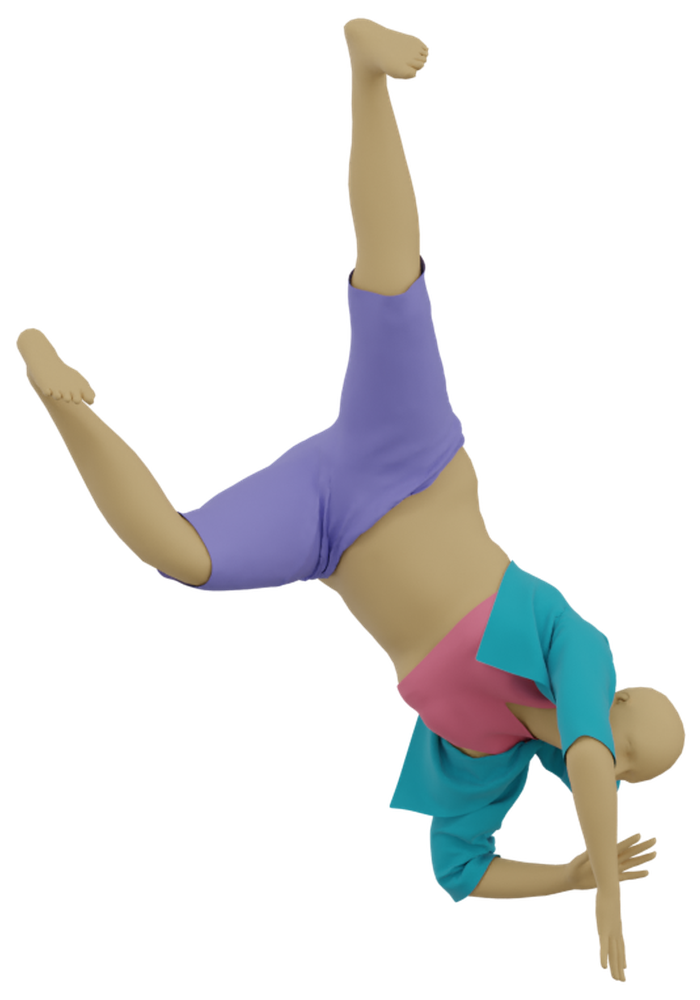}} \\[-2pt]
\end{tabular}\par
\caption{Comparisons on Two layers (top) and Breakdancing (bottom, \cy{Change! t} $t=26.33$ s). Failing runs are shown at their failure time.}
\label{fig:comparison300}
\end{figure*}

\Cref{fig:comparison300} and \cref{tab:comparison300} compare \method against ContourCraft~\cite{grigorev2024contourcraft}, SENC~\cite{liao2024senc}, ClothTransformer~\cite{zhang2026clothtransformer}, VBD~\cite{anka2024vbd}, and GIPC~\cite{gipc2024} on the two-layer outfit and breakdancing sequences. 
For a fair comparison, we retrain ContourCraft and SENC at \method's time step ($1/300$\,s) and report both original and retrained models; ClothTransformer uses its released checkpoint ($1/60$\,s). 

With their original time step ($1/30$\,s), the one-shot simulators (ContourCraft, SENC) produce hundreds to thousands of intersections per frame and visibly broken garments on both sequences; the only exception is ContourCraft on the two-layer outfit, which is nearly intersection-free. Retraining at $1/300$\,s does not remove the intersections, and on the two-layer outfit both retrained models also let the garments slide down the body, after $1.1$\,s and $8.9$\,s (\cref{fig:comparison300}); the retrained SENC is in addition $8$--$9\times$ slower. ClothTransformer fails on both sequences. VBD avoids cloth--cloth intersections but penetrates the body, with 5 iterations lets the two-layer outfit slide down after $8.8$\,s, and fails on breakdancing. GIPC remains penetration-free but takes seconds per frame.

In contrast, \method has zero intersections in every run it completes. On the two-layer outfit, just 5 iterations make it the fastest method, faster than real-time, and already resolve friction well enough to hold both garments in place, where VBD at the same budget lets them slide down. A friction sweep for our method is shown in \cref{fig:friction}. On the breakdancing sequence, 5 iterations are insufficient to track the rapid inverted motion: the cloth locks and the simulation eventually diverges. Increasing the budget to 20 iterations completes the sequence penetration-free and without locking, while remaining two orders of magnitude faster than GIPC. This flexibility to trade computation for robustness is unavailable to any of the one-shot methods.

\begin{figure}
  \centering
  \includegraphics[width=1\linewidth]{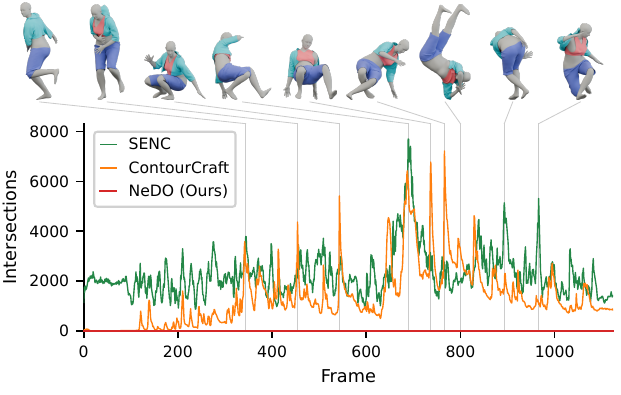}
  \caption{Intersecting triangle pairs over the Breakdancing sequence, with representative poses above the plot. The curves show SENC, ContourCraft, and \method.}
  \label{fig:intersections}
\end{figure}

\Cref{fig:intersections} further tracks intersections frame by frame on Breakdancing (\cref{fig:comparison300}, bottom), with \method using 20 iterations. All methods start penetration-free, but SENC accumulates intersections from the first frames and ContourCraft after about a hundred. Neither recovers even after the character returns to a standing pose, whereas \method maintains zero intersections throughout.

\definecolor{rankblue}{RGB}{41, 128, 185}
\newcommand{\bestcell}{\cellcolor{rankblue!25}\bfseries}
\newcommand{\secondcell}{\cellcolor{rankblue!10}}      
\definecolor{bloodred}{RGB}{220, 20, 30}
\newcommand{\failedcell}{\cellcolor{bloodred!12}Failed}
\newcommand{\failcell}{\cellcolor{bloodred!12}}

\begin{table}[t]
\centering
\scriptsize
\setlength{\tabcolsep}{3.0pt}
\renewcommand{\arraystretch}{0.8}
\caption{Intersection and performance results. $I_{\mathrm{self}}$, $I_{\mathrm{layer}}$, and $I_{\mathrm{body}}$ are the average numbers of intersecting triangle pairs per frame for cloth self-contact, inter-layer contact, and cloth--body contact.}
\begin{tabular}{lrrrr}
\toprule
Method & $I_{\mathrm{self}}\!\downarrow$ & $I_{\mathrm{layer}}\!\downarrow$ & $I_{\mathrm{body}}\!\downarrow$ & Eff. FPS$\uparrow$ \\
\midrule
\multicolumn{5}{c}{Two layers (\cref{fig:comparison300}, top)} \\
\midrule
ContourCraft ($1/300$\,s)
& 1343.35 & 1.18 & 7.51 & 0.252 \\
ContourCraft ($1/30$\,s)
& \secondcell 0.78 & \secondcell 0.12 & 4.54 & 11.648 \\
SENC ($1/300$\,s)
& 4284.11 & 75.69 & 187.84 & 1.594 \\
SENC ($1/30$\,s)
& 1218.14 & 309.18 & 47.92 & 12.620 \\
ClothTransformer ($1/60$\,s)
& \failcell 20091.10 & \failcell 23946.45 & \failcell 171.82 & \failcell 53.58 \\
VBD ($1/300$\,s; 5 iter.)
& \bestcell 0 & \bestcell 0 & 294.18 & 12.12 \\
VBD ($1/300$\,s; 20 iter.)
& \bestcell 0 & \bestcell 0 & \secondcell 2.28 & 4.67 \\
GIPC ($1/300$\,s)
& \bestcell 0 & \bestcell 0 & \bestcell 0 & 0.282 \\
\method (ours) ($1/300$\,s; 5 iter.)
& \bestcell 0 & \bestcell 0 & \bestcell 0 & \bestcell 64.98 \\
\method (ours) ($1/300$\,s; 20 iter.)
& \bestcell 0 & \bestcell 0 & \bestcell 0 & \secondcell 28.40 \\
\midrule
\multicolumn{5}{c}{Breakdancing (\cref{fig:comparison300}, bottom)} \\
\midrule
ContourCraft ($1/300$\,s)
& \secondcell 544.17 & \secondcell 317.50 & \secondcell 728.20 & 0.288 \\
ContourCraft ($1/30$\,s)
& 1712.97 & 332.97 & 1573.95 & 1.070 \\
SENC ($1/300$\,s)
& 4600.44 & 978.39 & 894.31 & 2.220 \\
SENC ($1/30$\,s)
& 1460.06 & 1223.63 & 868.79 & \secondcell 19.546 \\
ClothTransformer ($1/60$\,s)
& \failedcell & \failedcell & \failedcell & \failedcell \\
VBD ($1/300$\,s; 5 iter.)
& \failedcell & \failedcell & \failedcell & \failedcell \\
VBD ($1/300$\,s; 20 iter.)
& \failedcell & \failedcell & \failedcell & \failedcell \\
GIPC ($1/300$\,s)
& \bestcell 0 & \bestcell 0 & \bestcell 0 & 0.134 \\
\method (ours) ($1/300$\,s; 5 iter.)
& \failedcell & \failedcell & \failedcell & \failedcell \\
\method (ours) ($1/300$\,s; 20 iter.)
& \bestcell 0 & \bestcell 0 & \bestcell 0 & \bestcell 21.55 \\
\bottomrule
\end{tabular}
\label{tab:comparison300}
\end{table}

\begin{figure}[htbp]
    \centering
    \includegraphics[width=\linewidth]{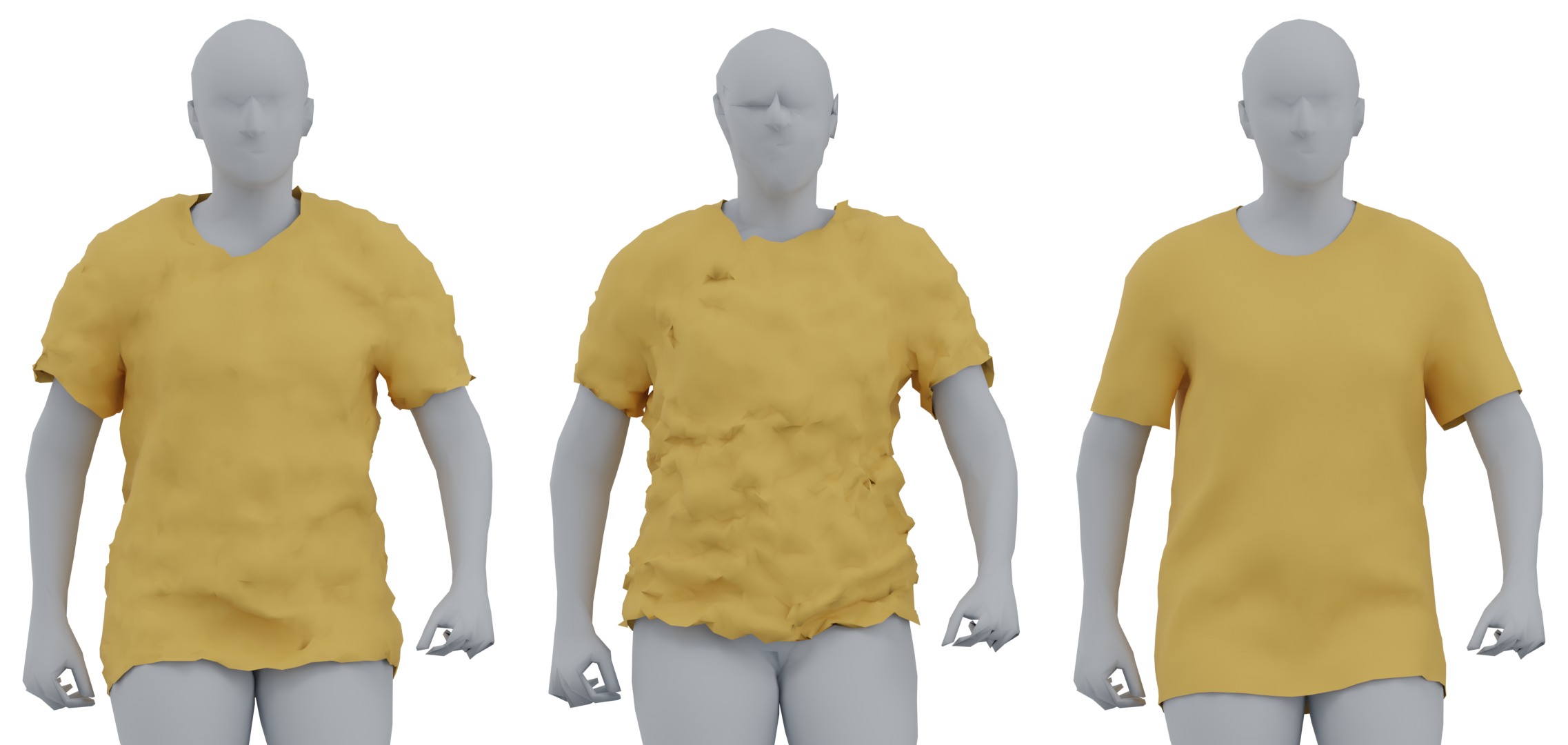}

    \vspace{3pt}
    \noindent
    \makebox[\linewidth][c]{%
        \makebox[0.333\linewidth][c]{ClothTransformer}%
        \makebox[0.333\linewidth][c]{\method (1 iter.)}%
        \makebox[0.333\linewidth][c]{\method (2 iter.)}%
    }

    \caption{ClothTransformer~\cite{zhang2026clothtransformer} and \method with 1 and 2 iterations per time step on a T-shirt.}
    \label{fig:ct}
\end{figure}

\noindent\textbf{ClothTransformer.}
\Cref{fig:ct} compares ClothTransformer~\cite{zhang2026clothtransformer} with \method at 1 and 2 iterations per time step on a T-shirt. The ClothTransformer result has a noisy surface. \method with 1 iteration is also noisy, and with 2 iterations the surface is smooth.

\begin{figure*}
    \centering
    \begin{tikzpicture}
        \node[anchor=south west, inner sep=0] (img)
            at (0.145\linewidth, 0) {
            \includegraphics[width=0.78\linewidth]{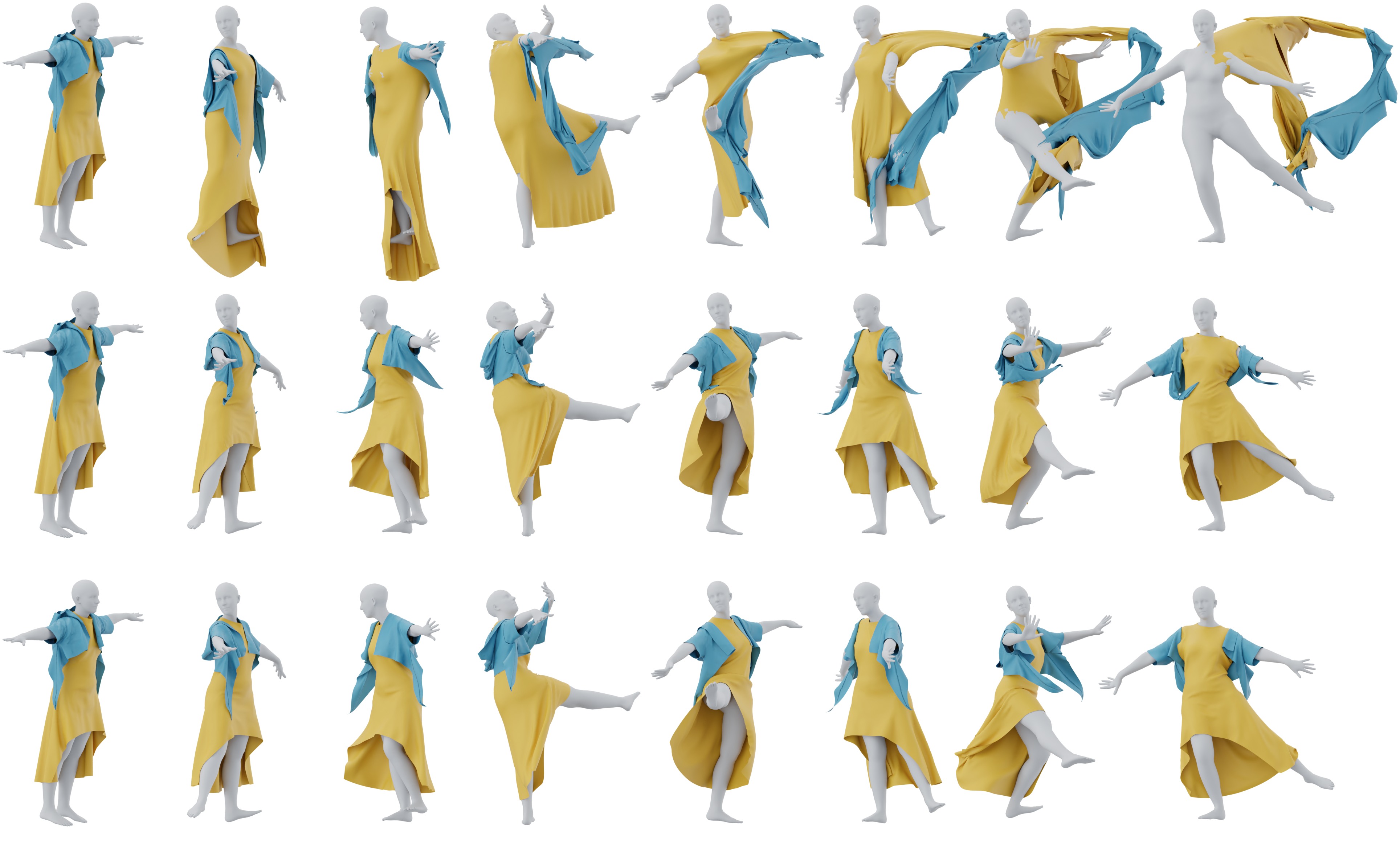}
        };

        \foreach \i in {0,...,7} {
            \pgfmathsetmacro{\x}{(\i+0.5)/8}
            \node[anchor=north, font=\small]
                at ($(img.south west)!\x!(img.south east)+(0,-0.12cm)$)
                {$t=\i\,\mathrm{s}$};
        }

        \foreach \name [count=\i from 0] in {ContourCraft,VBD,NeDO} {
            \pgfmathsetmacro{\y}{(\i+0.5)/3}
            \node[anchor=east, font=\small]
                at ($(img.north west)!\y!(img.south west)+(-0.12cm,0)$)
                {\name};
        }
    \end{tikzpicture}

    \caption{Full sequence of the comparison with DAT in \cref{fig:cc-vbd-leco-w-ccd-dat}: ContourCraft, VBD, and \method, each combined with DAT, at one-second intervals.}
    \label{fig:cc-vbd-leco-w-dat-full}
\end{figure*}

\noindent\textbf{Filtering a one-shot prediction.}
\Cref{fig:cc-vbd-leco-w-dat-full} shows the full sequence of the DAT comparison in \cref{fig:cc-vbd-leco-w-ccd-dat}, at one-second intervals. With DAT applied to its one-shot prediction, ContourCraft locks: the garments stop following the body, stretch, and by $t=7$\,s have come off it. VBD and \method, which continue iterating from the truncated state, keep both garments on the body throughout.

\subsection{Convergence and Iteration Analysis}
\label{subsec:quantitative}

\begin{figure*}[!htbp]
  \centering
  \includegraphics[width=1\textwidth]{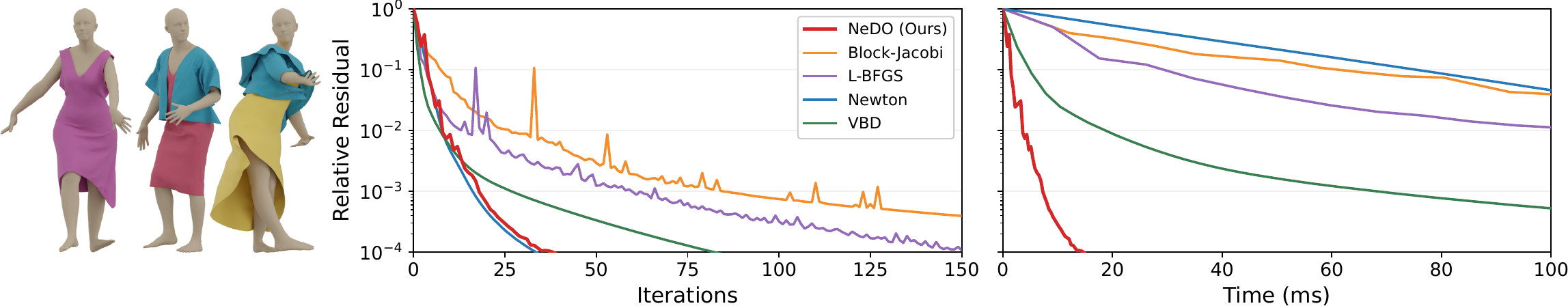}
\caption{Average convergence curves (right) for scenes with single-layer and multi-layer garments (left). All methods run with DAT. Line search is enabled for all methods except NeDO and VBD, which do not require it; the others fail to converge without it. 
}
  \label{fig:residual}
\end{figure*}

We compare \method with Block-Jacobi, L-BFGS, Newton-CG and VBD~\cite{anka2024vbd} across a few representative scenes including single-layer and multi-layer settings shown on the left side of \cref{fig:residual}. The plots report the average relative residuals against iteration count and mean time. 

Per iteration, \method converges comparably to Newton-CG. Each iteration takes only 0.37\,ms, while a VBD iteration takes 2.43\,ms, $6.6\times$ longer. Consequently, at equal wall-clock time, \method reaches a residual two orders of magnitude lower than VBD, three orders lower than L-BFGS, and four orders lower than Newton-CG. The gap in frame rate is smaller (\cref{tab:comparison300}), since VBD uses the same collision detection as \method, a cost both methods pay equally.

\begin{figure}
    \centering
    \includegraphics[width=\linewidth]{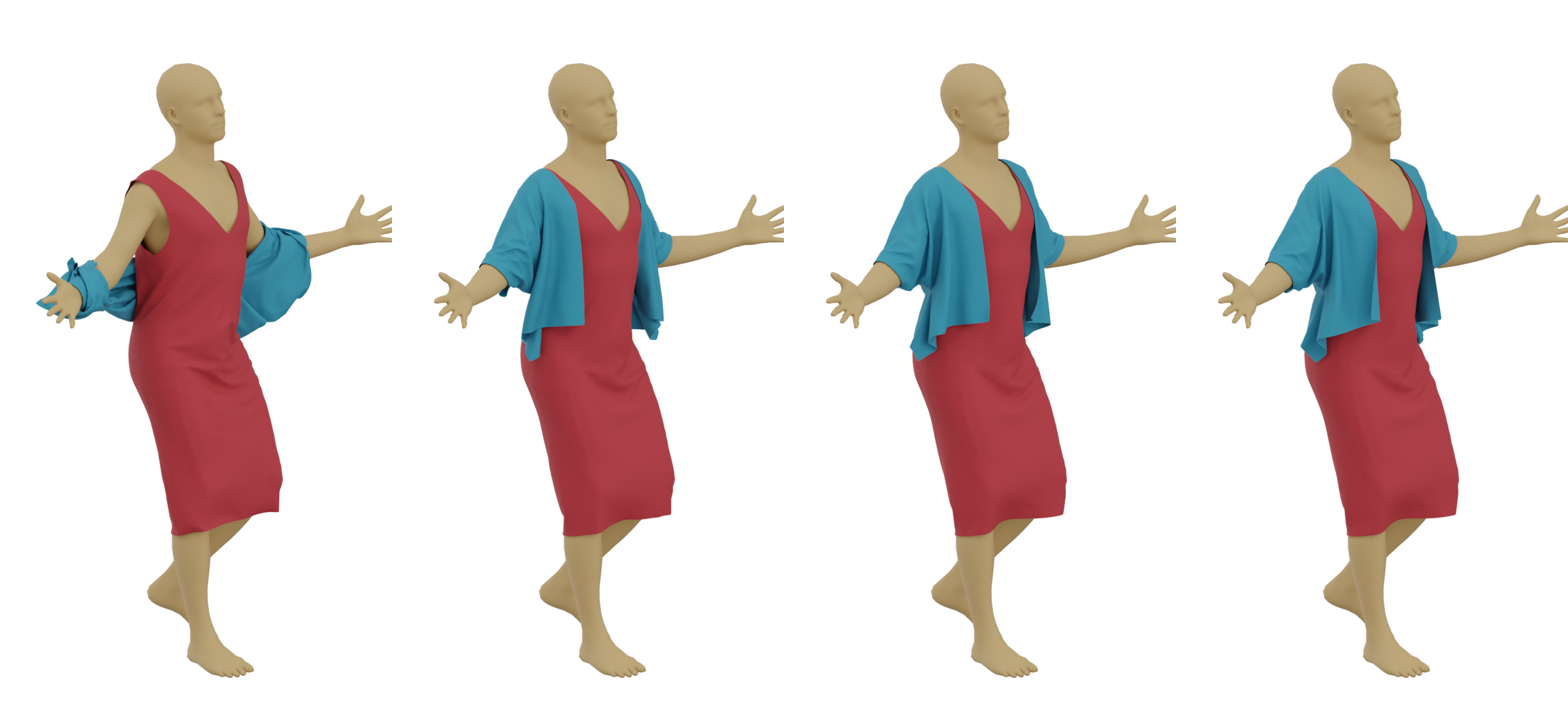}

    \noindent
    \makebox[\linewidth][c]{%
        \makebox[0.25\linewidth][c]{\footnotesize 4 iter., 71 FPS}%
        \makebox[0.25\linewidth][c]{\footnotesize 8 iter., 51 FPS}%
        \makebox[0.25\linewidth][c]{\footnotesize 16 iter., 33 FPS}%
        \makebox[0.25\linewidth][c]{\footnotesize 32 iter., 21 FPS}%
    }

\caption{Effect of iteration budget on the two-layer outfit. From left to right: 4, 8, 16, and 32 iterations per time step.
}
    \label{fig:iteration-sweep}
\end{figure}

\noindent\textbf{Iteration sweep.}
\Cref{fig:iteration-sweep} illustrates the trade-off between visual quality and simulation speed on the two-layer outfit. Increasing the iteration budget produces progressively more natural garment deformation and friction, while reducing the frame rate from 71.25 FPS with 4 iterations to 20.63 FPS with 32 iterations. This allows the iteration budget to be adjusted to balance visual fidelity and computational cost.

\subsection{Robustness to Resolution, Stiffness Ratio, Mass Ratio, and Extreme Deformation}
\label{subsec:robustness}
Traditional solvers each have their characteristic drawbacks; we test \method against each of them below.

\begin{figure}
    \centering
    \definecolor{resNeDO}{RGB}{208,98,94}
    \definecolor{resVBD}{RGB}{93,168,116}
    \begin{tikzpicture}
        \node[anchor=south west, inner sep=0] (img) {\includegraphics[width=0.9\linewidth]{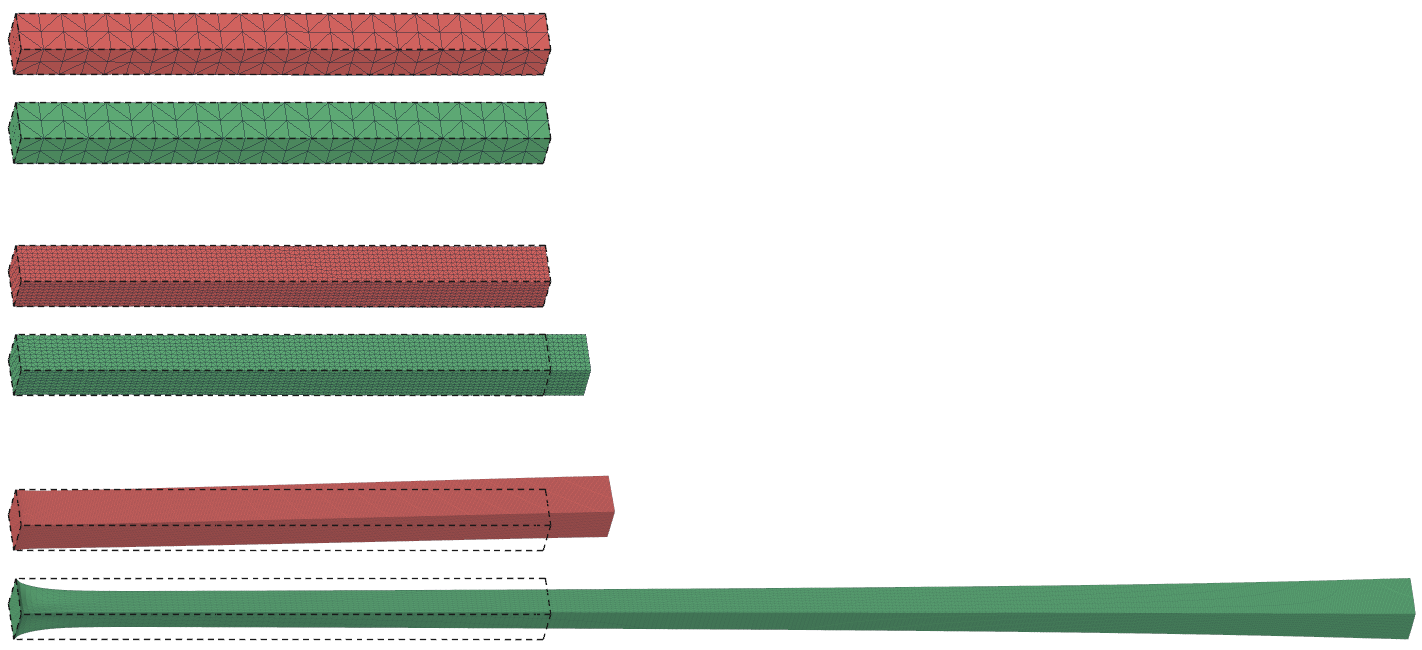}};
        \begin{scope}[x={(img.south east)}, y={(img.north west)}, every node/.style={inner sep=1pt, font=\scriptsize}]
            \node[anchor=west] at (0.46,0.866) {225 vertices};
            \node[anchor=west] at (0.46,0.509) {11K vertices};
            \node[anchor=west] at (0.46,0.212) {501K vertices};
            \fill[resNeDO] (0.76,0.90) rectangle (0.80,0.988);
            \node[anchor=west] at (0.82,0.944) {\method};
            \fill[resVBD] (0.76,0.76) rectangle (0.80,0.848);
            \node[anchor=west] at (0.82,0.804) {VBD};
            \draw[-{Stealth[length=8pt,width=7pt]}, line width=1.6pt] (0.76,0.50) -- (0.96,0.50);
            \node[anchor=south] at (0.86,0.55) {gravity};
        \end{scope}
    \end{tikzpicture}
    \caption{Mesh resolution. A beam fixed at its left end and pulled by gravity (arrow), at $t=2$\,s, solved with 10 iterations per time step at three resolutions. Dashed outline: reference.}
    \label{fig:resolution}
\end{figure}

\noindent\textbf{Mesh resolution.}
Local solvers propagate information a fixed distance per iteration, so at a fixed budget their error grows as the mesh is refined.
\Cref{fig:resolution} hangs a beam under gravity at three resolutions, from 225 to 501K vertices, with 10 iterations per time step.
On the finest mesh VBD's beam is about $160\%$ longer than the reference, while \method's is about $12\%$ longer.
Like VBD, \method's per-vertex update reads only the one-ring neighborhood (plus one global step scale) in each iteration, yet it has learned an update that converges much faster at high resolution.

\begin{figure}
    \centering
                \definecolor{segBlue}{RGB}{66,114,180}\definecolor{segOrange}{RGB}{196,122,36}
    \begin{subfigure}{\linewidth}
        \centering
        \begin{tikzpicture}
            \node[anchor=south west, inner sep=0] (img) {\includegraphics[width=0.8\linewidth]{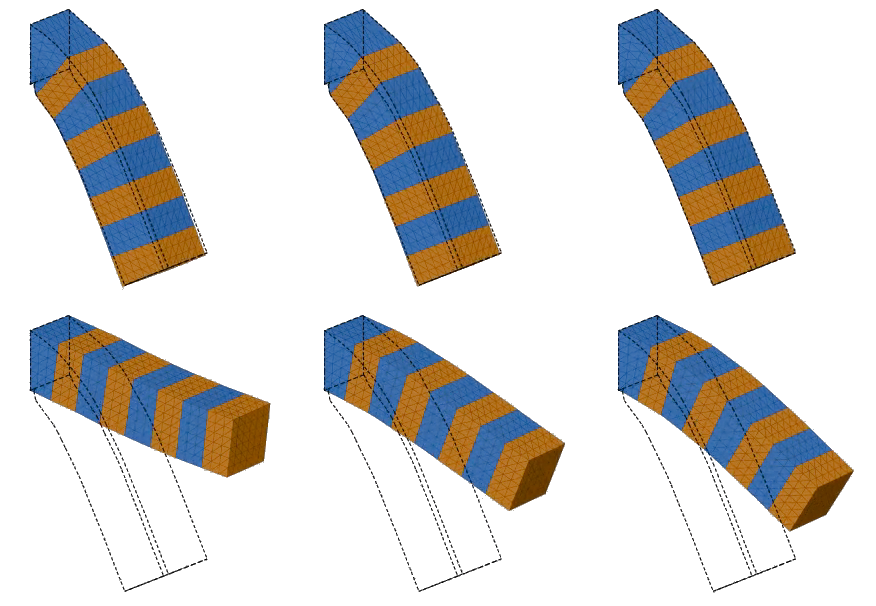}};
            \begin{scope}[x={(img.south east)}, y={(img.north west)}, every node/.style={anchor=north east, inner sep=1pt, font=\scriptsize, align=right}]
                \node[anchor=north east, align=left] at (-0.01,1.0) {(a)};
                \node at (0.333,1.0) {\method, 5 iter.\\5.7\,mm};
                \node at (0.667,1.0) {\method, 10 iter.\\3.1\,mm};
                \node at (1.0,1.0)   {\method, 15 iter.\\1.0\,mm};
                \node at (0.333,0.495) {VBD, 5 iter.\\160.1\,mm};
                \node at (0.667,0.495) {VBD, 10 iter.\\133.4\,mm};
                \node at (1.0,0.495)   {VBD, 15 iter.\\110.2\,mm};
                \node[anchor=west] at (-0.12,0.125) {\textcolor{segBlue}{\rule{1.2ex}{1.2ex}}\,10\,kPa};
                \node[anchor=west] at (-0.12,0.055) {\textcolor{segOrange}{\rule{1.2ex}{1.2ex}}\,1\,MPa};
            \end{scope}
        \end{tikzpicture}
        \phantomsubcaption
        \label{fig:stiffness}
    \end{subfigure}

    \vspace{-10pt}\rule{0.9\linewidth}{0.4pt}\vspace{1pt}

    \begin{subfigure}{\linewidth}
        \centering
        \begin{tikzpicture}
            \node[anchor=south west, inner sep=0] (img) {\includegraphics[width=0.9\linewidth]{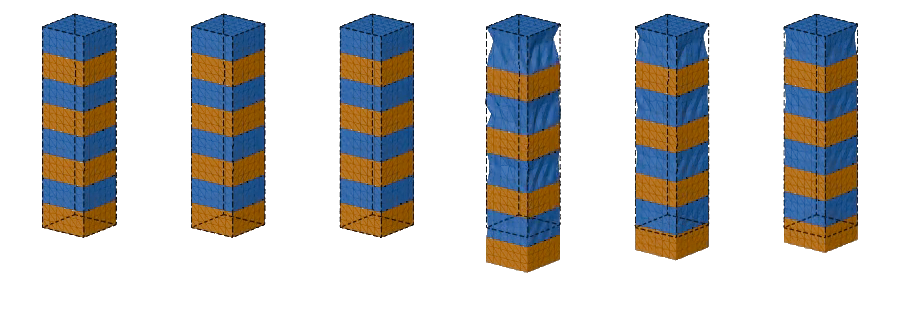}};
            \begin{scope}[x={(img.south east)}, y={(img.north west)}, every node/.style={inner sep=1pt, font=\scriptsize}]
                \node[anchor=south east] at (-0.005,1.03) {(b)};
                \node at (0.25,0.10) {\method};
                \node at (0.835,0.10) {XPBD};
                \node[anchor=south west] at (0.02,1.03) {\textcolor{segBlue}{\rule{1.2ex}{1.2ex}}\,10\,kg/m$^3$\quad\textcolor{segOrange}{\rule{1.2ex}{1.2ex}}\,1{,}000\,kg/m$^3$};
                \node[anchor=north] at (0.083,0.0) {5 iter.};
                \node[anchor=north] at (0.25,0.0) {10 iter.};
                \node[anchor=north] at (0.417,0.0) {15 iter.};
                \node[anchor=north] at (0.583,0.0) {5 iter.};
                \node[anchor=north] at (0.75,0.0) {10 iter.};
                \node[anchor=north] at (0.917,0.0) {15 iter.};
            \end{scope}
        \end{tikzpicture}
        \phantomsubcaption
        \label{fig:mass}
    \end{subfigure}
    \caption{Testing robustness to stiffness and mass ratio, at 5, 10 and 15 iterations per time step. (a) An elastic beam sagging with one side pinned, with segments of 10\,kPa and 1\,MPa: \method (top) and VBD (bottom), with mean errors. (b) A hanging beam with segments of 10 and 1{,}000\,kg/m$^3$: \method (left) and XPBD (right). Dashed: converged Newton reference.}
    \label{fig:ratios}
\end{figure}

\noindent\textbf{Stiffness ratio.}
Primal solvers slow down when stiff and soft materials are mixed.
\Cref{fig:stiffness} bends a cantilever beam whose segments alternate between two stiffnesses a factor of a hundred apart.
With 15 iterations \method is within $1.0$\,mm of the converged solution, while VBD is still $110$\,mm away.

\noindent\textbf{Mass ratio.}
Dual solvers converge slowly when heavy and light parts are coupled.
On a hanging beam with a density ratio of 100 (\cref{fig:mass}), \method, trained only on garments, is within $0.5$\,mm of the converged solution after 5 iterations, where XPBD~\cite{macklin2016xpbd} is $57$\,mm away.

\begin{figure}
    \centering
    \includegraphics[width=\linewidth]{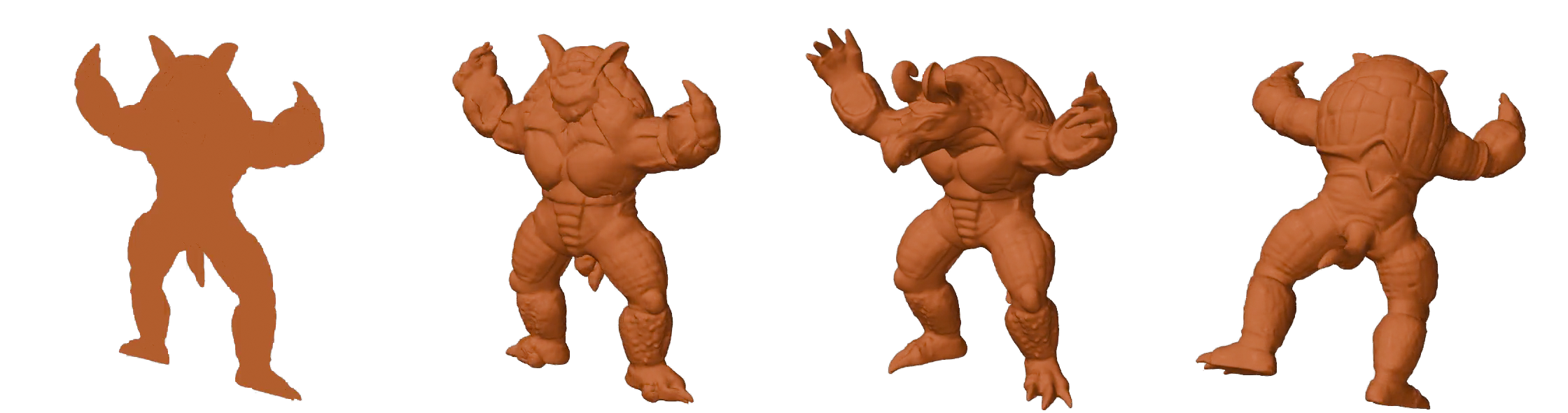}

    \makebox[\linewidth][c]{\scriptsize%
        \makebox[0.25\linewidth][c]{$t=0$\,s}%
        \makebox[0.25\linewidth][c]{$0.003$\,s}%
        \makebox[0.25\linewidth][c]{$0.03$\,s}%
        \makebox[0.25\linewidth][c]{$4$\,s}%
    }
    \caption{Recovery from a flattened state. An armadillo (100\,kPa) starts fully flattened, with every tetrahedron degenerate; \method with 30 iterations per time step restores its rest shape.}
    \label{fig:armadillo}
\end{figure}

\noindent\textbf{Extreme deformation.}
Global solvers are prone to numerical instability when elements degenerate.
\method recovers a volumetric mesh from a fully flattened state, in which every tetrahedron is degenerate (\cref{fig:teapot}); a Newton solve fails outright in this case.
\Cref{fig:armadillo} repeats the flattened-state recovery test of \cref{fig:teapot} on an armadillo that is ten times stiffer (100\,kPa).

\subsection{Ablations}
\label{subsec:ablations}

\newcommand{\bettercell}{\cellcolor{rankblue!25}}
\newcommand{\comcell}{\cellcolor{rankblue!10}}

%

\begin{table}[t]
\centering
\scriptsize
\setlength{\tabcolsep}{3pt}
\renewcommand{\arraystretch}{1.0}
\caption{Ablation study. Failed denotes divergence.}
\label{tab:ablation}
\begin{tabular}{lrrr}
\toprule
Variant
  & $G\!\downarrow$
  & $\|\nabla_{\mathbf{X}} G\|_2\!\downarrow$
  & $\dfrac{\|\nabla_{\mathbf{X}} G^{(K)}\|_2}{\|\nabla_{\mathbf{X}} G^{(0)}\|_2}\!\downarrow$ \\
\midrule
Our Selection                & \comcell 3.284 & \comcell 0.658 & \comcell 0.046 \\
\midrule
w/o iteration                & 4.258 & 25.652 & 0.634 \\
\midrule
w/o current gradient         & \failedcell & \failedcell & \failedcell \\
w/o previous gradient        & \bestcell 3.282 & 1.447 & 0.091 \\
w/o previous displacement    & 3.315 & 1.702 & 0.198 \\
History length $k_{\mathrm{his}}=0$    & \failedcell & \failedcell & \failedcell \\
History length $k_{\mathrm{his}}=2$    & 3.293 & 0.892 & 0.047 \\
History length $k_{\mathrm{his}}=3$    & 3.293 & \bettercell 0.607 & \bettercell 0.044 \\
History length $k_{\mathrm{his}}=5$    & 3.296 & 0.677 & 0.048 \\
\midrule
w/ edge                      & 3.289 & \bestcell 0.564 & \bestcell 0.036 \\
\midrule
Context window (0)           & 3.291 & 0.728 & 0.056 \\
Context window (3)           & 3.290 & 0.662 & \bettercell 0.042 \\
Context window (5)           & \comcell 3.284 & 0.793 & \bettercell 0.043 \\
Hinge edges                  & 3.285 & 1.365 & 0.060 \\
\midrule
w/o scale                    & 3.398 & 1.914 & 0.155 \\
Global scale          & \bestcell 3.282 & 2.782 & 0.314 \\
Per-node scale               & \failedcell & \failedcell & \failedcell \\

\midrule
+ contact force              & \bettercell 3.283 & \bettercell 0.631 & 0.047 \\
+ current position           & 3.290 & \bettercell 0.642 & \bettercell 0.043 \\
Material via FiLM            & 3.287 & 1.419 & 0.053 \\
+ built-in cloth state       & 3.298 & 0.806 & \comcell 0.046 \\
+ gradient magnitude input   & \comcell 3.284 & 0.988 & 0.069 \\
\bottomrule
\end{tabular}
\end{table}

\Cref{tab:ablation} reports the objective, the gradient norm, and the ratio of final to initial gradient norm, averaged over four validation sequences. Except for the history length rows, all variants, including our selection, are trained with $k_{\mathrm{his}}=1$. More ablation results can be found in the appendix.

\noindent\textbf{Iteration.} Predicting the time step in a single pass (\emph{w/o iteration}) barely reduces the gradient (ratio $0.634$ vs.\ $0.046$).

\noindent\textbf{Inputs.} Each of the three inputs matters: without the current gradient the solver diverges, and removing the previous gradient or the previous displacement raises the ratio from $0.046$ to $0.091$ and $0.198$.

\noindent\textbf{History length.} The reference model in \cref{tab:ablation} reads one earlier iteration ($k_{\mathrm{his}}=1$). With no history ($k_{\mathrm{his}}=0$) the solver diverges, so one iteration of history is necessary. A longer window gives a further, smaller gain: $k_{\mathrm{his}}=3$ lowers the gradient norm from $0.658$ to $0.607$ and the ratio from $0.046$ to $0.044$ at $1\%$ more parameters, while $k_{\mathrm{his}}=2$ and $5$ show no consistent gain. We use $k_{\mathrm{his}}=3$.

\noindent\textbf{Message passing.} Edge-based message passing~\cite{pfaff2021learning} lowers the ratio slightly ($0.036$) at $3\times$ the cost, and adding hinge edges to the graph hurts. \emph{Context window ($n$)} applies the aggregation of \cref{eq:aggregation} $n$ times with shared weights, so each vertex reads its $n$-ring neighborhood: $n=3$ or $5$ does not help consistently, and to our surprise, $n=0$ is only $22\%$ worse than the baseline. This means the network is benefiting more from the gradient and the historical information than from message passing.
We keep a single step of mean aggregation over mesh edges ($n=1$), which lowers the ratio from $0.056$ to $0.046$ at little extra cost.

\noindent\textbf{Scale.} The global scale carried across iterations matters: removing it or predicting it anew at every iteration raises the gradient norm three to four times, and a per-node scale diverges.

\noindent\textbf{Extra inputs.} Adding contact forces, current positions, FiLM-based material parameters~\cite{perez2018film}, the cloth state, or the gradient magnitude as inputs helps only marginally or hurts. We keep the simplest option.

\section{Why \method Works So Well as an Optimizer: Our Take}
\label{sec:why}

Per iteration, \method converges like Jacobi-preconditioned conjugate gradient (PCG), while using one gradient evaluation per iteration and no Hessian. We measured what the trained network computes and found the three components of such a solver, all learned from training: a per-vertex step length that scales inversely with the curvature of the vertex, which acts as the preconditioner; momentum with the convergence rate of conjugate gradient (CG); and a global scale that places each step at the energy minimum along the update, which acts as the line search.

\begin{figure*}[t]
    \centering
    \includegraphics[width=\linewidth]{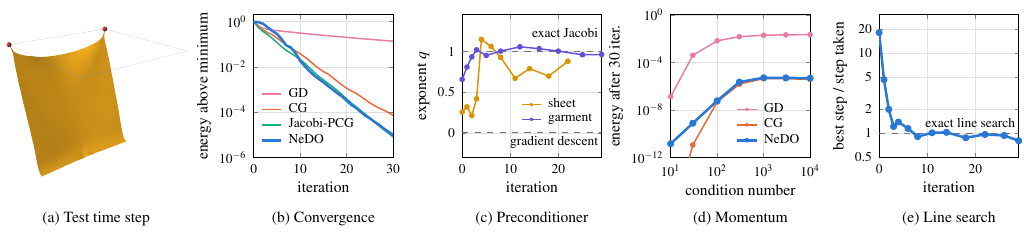}
    \caption{Evidence for the three learned components. (a) The test time step: a sheet with $1{,}024$ vertices and two held corners. The grey outline shows the flat state at the start. The sheet falls from this state for $0.33$\,s. (b) Energy above the converged solution of this time step, relative to the start. (c) Exponent $q$ of \cref{eq:why_q}, fitted over all vertices at each iteration. (d) Energy left after 30 iterations on a quadratic energy with Hessian $\mathbf{I} + k\mathbf{L}$, relative to the start. (e) Step length that minimizes the energy along the update, divided by the step length taken, on the sheet.}
    \label{fig:why}
\end{figure*}

\noindent\textbf{Convergence.} \Cref{fig:why}b compares \method with PCG, CG and gradient descent (GD) on one time step of a hanging sheet (\cref{fig:why}a) with a condition number of $709$. The reference minimum is computed with Newton's method in double precision. After 30 iterations, \method leaves $9.7\times10^{-6}$ of the initial energy gap, PCG $8.0\times10^{-6}$, CG $7.1\times10^{-5}$ and GD $0.14$. The three baselines use Hessian-vector products and exact line searches. On the garments of \cref{fig:residual}, a \method iteration takes $0.37$\,ms and a VBD iteration $2.43$\,ms.

\noindent\textbf{Preconditioner.} GD moves vertex $i$ by a step of length $a\,\|\mathbf{g}_i\|$, where $\mathbf{g}_i$ is the gradient of the vertex and $a$ is the same for all vertices. A Jacobi preconditioner divides the gradient by the curvature $c_i$ of the vertex, given by its $3\times3$ Hessian block. The step length is then $a\,\|\mathbf{g}_i\|/c_i$. One formula covers the two methods:
\begin{equation}
    \|\Delta\mathbf{x}_i\| = a\,\frac{\|\mathbf{g}_i\|}{c_i^{\,q}},
    \label{eq:why_q}
\end{equation}
where the exponent $q$ states how strongly the step length depends on the curvature. With $q=0$, the step length does not depend on the curvature; this is GD. With $q=1$, the step length is inversely proportional to the curvature; this is a Jacobi preconditioner.

\method receives no Hessian, so its $q$ is not known. We measure it. At each iteration, we take the step length, the gradient and the curvature of every vertex. We then find the value of $q$ for which \cref{eq:why_q} agrees best with these values. \Cref{fig:why}c shows this value. It settles within four iterations, at about $1$ on a garment with body contact ($23{,}059$ vertices) and between $0.7$ and $1.1$ on the sheet.

We also measured how the step length of a vertex changes from one iteration to the next. The step shrinks by a factor of $0.73$ when the gradient of the vertex flips, and grows by $1.14$ to $1.23$ when the gradient keeps its direction. The only curvature information available to the network is the change of the gradient after its previous step.

\noindent\textbf{Momentum.} To isolate momentum, we use a quadratic energy on the sheet mesh with Hessian $\mathbf{I} + k\mathbf{L}$, where $\mathbf{L}$ is the graph Laplacian. All vertices have the same curvature (except those on the boundary, which have fewer neighbors), so a Jacobi preconditioner does not help. For condition numbers from $10^2$ to $10^4$, \method and CG leave the same energy within a factor of $1.5$, more than three orders of magnitude below GD (\cref{fig:why}d). For smaller condition numbers, CG is faster.

\noindent\textbf{Direction.} The preconditioner and the momentum give \method the convergence of PCG. This does not mean that \method takes the same steps as PCG. We compare the steps of the two methods directly.

The test uses the sheet of \cref{fig:why}a. We first run \method for one time step and record the vertex positions after each iteration. Each set of recorded positions is one test state. At each test state, each method computes its next step. All methods thus start from the same positions. We then measure how much of the remaining energy the step removes. The remaining energy is the energy above the converged solution. A value of $1$ means that the step reaches the minimum. An exact Newton step gives $1$. 

One \method update removes $0.34$ of the remaining energy. One PCG step removes $0.32$. One GD step with an exact line search removes $0.20$. The \method update is thus slightly better than the PCG step.

The \method update is also a different direction. The cosine between the \method update and the PCG step is $0.75$, with the Hessian as the metric. This is an angle of about $41^\circ$. A PCG step is a combination of two vectors: the Jacobi direction and the previous update. The Jacobi direction is the gradient of each vertex divided by the curvature of the vertex. These two vectors explain $72\%$ of the \method update. A PCG step cannot produce the other $28\%$.

To find where the two steps differ, we divide the remaining energy among the deformation modes of the sheet. The modes are the eigenvectors of the Hessian at the converged solution. The eigenvalue $\lambda_j$ of mode $j$ is the stiffness of the mode. Near the converged solution, the remaining energy is approximately the sum of the energies of the modes. The energy of mode $j$ is $\tfrac12 \lambda_j z_j^2$, where $z_j$ is the amplitude of the mode, measured from the converged solution.

We sort the modes by stiffness and divide them into six bands, from the softest modes (band 1) to the stiffest modes (band 6). For each band, \cref{tab:bands} gives the fraction of the energy in the band that one step removes. A value of $1$ means that the step removes all of the energy in the band. The first row of the table gives the percentage of band energy in the total remaining energy.

\begin{table}[t]
\centering
\small
\caption{Fraction of the energy in each stiffness band that one step removes. Band 1 has the softest modes and band 6 the stiffest. The first row gives the percentage of band energy in the total remaining energy.}
\label{tab:bands}
\setlength{\tabcolsep}{5pt}
\begin{tabular}{lcccccc}
\toprule
Band & 1 & 2 & 3 & 4 & 5 & 6 \\
\midrule
Band energy (\%) & 6 & 58 & 14 & 7 & 9 & 5 \\
\midrule
\method & 0.26 & 0.32 & 0.36 & 0.36 & 0.35 & 0.33 \\
PCG     & 0.25 & 0.27 & 0.28 & 0.32 & 0.39 & 0.22 \\
\bottomrule
\end{tabular}
\end{table}

\Cref{tab:bands} leads to two conclusions. First, \method reduces the energy at a similar rate in soft modes and in stiff modes: one update removes about one third of the energy in every band. Second, \method surpasses PCG in the soft modes and is on par with PCG in the stiff modes. In bands 1 to 3, \method removes up to $1.3$ times as much energy as PCG. These bands hold $78\%$ of the remaining energy. In bands 4 to 6, \method is ahead of PCG in two bands and behind in one. This agrees with the total result above, where one \method update removes more of the remaining energy than one PCG step ($0.34$ against $0.32$).

The two methods take different steps, but they arrive at the same state. We also run PCG alone from the same start state. After 10 iterations, the cosine between the total displacement of \method and the total displacement of PCG is $0.984$. After 20 iterations, it is $0.9996$.

\begin{figure}[t]
    \centering
    \includegraphics[width=\linewidth]{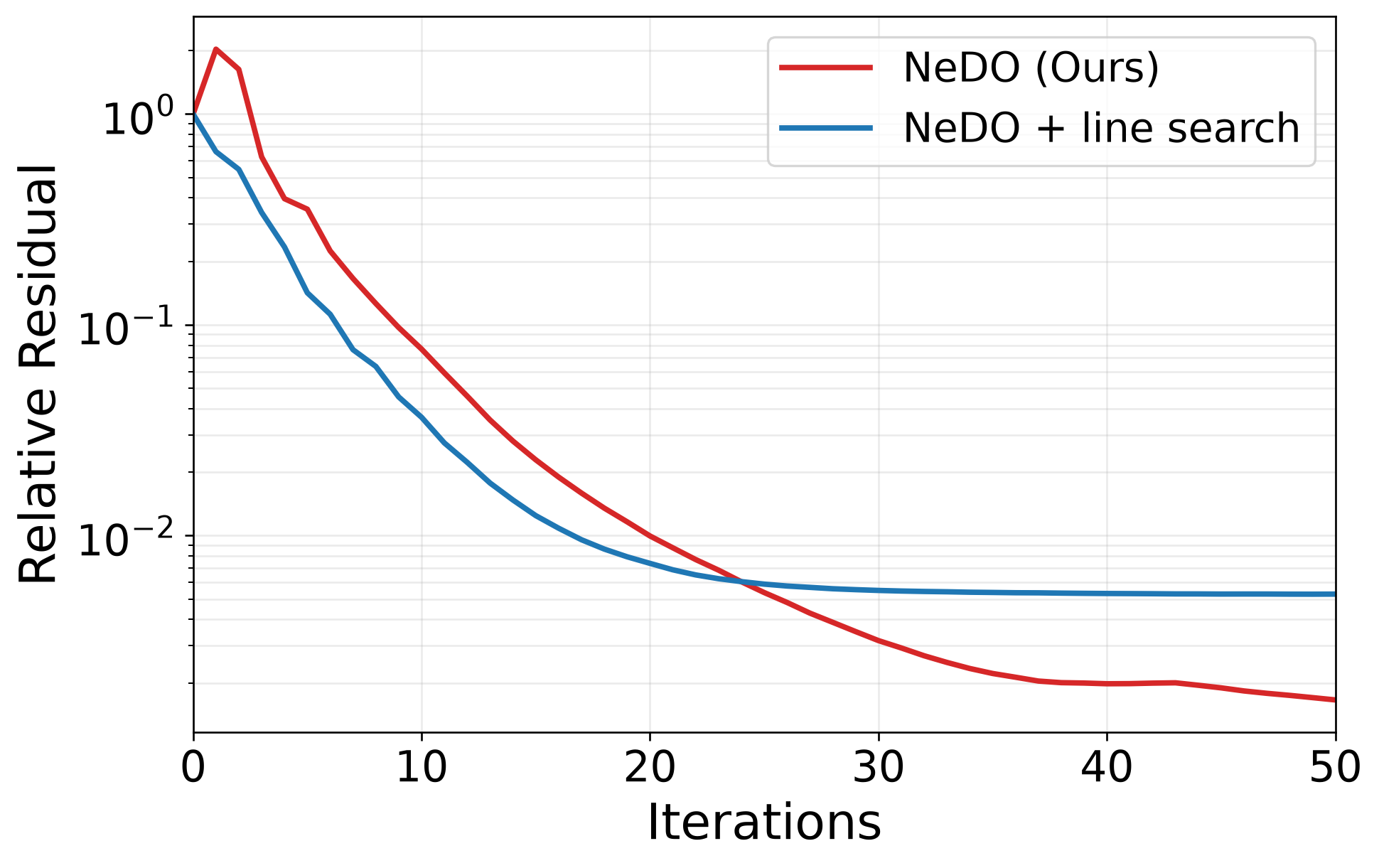}
    \caption{Average relative residual over all time steps
    on the two-layer outfit, comparing \method with and without line search.}
    \label{fig:vs_linesearch}
\end{figure}

\noindent\textbf{Line search.} Along the direction of an update, one step length gives the lowest energy. We call it the best step length. \Cref{fig:why}e shows the ratio of the best step length to the step length that \method takes. An exact line search gives a ratio of $1$. From iteration 4, the median is $0.97$ on the sheet; on the garment with body contact it is $0.71$. This follows from the training loss in \cref{eq:training_loss}: the loss is the energy after one update, and its derivative with respect to the scale vanishes at the minimum along the update. In the first iterations of a time step the scale is too small, which explains the slower start in \cref{fig:why}b.
\cy{Begin Line Search.}
Line search is a standard safeguard in Newton-type solvers for implicit time integration, as it enforces a sufficient decrease at every iteration.
\Cref{fig:vs_linesearch} shows that \method does not need it. Averaged over all time steps on the two-layer outfit, adding line search speeds up early convergence and avoids the initial residual increase, but the residual stagnates after approximately 25 iterations.
Without line search, \method keeps reducing the residual and reaches a final residual roughly $3\times$ lower.

\cy{END.}

\section{Conclusion}
\label{sec:conclusion}
We have presented \method, a neural iterative solver for cloth: a graph network with only 110K parameters reads only the gradient and displacement history of the incremental potential and returns one update of the vertex positions, truncated after every iteration.
It behaves like a real iterative solver rather than a surrogate: it reaches a residual two orders of magnitude lower than VBD in the same wall-clock time, stays penetration-free where one-shot simulators accumulate thousands of intersections, and accepts new energies, meshes and scenes without retraining.

\noindent\textbf{Limitations.}
Collision detection and truncation, not the network, dominate the running time, and when truncation blocks the prescribed body motion, the body departs from its animation for that step.
Training with truncation in the loop, so that the network learns to cooperate with the filter, is a natural next step.

{
    \small
    \bibliographystyle{ieeenat_fullname}
    \bibliography{main}
}

\appendix
\renewcommand{\thesection}{\Alph{section}}

\section{Training Details}
\label{sec:supp_training}

\begin{figure*}
    \centering
    \includegraphics[width=1\linewidth]{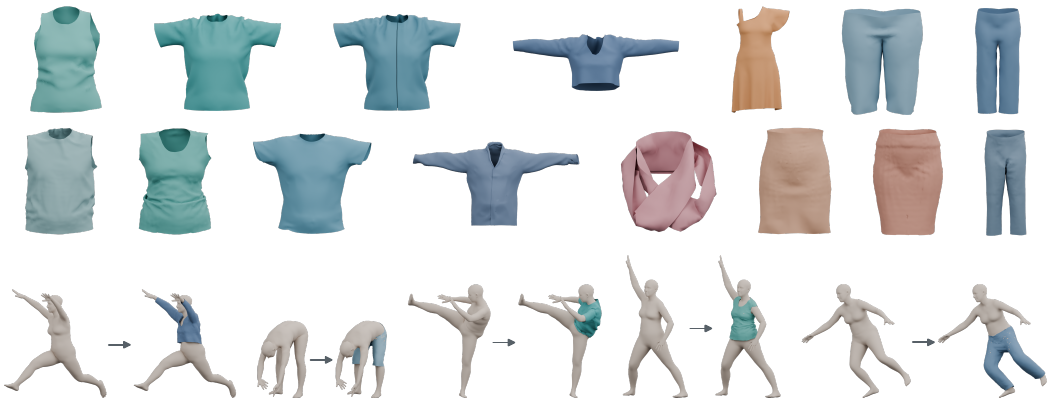}
    \caption{Our training set. The figure shows all garments in our training set and a selection of representative human body poses. The garments are deformed using Linear Blend Skinning (LBS). \anka{mark the number of faces and triangles.}}
    \label{fig:training-set}
\end{figure*}

\cy{Begin Training set.}
\noindent\textbf{Training set.}
We use 56 CMU MoCap sequences from AMASS~\cite{mahmood2019amass}, represented as SMPL~\cite{smpl} parameters and resampled to $1/300$\,s using quaternion SLERP ($\approx$4\,min in total).
The 15 single-layer garment templates (7 from HOOD~\cite{grigorev2023hood}, 8 from ContourCraft~\cite{grigorev2024contourcraft}; \cref{fig:training-set}) have 971--12{,}146 vertices (mean 5{,}185) and 1{,}758--23{,}949 triangles (mean 10{,}183).
We initialize garments on posed SMPL bodies using linear blend skinning (LBS), following HOOD~\cite{grigorev2023hood}, which adopts the diffused body model of Santesteban et al.~\cite{santesteban2021garmentcollisions}.
No simulated cloth trajectories are used for supervision, and multi-layer outfits are reserved for evaluation.
\cy{END.}

\noindent\textbf{Training pool.}
We maintain a pool of $P$ simulation instances during training.
To initialize an instance, we randomly select a motion sequence and a garment, place the garment on the posed body with LBS, and sample material parameters, a friction coefficient, an iteration budget, and the number of time steps to simulate.
The initial configuration may contain cloth--cloth and cloth--body intersections, which we leave unresolved.

\noindent\textbf{Training cycle.}
At each training step, we randomly sample a batch $\mathcal{B}$ of instances from the pool and perform one optimization iteration for each.
For instance $b$, the network predicts a displacement $\Delta\mathbf{X}_b(\theta)$ from the current gradient and the history of previous gradients and updates.
We evaluate the incremental potential at the updated configuration and use it as the training objective, as given in the main text.
We backpropagate through the current optimization iteration only.
To balance the learning signal across instances at different stages of optimization, we normalize the backward gradients independently for each instance.
The resulting parameter gradients are averaged across the sampled instances, and the updated instances are returned to the pool.

Each time an instance is sampled, it advances by one optimization iteration.
After the prescribed number of iterations, we commit the candidate configuration as the new simulation state and advance to the next physical time step.
The optimization iteration budget per time step is sampled at initialization and remains fixed throughout the instance.
An instance is reinitialized when it has simulated its number of substeps or becomes numerically unstable.

\noindent\textbf{Sampling ranges.} For each training instance, we sample cloth density \(\rho\in[0.1,1.0]\), membrane parameters \(\mu\in[5,25]\) and \(\lambda\in[10,50]\), bending stiffness \(k_b\in[10^{-6},0.005]\), and friction coefficient \(\mu_f\in[0.1,1.5]\). Body-shape parameters are sampled within \([-3,3]\). The iteration budget is randomly selected from \(\{10,20,30\}\) at initialization and remains fixed throughout the instance.

\noindent\textbf{Curriculum.} To stabilize early training, we use a curriculum over the rollout horizon (the number of physical time steps simulated before an instance is reinitialized), drawn from $\{1, 2, 4, 8, 16, 32, 64, 128\}$. Training begins with only horizon $1$ enabled and unlocks the next longer horizon every $5{,}000$ training steps, maintaining a sliding window of at most the $6$ longest unlocked horizons (yielding $\{4, 8, 16, 32, 64, 128\}$ after $35{,}000$ steps).

\section{Implementation Details}
\label{sec:supp_implementation}

\noindent\textbf{Simulation and toolchain.} We implement the network in PyTorch~\cite{2024torch} and use NVIDIA Warp~\cite{2022warp} for GPU-accelerated gradient computation, collision detection, and DAT truncation. Collision detection is triggered dynamically whenever the accumulated displacement of any point reaches half of 85\% of the collision query radius (see \cref{tab:leco_params_performance}). Unless otherwise specified, the simulation time step is set to $1/300$\,s.

\noindent\textbf{Friction.} For each contact pair $p$ with normal load $N_p = \left|\partial E_p/\partial d_p\right|$, the smoothed Coulomb potential is
\begin{equation}
  E_{f,p} = \mu_f N_p \,\psi\!\left(\left\|\mathbf{u}_p\right\|\right),
  \label{eq:friction_energy}
\end{equation}
where $\mu_f$ is the friction coefficient, $\mathbf{u}_p$ is the relative tangential displacement of the pair over the time step, and $\psi$ is a smooth approximation of the norm near zero. 
\cy{Begin.}
Specifically, we use
\begin{equation}
\psi(s)=
\begin{cases}
s^2/\epsilon - s^3/(3\epsilon^2), & 0 \leq s < \epsilon,\\
s-\epsilon/3, & s \geq \epsilon,
\end{cases}
\end{equation}
where $\epsilon=h v_\epsilon$ is the smoothing displacement
threshold, $h$ is the time step, and $v_\epsilon$ is the
friction-smoothing velocity.
\cy{END.}

\noindent\textbf{Plasticity.} The plastic examples (\cref{fig:plasticity}) use an elastoplastic bending energy. For each hinge with dihedral angle $\theta$, the incremental elastoplastic potential is
\begin{equation}
\begin{aligned}
  \Phi = \min_{\Delta p}\Big[\,
    & \frac{k_\theta}{2}\left(\theta - p_n - \Delta p\right)^2
      + \frac{k_\theta H}{2}\left(\alpha_n + |\Delta p|\right)^2 \\
    & + k_\theta\,\theta_y\,|\Delta p| \,\Big],
\end{aligned}
  \label{eq:plastic_bending}
\end{equation}
where the three terms are the elastic bending energy, the hardening energy, and the plastic dissipation. Here $p_n$ is the plastic rest angle and $\alpha_n$ the accumulated plastic rotation at the previous time step, $\Delta p$ is the incremental plastic rotation, $k_\theta$ is the bending stiffness weight, $H$ is the linear isotropic hardening coefficient, and $\theta_y$ is the initial yield angle.

\noindent\textbf{Network and training.} The network uses 96-dimensional latent features and has 113{,}574 learnable parameters. The encoder and output heads are two-layer MLPs, and the aggregation block uses LayerNorm with a $4\times$-expanded two-layer MLP. We train the network for $5 \times 10^5$ steps using Muon with cosine learning-rate decay from $10^{-4}$ to $10^{-7}$. Training with a batch size of 8 and a pool of 12 simulation instances takes 98 minutes. We conduct all experiments on a single NVIDIA RTX 4090 GPU.

\noindent\textbf{Inference acceleration.} During inference, cloth states and gradients are stored in FP32, while the network runs in FP16. We compile the network with \texttt{torch.compile} and capture the iterative solver in a CUDA Graph to reduce kernel-launch overhead. Performance statistics, simulation parameters, and solver iteration budgets are summarized in \cref{tab:leco_params_performance}.

\begin{table*}[!t]
    \centering
    \scriptsize
    \setlength{\tabcolsep}{2.6pt}
    \renewcommand{\arraystretch}{1.10}
    \caption{Simulation parameters and performance results for \method (ours).
    Effective FPS uses a 60\,Hz rendering target.
}
    \resizebox{\textwidth}{!}{%
    \begin{tabular}{l|ll|ll|lll|lll|lll|l|l}
    \toprule
    & \multicolumn{2}{l|}{Number of}
    & \multicolumn{2}{l|}{Stiffness}
    & \multicolumn{3}{l|}{Cloth contact}
    & \multicolumn{3}{l|}{Body--cloth contact}
    & \multicolumn{3}{l|}{Simulation}
    & Time per step
    & Eff. \\
    Experiment
    & Vert. & Tri./Tet.
    & $\lambda$ & $\mu$
    & $k_c$ & $\mu_f$ & $r_c$ (mm)
    & $k_c$ & $\mu_f$ & $r_c$ (mm)
    & $h$ (s) & Iter. & $r_q$ (mm)
    & avg./max. (ms) & FPS \\
    \midrule
    Two layers (\cref{fig:comparison300}, top)
    & 23.1K & 45.4K & 25 & 15
    & 1e3 & 0.8 & 2
    & 2e3 & 0.7 & 5
    & $1/300$ & 5 & 7 & 3.08/4.74 & 64.98 \\

    Two layers (\cref{fig:comparison300}, top)
    & 23.1K & 45.4K & 25 & 15
    & 1e3 & 0.8 & 2
    & 2e3 & 0.7 & 5
    & $1/300$ & 20 & 7 & 7.04/10.81 & 28.40 \\

    Breakdancing (\cref{fig:comparison300}, bottom)
    & 14.0K & 27.4K & 20 & 10
    & 1e3 & 0.6 & 2
    & 1e3 & 0.6 & 3
    & $1/300$ & 5 & 7 & 4.80/70.93 & -- \\

    Breakdancing (\cref{fig:comparison300}, bottom)
    & 14.0K & 27.4K & 20 & 10
    & 1e3 & 0.6 & 2
    & 1e3 & 0.6 & 3
    & $1/300$ & 20 & 7 & 9.28/17.22 & 21.55 \\

    Dance (\cref{fig:kun})
    & 16.3K & 31.7K & 21 & 11
    & 1e3 & 0.6 & 2
    & 1e3 & 0.6 & 2
    & $1/300$ & 10 & 8 & 3.57/8.94 & 55.94 \\

    Basketball (\cref{fig:supp-basketball})
    & 21.0K & 41.1K & 20 & 10
    & 1e3 & 0.6 & 2
    & 1e3 & 0.6 & 2
    & $1/300$ & 15 & 7 & 10.36/16.53 & 19.30 \\

    Hanging (\cref{fig:supp-hanging})
    & 38.2K & 75.4K & 100 & 60
    & 1e3 & 0.8 & 2
    & 2e3 & 0.6 & 2
    & $1/300$ & 8 & 7 & 7.02/31.67 & 28.47 \\

    Cartwheel (\cref{fig:supp-cartwheel})
    & 7.8K & 15.5K & 30 & 20
    & 1e3 & 0.6 & 2
    & 3e3 & 0.35 & 5
    & $1/300$ & 5 & 7 & 1.63/3.11 & 122.90 \\

    Ballet (\cref{fig:cc-vbd-leco-w-ccd-dat})
    & 20.8K & 40.9K & 22 & 12
    & 1e3 & 0.8 & 2
    & 1e3 & 0.8 & 4
    & $1/300$ & 5 & 7 & 3.41/13.19 & 58.67 \\

    Jump (\cref{fig:supp-jump})
    & 8.4K & 16.5K & 20 & 12
    & 1e3 & 0.5 & 2
    & 2e3 & 0.3 & 8
    & $1/300$ & 5 & 10 & 1.53/3.92 & 130.78 \\

    Franka (\cref{fig:qualitative_robot})
    & 6.4K & 12.7K & 40 & 25
    & 3e2 & 0.3 & 2
    & 1e3 & 0.8 & 5
    & $1/300$ & 5 & 7 & 1.49/4.70 & 134.04 \\

    Kick (\cref{fig:multi})
    & 30.5K & 58.7K & 42 & 22
    & 1e3 & 0.6 & 2
    & 1e3 & 0.6 & 2
    & $1/300$ & 15 & 10 & 14.68/30.43 & 13.62 \\

    Rumba (\cref{fig:supp-rumba})
    & 15.7K & 29.5K & 25 & 12
    & 1e3 & 0.6 & 1
    & 2e3 & 0.5 & 5
    & $1/300$ & 5 & 6 & 2.61/5.44 & 76.68 \\

    Twist (\cref{fig:twist})
    & 2.5K & 4.8K & 50 & 50
    & 1e3 & 0.2 & 1.5
    & -- & -- & --
    & $1/300$ & 5 & 2 & 1.39/2.72 & 143.96 \\

    Sphere (\cref{fig:sphere})
    & 13.0K & 25.0K & 40 & 20
    & 1e3 & 0.6 & 2
    & 1e3 & 0.6 & 2
    & $1/300$ & 15 & 12 & 2.99/5.46 & 66.81 \\

    Cup forming (\cref{fig:plasticity}, top)
    & 1.7K & 3.2K & 60 & 30
    & 1e3 & 0.4 & 2
    & 3e3 & 0.05 & 5
    & $1/300$ & 25 & 6 & 3.48/34.54 & 57.54 \\

    Crumple drop (\cref{fig:plasticity}, bottom)
    & 3.7K & 7.2K & 60 & 30
    & 1e3 & 0.6 & 1
    & 3e3 & 0 & 6
    & $1/300$ & $10{\sim}75$ & 6 & 6.31/87.14 & 31.70 \\

    Squishy ball (\cref{fig:squishy})
    & 76.3K & 181.0K tet & 143 & 36
    & 1e3 & 0.6 & 2
    & 1e3 & 0.6 & 2
    & $1/300$ & $15{\sim}30$ & 3.5 & 28.00/137.67 & 7.14 \\
    \bottomrule
    \end{tabular}%
    }%
    \label{tab:leco_params_performance}
\end{table*}

\noindent\textbf{Inference pipeline with DAT.}
\Cref{alg:nedo_multi_body} presents the inference pipeline
for one simulation time step with DAT~\cite{anka2026dat}.
We apply DAT to both the initial inertial prediction and
the displacement predicted by the network at each
optimization iteration.
Collision detection is performed dynamically during
optimization.
After DAT truncation of each predicted displacement, 
we correct the predicted scale
and update the optimization history using the actual
displacement rather than the predicted one.

\noindent\textbf{Multi-object simulation with DAT.}
Collision detection and the evaluation of contact and friction energies are performed on the combined mesh, coupling the objects through contact gradients.
\method's computation of the global scale $s^{t,(k)}$ is applied independently to each object with shared network weights. 
The predicted displacements are concatenated and jointly
truncated by DAT.
The truncated displacements are then split into
per-object displacements for scale correction and history updates.
\begin{algorithm}[t]
\scriptsize
\caption{One Time Step of \method with DAT for Multiple Interacting Deformable Objects}
\label{alg:nedo_multi_body}

\KwIn{
$\{\mathcal{M}_b,\mathbf{X}_b^t,\mathbf{V}_b^t,\mathcal{H}_b\}_{b=1}^{M}$:
meshes, states, and histories;\newline
$G(\mathbf{X})=\sum_b G_b(\mathbf{X}_b)+E_c(\mathbf{X})+E_f(\mathbf{X})$:
combined potential;\newline
$\theta$: shared NeDO parameters;\newline
$\mathbf{a}_g$: gravitational acceleration;\newline
$h$: time-step size; $K$: iteration budget;\newline
$r_c,r_q,\gamma$: contact/query radii; DAT relaxation ratio.
}
\KwOut{
$\{\mathbf{X}_b^{t+1},\mathbf{V}_b^{t+1},\mathcal{H}_b\}_{b=1}^{M}$:
accepted states and updated histories.
}
\vspace{0.35em}
\hrule height 0.45pt
\vspace{0.45em}

\tcp*[l]{Concatenate states}
$\mathbf{X}^t\leftarrow
\operatorname{Concat}_{b=1}^{M}(\mathbf{X}_b^t)$\;
$\mathbf{V}^t\leftarrow
\operatorname{Concat}_{b=1}^{M}(\mathbf{V}_b^t)$\;
$\mathbf{Y}\leftarrow
\mathbf{X}^t+h\mathbf{V}^t+ \text{adaptive}(h^2\mathbf{a}_g)$~\cite{anka2024vbd}\;
\tcp*[l]{The positions at the previous collision detection, used for the maximum-displacement truncation of DAT.}
$\mathbf{X}_\text{anchor}\leftarrow\mathbf{X}^t$\;
\BlankLine
\tcp*[l]{$\mathcal{M}$ is the concatenated topology, $\mathcal{M}= \operatorname{Concat}_{b=1}^{M}(\mathcal{M}_b)$}
$(\mathcal{C}_{vt},\mathcal{C}_{ee})\leftarrow
\operatorname{CollisionDetection}(\mathbf{X}_\text{anchor},\mathcal{M},r_q)$\;
$\mathbf{X}^{t,(0)}\leftarrow\operatorname{DATProject}
(\mathbf{Y},\mathbf{X}^t,\mathbf{X}_\text{anchor},
\mathcal{C}_{vt},\mathcal{C}_{ee},r_q,\gamma)$\;
\BlankLine
\For{$k=0,\ldots,K-1$}{
  \tcp*[l]{When a vertex moves out of its maximum allowance, redo collision detection.}
  \If{$\max_i\lVert\mathbf{X}_i^{t,(k)}-\mathbf{X}_{\text{anchor},i}\rVert_2
  \ge r_q\gamma/2$}{
    $\mathbf{X}_\text{anchor}\leftarrow\mathbf{X}^{t,(k)}$\;
    $(\mathcal{C}_{vt},\mathcal{C}_{ee})\leftarrow
    \operatorname{CollisionDetection}
    (\mathbf{X}_\text{anchor},\mathcal{M},r_q)$\;
  }
  $\mathbf{g}^{t,(k)}\leftarrow\nabla_{\mathbf{X}}G
  (\mathbf{X}^{t,(k)};\mathbf{Y},\mathbf{X}^t,
  \mathcal{M},\mathcal{C}_{vt},\mathcal{C}_{ee},r_c)$\;
  \tcp*[l]{Independent inference with shared weights}
  \For{$b=1,\ldots,M$}{
    $(\Delta\mathbf{X}_b^{t,(k)},s_b^{t,(k)})\leftarrow
    \operatorname{NeDO}_{\theta}
    (\operatorname{Slice}_b(\mathbf{g}^{t,(k)}),
    \mathcal{H}_b;\mathcal{M}_b)$\;
  }
  $\Delta\mathbf{X}^{t,(k)}\leftarrow
  \operatorname{Concat}_{b=1}^{M}
  (\Delta\mathbf{X}_b^{t,(k)})$\;
  \BlankLine
  \tcp*[l]{Combine truncation and per-body updates}
  $\mathbf{X}^{t,(k+1)}\leftarrow\operatorname{DATProject}
  (\mathbf{X}^{t,(k)}+\Delta\mathbf{X}^{t,(k)},
  \mathbf{X}^{t,(k)},\mathbf{X}_\text{anchor},
  \mathcal{C}_{vt},\mathcal{C}_{ee},r_q,\gamma)$\;
  \For{$b=1,\ldots,M$}{
    $\delta\mathbf{X}_b^{t,(k)}\leftarrow
    \operatorname{Slice}_b
    (\mathbf{X}^{t,(k+1)}-\mathbf{X}^{t,(k)})$\;
    $s_b^{t,(k)}\leftarrow\Pi_s
    (s_b^{t,(k)},\Delta\mathbf{X}_b^{t,(k)},
    \delta\mathbf{X}_b^{t,(k)})$\;
    $\mathcal{H}_b\leftarrow
    \operatorname{UpdateHistory}
    (\operatorname{Slice}_b(\mathbf{g}^{t,(k)}),
    \delta\mathbf{X}_b^{t,(k)},
    s_b^{t,(k)})$\;
  }
}
\BlankLine
$\mathbf{X}^{t+1}\leftarrow\mathbf{X}^{t,(K)}$\;
\For{$b=1,\ldots,M$}{
  $\mathbf{X}_b^{t+1}\leftarrow
  \operatorname{Slice}_b(\mathbf{X}^{t+1})$\;
  $\mathbf{V}_b^{t+1}\leftarrow
  (\mathbf{X}_b^{t+1}-\mathbf{X}_b^t)/h$\;
}
\KwRet{$\{\mathbf{X}_b^{t+1},\mathbf{V}_b^{t+1},
\mathcal{H}_b\}_{b=1}^{M}$}
\end{algorithm}

\section{Profiling}
\label{sec:supp_profiling}

\begin{figure}
    \centering
    \includegraphics[width=1\linewidth,trim=0 0 0 0,clip]{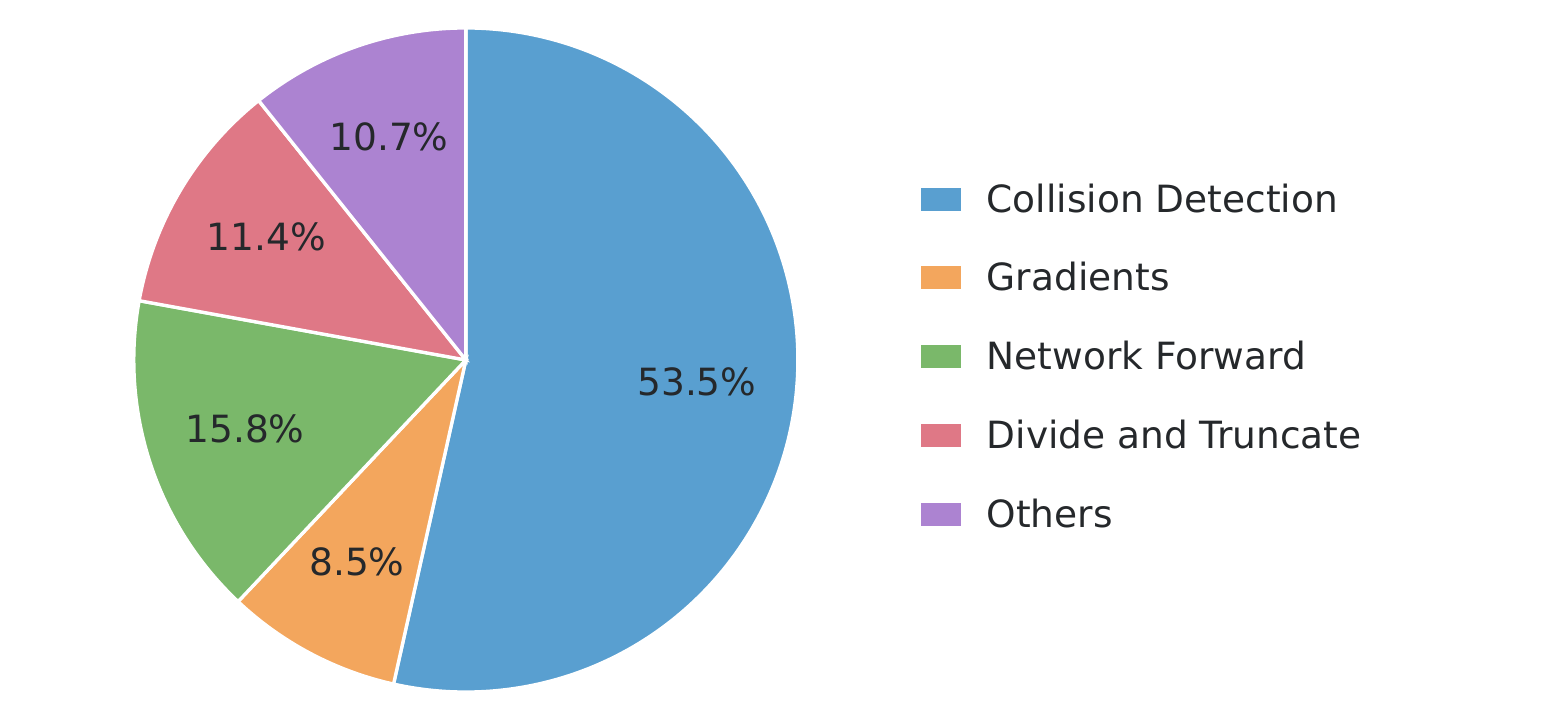}
    \caption{Computation time breakdown per simulation step on the Two layers scene.}
    \label{fig:profiling}
\end{figure}

\Cref{fig:profiling} presents the computation time breakdown per simulation step during the inference phase on the Two layers scene of the main text, with 10 iterations per time step.
The chart reveals that traditional components such as collision detection (53.5\%) and the Divide and Truncate (DAT) step (11.4\%) constitute the primary computational cost.
Notably, the network forward pass accounts for only 15.8\% of the total time, with gradients and other operations consuming 8.5\% and 10.7\% respectively.
This distribution demonstrates that the network inference imposes a moderate and manageable overhead, effectively integrating into the simulation pipeline without becoming a performance bottleneck.

\section{More Ablations}
\label{sec:supp_ablations}
\providecommand{\problemcell}{\cellcolor{bloodred!12}}
\providecommand{\failcell}{\cellcolor{bloodred!12}Failed}

\providecolor{rankblue}{RGB}{41, 128, 185}
\providecolor{bloodred}{RGB}{220, 20, 30}
\providecommand{\bestcell}{\cellcolor{rankblue!25}\bfseries}
\providecommand{\failedcell}{\cellcolor{bloodred!12}Failed}
\providecommand{\bettercell}{\cellcolor{rankblue!25}}
\providecommand{\comcell}{\cellcolor{rankblue!10}}

\begin{table}[!h]
\centering
\scriptsize
\setlength{\tabcolsep}{3pt}
\renewcommand{\arraystretch}{1.0}
\caption{Ablation study. Failed denotes divergence.}
\label{tab:ablation_suppl}
\begin{tabular}{lrrr}
\toprule
Variant
  & $G\!\downarrow$
  & $\|\nabla_{\mathbf{X}} G\|_2\!\downarrow$
  & $\dfrac{\|\nabla_{\mathbf{X}} G^{(K)}\|_2}{\|\nabla_{\mathbf{X}} G^{(0)}\|_2}\!\downarrow$ \\
\midrule
Our selection                & \comcell 3.284 & \comcell 0.658 & \comcell 0.046 \\
\midrule
Attention                    & 3.301 & 0.699 & \bettercell 0.043 \\
\midrule
RMS displacement norm.       & \failedcell & \failedcell & \failedcell \\
Per-node gradient norm.      & 3.290 & \bestcell 0.490 & 0.052 \\
\midrule
Per-node scale, $k$-ring context & \failedcell & \failedcell & \failedcell \\
\midrule
Latent width 16              & \bettercell 3.260 & 1.066 & 0.065 \\
Latent width 24              & \bestcell 3.255 & 1.125 & 0.066 \\
Latent width 32              & \bettercell 3.277 & 0.795 & 0.050 \\
Latent width 64              & \bettercell 3.279 & 1.263 & 0.055 \\
Latent width 128             & 3.285 & 0.770 & \bettercell 0.043 \\
Latent width 192             & 3.285 & \bettercell 0.520 & \bestcell 0.039 \\
Latent width 256             & 3.285 & 0.829 & 0.048 \\
\bottomrule
\end{tabular}
\end{table}

\Cref{tab:ablation_suppl} reports variants that are not in the ablation table of the main text, with the same metrics, averaged over the four validation sequences. No converged variant dominates our selection: variants with a marginally lower objective (by less than $1\%$) incur substantially higher gradient norms and ratios.

\noindent\textbf{Message passing.} \emph{Attention} replaces the mean over the one-ring neighbors with attention over the same neighbors. It gives a similar ratio ($0.043$ vs.\ $0.046$) and a slightly higher gradient norm ($0.699$ vs.\ $0.658$).

\noindent\textbf{Network inputs.} Our selection divides the previous displacement by the previous scale and the gradients by the RMS of the current gradient over the mesh. \emph{RMS displacement norm.}\ divides the previous displacement by its RMS over the mesh instead, and diverges. \emph{Per-node gradient norm.}\ divides the gradient of each vertex by its own magnitude. It reduces the gradient norm ($0.490$ vs.\ $0.658$), but nearly doubles the median gradient norm over the validation sequences ($0.121$ vs.\ $0.062$).

\noindent\textbf{Scale.} The per-node scale of the main text diverges. \emph{Per-node scale, $k$-ring context} predicts the scale of a vertex from the mean feature of its $k$-ring neighborhood, for $k$ from $1$ to $32$, and also diverges.

\noindent\textbf{Latent width.} \emph{Latent width} is the dimension of the latent features; our selection uses 96. Narrower networks (16 to 64) raise the gradient norm ($0.795$--$1.263$ vs.\ $0.658$). Wider networks do not improve consistently: a width of 192 lowers the gradient norm to $0.520$, while 128 and 256 raise it to $0.770$ and $0.829$. A wider network also makes every iteration more expensive, so we keep 96.

\begin{figure*}
    \centering
    \includegraphics[width=\linewidth]{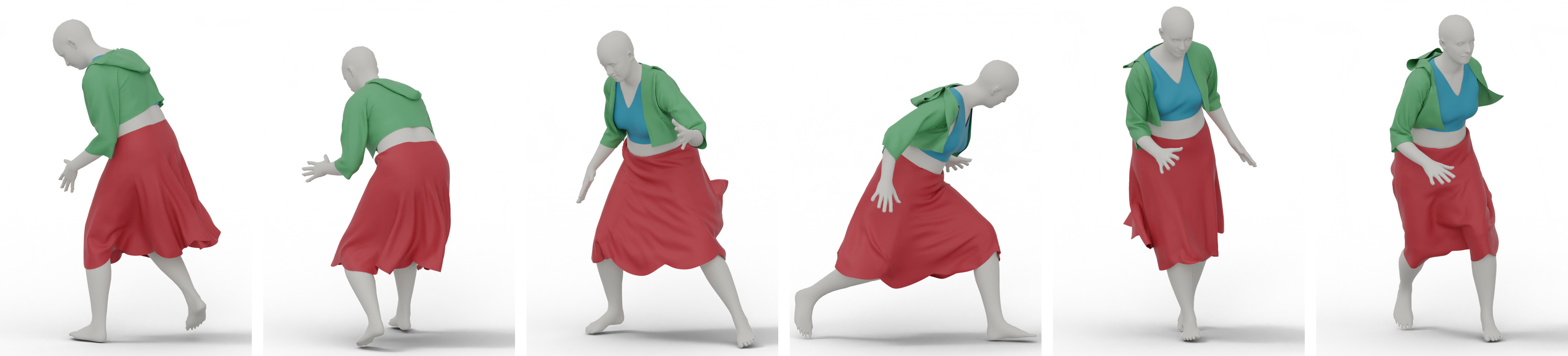}
    \caption{Basketball. A hooded jacket over a top and a skirt during crouches, turns and lunges. Time runs from left to right.}
    \label{fig:supp-basketball}
\end{figure*}

\begin{figure*}
    \centering
    \includegraphics[width=\linewidth]{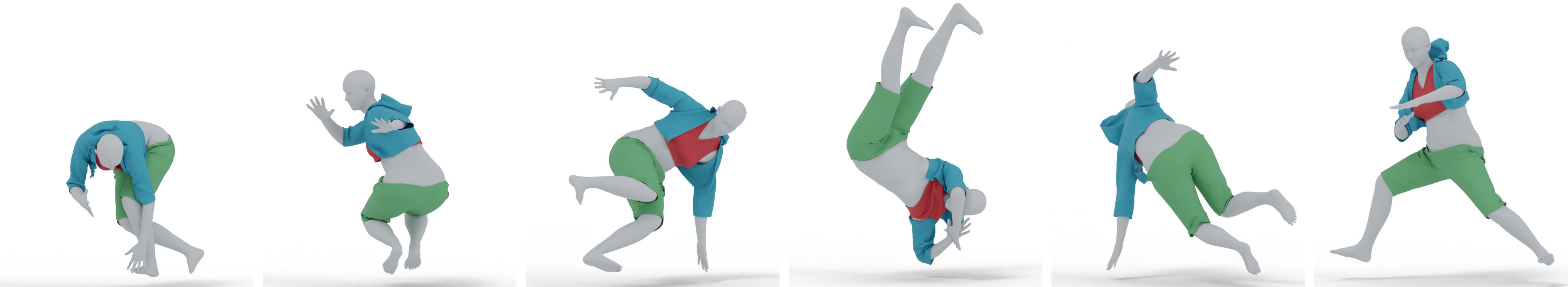}
    \caption{Breakdancing. A hoodie over a top and shorts through tumbling, an inverted pose and the landing.}
    \label{fig:supp-breakdancing}
\end{figure*}

\begin{figure*}
    \centering
    \includegraphics[width=\linewidth]{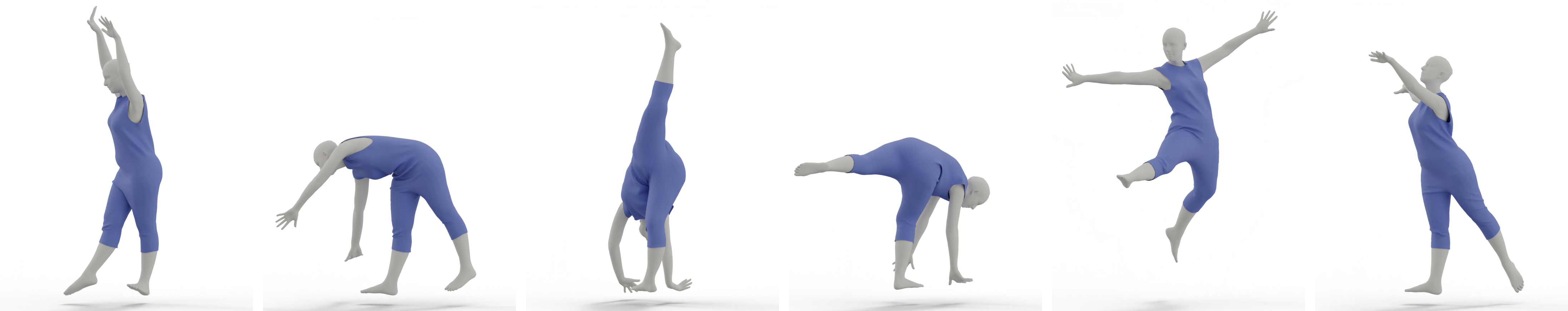}
    \caption{Cartwheel. A jumpsuit through a cartwheel with fully inverted poses, followed by a leap.}
    \label{fig:supp-cartwheel}
\end{figure*}

\begin{figure*}
    \centering
    \includegraphics[width=\linewidth]{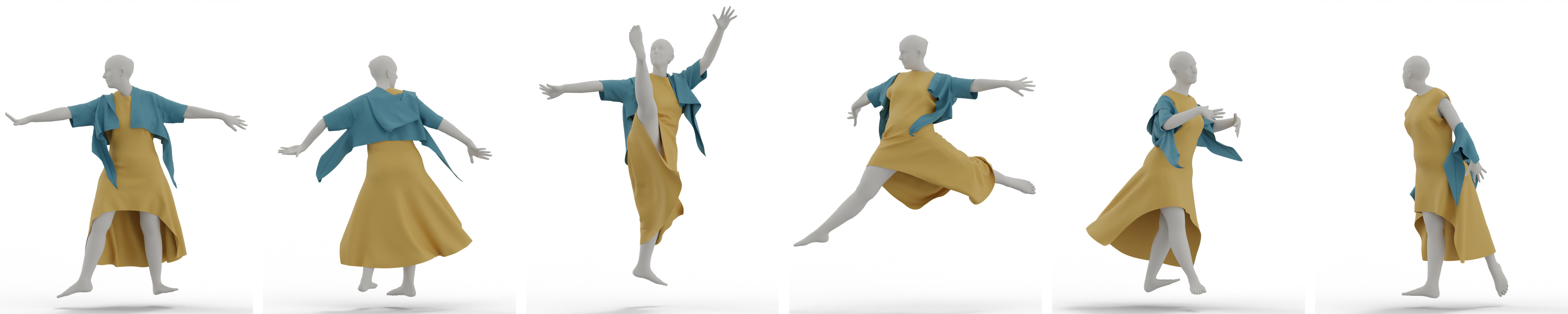}
    \caption{Ballet. A shawl over a long dress during a dance with high kicks and leaps.}
    \label{fig:supp-dance}
\end{figure*}

\begin{figure*}
    \centering
    \includegraphics[width=\linewidth]{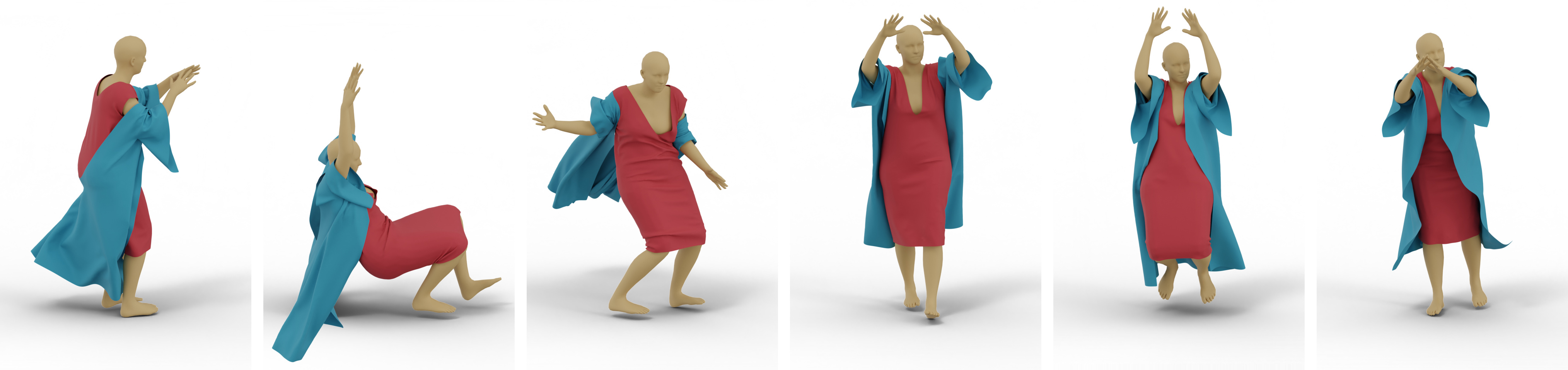}
    \caption{Hanging. A long open robe hanging loosely over a dress while the character leans back, recovers and hangs.}
    \label{fig:supp-hanging}
\end{figure*}

\begin{figure*}
    \centering
    \includegraphics[width=\linewidth]{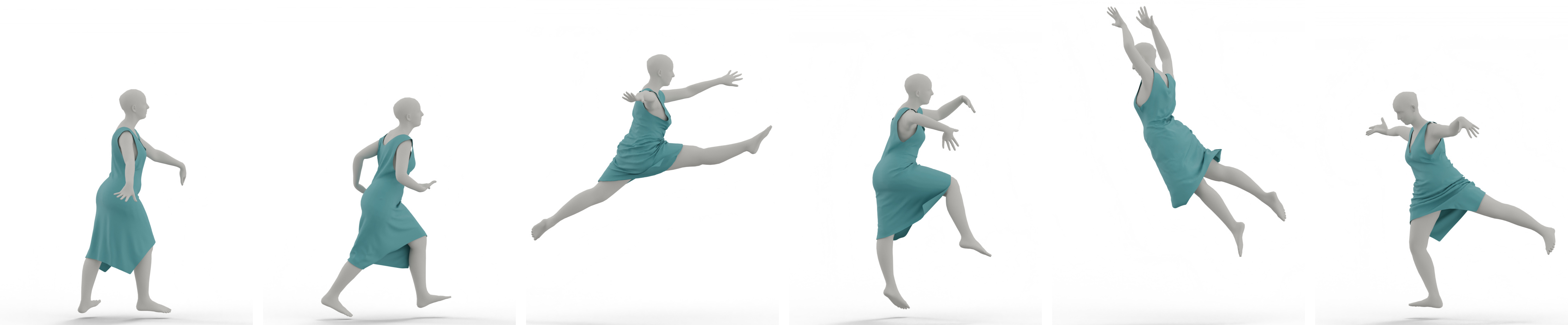}
    \caption{Jump. A sleeveless dress during a run with leaps.}
    \label{fig:supp-jump}
\end{figure*}

\begin{figure*}
    \centering
    \includegraphics[width=\linewidth]{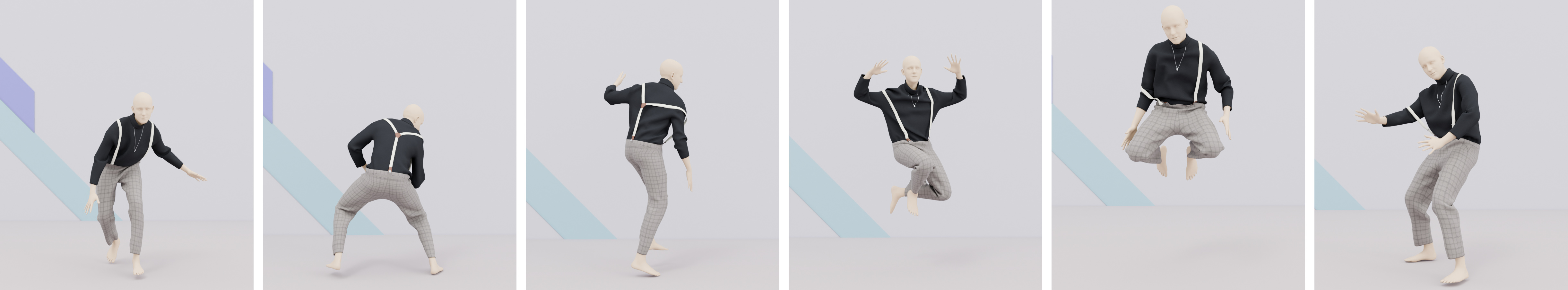}
    \caption{Dance. A sweater tucked into trousers held by suspenders, through crouches and jumps.}
    \label{fig:supp-kun}
\end{figure*}

\begin{figure*}
    \centering
    \includegraphics[width=\linewidth]{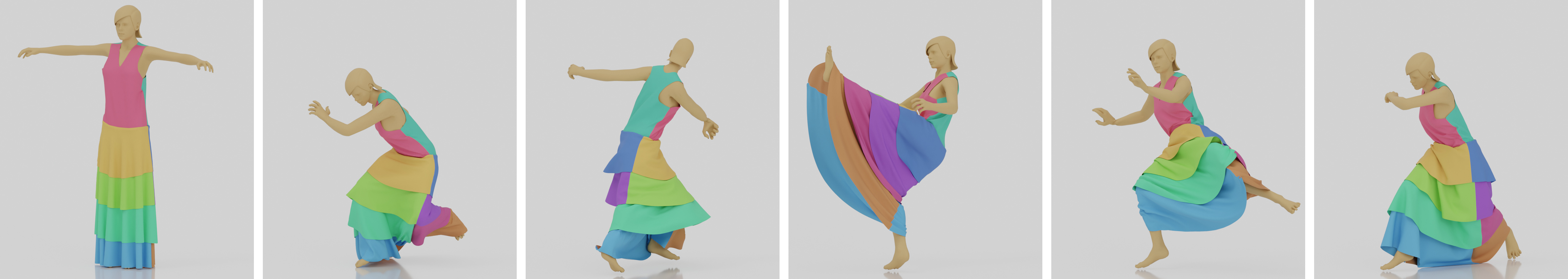}
    \caption{Kick. Differently colored fabric panels are joined by an unseen stitching energy.}
    \label{fig:supp-multilayer}
\end{figure*}

\begin{figure*}
    \centering
    \includegraphics[width=\linewidth]{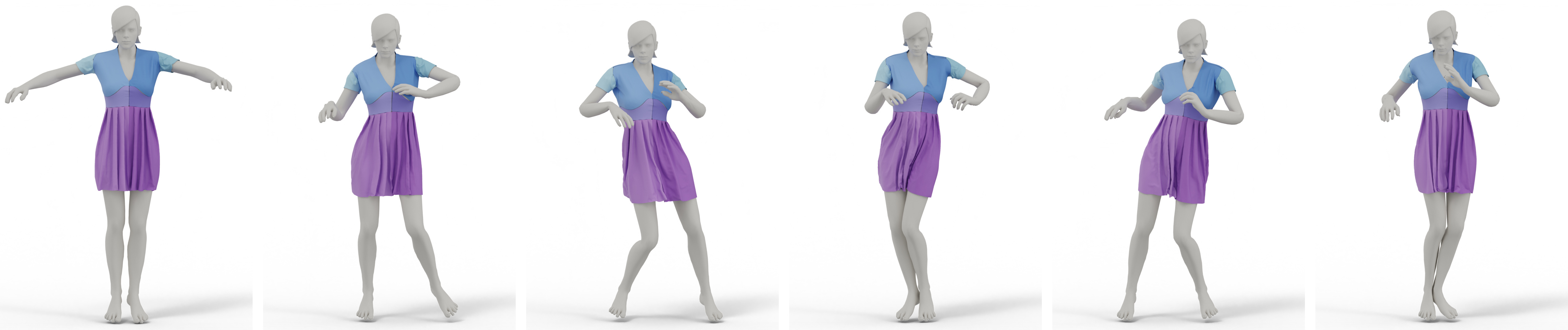}
    \caption{Rumba. Differently colored fabric panels are joined by an unseen stitching energy.}
    \label{fig:supp-rumba}
\end{figure*}

\begin{figure*}
    \centering
    \includegraphics[width=\linewidth]{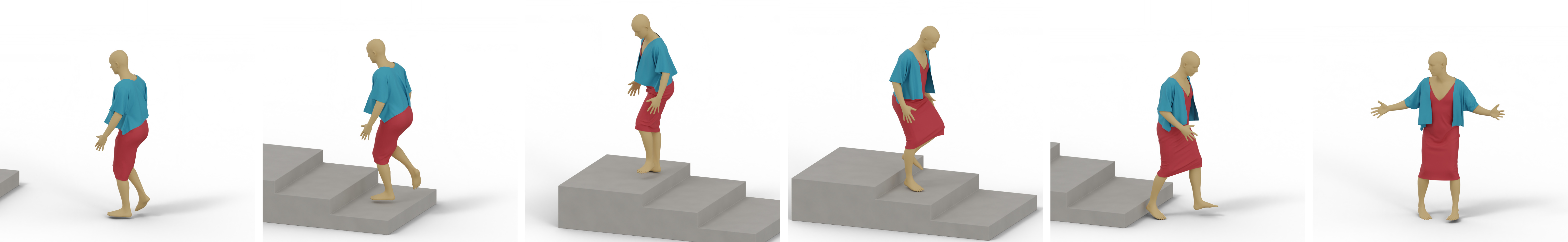}
    \caption{Two layers. A jacket over a dress while the character walks up and down stairs.}
    \label{fig:supp-two-layers}
\end{figure*}

\end{document}